\documentclass[12pt]{article}
\usepackage{jheppub,tikz,tikz-cd,verbatim}
\newcommand\bR{\mathbb{R}}
\newcommand\bC{\mathbb{C}}
\newcommand\cI{{\mathcal I}}
\newcommand\cO{{\mathcal O}}
\newcommand\Tr{\mathrm{Tr}}
\newcommand\BM{\mathrm{BM}}
\usetikzlibrary{decorations.markings}

\tikzset{
  mid arrow/.style={
    postaction={
      decorate,
      decoration={
        markings,
        mark=at position 0.5 with {\arrow{>}}
      }
    }
  }
}

\title{The single-trace BPS cohomology in 4d \& 3d}
\abstract{We apply ideas from twisted holography to organize and simplify the calculation of spaces of BPS states in several 4d ${\cal N}=1$ and 3d ${\cal N}=2$ gauge theories. At large $N$ and tree level, single-trace BPS operators match B-model closed strings, and superpotential and Chern-Simons couplings match deformations of the B-model background. Our results agree with the supergravity BPS spectra of the Leigh-Strassler, conifold and ABJM theories.}

\author[a,b]{Connor Behan,}
\author[b]{Davide Gaiotto}
\affiliation[a]{ICTP South American Institute for Fundamental Research, Rua Dr. Bento Teobaldo Ferraz 271, Barra Funda, S\~{a}o Paulo, Brazil 01140-070}
\affiliation[b]{Perimeter Institute for Theoretical Physics, 31 Caroline Street North, Waterloo, Ontario, Canada N2L 2Y5}
\emailAdd{connor.behan@gmail.com}
\emailAdd{dgaiotto@perimeterinstitute.ca}

\begin{document}
\maketitle
\section{Introduction}

In supersymmetric examples of holography \cite{Maldacena:1997re,Gubser:1998bc,Witten:1998qj}, BPS operators let one compare the two sides of the duality at several levels of detail. Individual multiplets can be matched one by one, e.g.\ comparing chiral primary operators to specific Kaluza-Klein modes \cite{Kim:1985ez,Gunaydin:1984fk,Witten:1998qj,Gubser:1998vd,Ceresole:1999zs}. Superconformal indices extend the comparison to signed counts of BPS states for all charges at once \cite{Romelsberger:2005eg,hep-th/0510251,Nakayama:2005mf,Nakayama:2006ur,Benvenuti:2006qr,Bhattacharya:2008zy,Bhattacharya:2008bja,Gadde:2010en,Eager:2012hx,Eager:2013mua,Kim:2021zlh}. The cohomology of a nilpotent supercharge describes the BPS operators themselves, without the cancellations occurring in the index \cite{0712.2714,Grant:2008sk,1305.6314}. Twisted holography compares entire protected subsectors: it treats the supercharge cohomology as the operator algebra of a twisted version of the field theory, and matches this algebra, operations included, with a twisted version of supergravity, e.g.\ a topological string theory or its M-theory uplift \cite{Costello:2016mgj,Costello:2016nkh,Costello:2017fbo,Ishtiaque:2018str,1812.09257,Costello:2020jbh,Gaiotto:2020vqj,Budzik:2021fyh,Budzik:2022hcd,Raghavendran:2021qbh,Raghavendran:2022hnl,Budzik:2024dlj}.

We consider supersymmetric gauge theories with string theory duals, such as the worldvolume theories of D-branes. At large $N$, their BPS operators are polynomials in single-trace BPS operators, which correspond to single-particle states of the dual string theory \cite{1305.6314,2209.06728}. The single-trace BPS cohomology at tree level is a useful first approximation, and a baseline for more refined goals. It can be formulated and studied in a uniform manner using tools from string field theory and homological algebra \cite{Kontsevich:1994dn,Gaberdiel:1997ia,Douglas:2000gi,Herbst:2004jp,hep-th/0412209,math/0606241,LodayQuillen84,Tsygan83,Zeng:2023lox,2411.00760,Gaiotto:2025hjn}. In twisted holography its classes are closed-string states of the topological string \cite{Costello:2016mgj,1812.09257}, allowing us to link superpotential masses and Chern-Simons couplings to changes of the topological string background. This paper computes the tree-level single-trace cohomology for a family of 4d ${\cal N}=1$ and 3d ${\cal N}=2$ quiver gauge theories on D-branes, including the theories that flow to the Leigh-Strassler and conifold fixed points and ABJM theory, and follows it along the deformations that connect them.

Corrections to the tree-level results may in principle occur at the planar level, but we are not aware of examples in which planar loop corrections lift a single-trace class of a superconformal theory with a string dual. In twisted holography, such corrections should correspond to the backreaction of the D-branes \cite{1812.09257,2306.01039}. Our results for the Leigh-Strassler and conifold theories agree with their supergravity spectra \cite{Pilch:2000fu,Bobev:2020lsk,Ceresole:1999zs}, which include backreaction (Appendix~\ref{sec:checks}). Planar corrections and backreaction can also affect the algebraic structures captured by twisted holography \cite{1812.09257,Gaiotto:2024gii,Budzik:2025zvu,2411.00760,Gaiotto:2025hjn}. Corrections beyond the planar approximation are possible as well. At finite $N$, trace relations allow additional, fortuitous classes \cite{2209.06728,Chang:2024zqi}, and loop corrections lift some classes even in ${\cal N}=4$ SYM \cite{2510.24008,Choi:2025bhi,Chang:2026bil}.

\subsection{Summary of results}
We compute the tree-level single-trace cohomology for D-branes at $\bC\times\bC^2/\Gamma$ with $|\Gamma| = 1, 2$, namely 4d ${\cal N}=4$ SYM, the 4d ${\cal N}=2$ $\mathbb{Z}_2$ orbifold theory and their 3d counterparts, together with their deformations by one adjoint mass per node and, in 3d, Chern-Simons levels.\footnote{Monopole operators, which carry D0-brane charge, are not visible at this order. They decouple at large Chern-Simons levels \cite{Bhattacharya:2008bja,Kim:2009wb,Imamura:2011su,Eager:2013mua}.} These include the theories that flow to the Leigh-Strassler and conifold fixed points, 3d ${\cal N}=3$ theories and ABJM theory. The computation uses the holographic counterpart of the $\lambda$ bracket of BPS operators, a bracket of B-model fields, which we write out explicitly (Sections~\ref{sec:bracket} and~\ref{sec:backgrounds}, see also \cite{1812.09257,2306.01039,2411.00760}). Its $\lambda = 0$ limit turns each coupling into a polyvector acting on the B-model forms. We give each cohomology as a set of B-model forms with explicit trace representatives (Sections~\ref{sec:one-node} and~\ref{sec:two-nodes}) and as a refined partition function (Appendix~\ref{sec:partition-functions}), which we checked against brute-force computations for low-lying operators. These cohomologies are new and refine earlier index computations \cite{Nakayama:2006ur,Gadde:2010en}.

For the Leigh-Strassler and conifold flows, the tree-level cohomology agrees with the Kaluza-Klein spectra \cite{Bobev:2020lsk,Ceresole:1999zs} up to traces of a single field, so none of the single-trace classes lift at large $N$ (Appendix~\ref{sec:checks}). Most of these classes sit in ${\cal N}=1$ multiplets that representation theory does not protect, and no obvious non-renormalization theorem applies.\footnote{Recent work has shown that a non-renormalization theorem of this type exists in BMN matrix quantum mechanics \cite{2606.05388}. See also \cite{Gaiotto:2024gii, 2408.03192} which prove analogous results for holomorphic-topological QFTs with two or more topological directions.} For ABJM theory, our partition function agrees exactly with the graviton partition function of \cite{2609.08052}, and we realize the graviton operators explicitly in our cohomology (Appendix~\ref{sec:checks}).

\subsection{Structure of the paper}
Section~\ref{sec:gene} reviews the action and cohomology problems for the twisted SQFTs in 4d and 3d, including the master field, the $\lambda$ bracket and the deformations we consider. Section~\ref{sec:fourd} explains how these structures arise from the B-model topological string: the algebra $A$ from open strings, the single-trace cohomology and its subsectors from closed strings, the $\lambda$ bracket from the B-model bracket, superpotential and Chern-Simons deformations from closed-string backgrounds, and planar corrections from backreaction. Section~\ref{sec:enhanced} discusses supersymmetry enhancement in 3d, including ABJM theory. Sections~\ref{sec:one-node} and~\ref{sec:two-nodes} compute the cohomologies for quivers with one and two nodes. Section~\ref{sec:con} summarizes our results and discusses open directions.
Appendix~\ref{sec:partition-functions} gives the refined partition functions and describes the brute-force checks. Appendix~\ref{sec:checks} integrates out the massive fields and compares our results with the literature and with supergravity.
Appendix~\ref{sec:hc-hh} is a gentle introduction to Connes' approach to the calculation of single-trace cohomology.

\section{Generalities}\label{sec:gene}
The standard approaches for studying the BPS subsector in 3d and 4d take a very similar form. We will review the basics below and fix some conventions which will be useful throughout the paper.

\subsection{BPS operators as $Q$-cohomology}

In radial quantization of a superconformal theory, BPS states are those annihilated by a nilpotent supercharge $Q$ and by its conjugate $S \equiv Q^\dagger$. By the standard argument of supersymmetric quantum mechanics, they are the unique harmonic representatives of $Q$-cohomology classes \cite{Grant:2008sk,1305.6314}. Away from the conformal point BPS states are not defined, but the $Q$-cohomology of local operators still is. In 4d ${\cal N}=1$ theories it is the semi-chiral ring \cite{2306.01039}. The superconformal setting will be enough for most of this paper for two reasons. First, we are interested in theories that can benefit from well developed technology in AdS/CFT. Second, the most universal aspects of the cohomology problem already appear at tree level, which does not see the breaking of conformal invariance: in 4d the running of the gauge coupling is a loop effect, and in 3d the Yang-Mills coupling only enters through $Q$-exact terms.

\subsection{The holomorphic twist in 4d}\label{sec:twist4d}
In 4d $\mathcal{N} = 1$ theories, we have a SUSY algebra
\begin{equation}
\{ Q_\alpha, \bar{Q}_{\dot{\alpha}} \} = P_{\alpha \dot{\alpha}} \equiv \sigma^\mu_{\alpha \dot{\alpha}} P_\mu.
\end{equation}
Choosing $Q \equiv Q_-$ as nilpotent supercharge, translations in two of the four directions, namely $P_{- \dot{\alpha}}$, become $Q$-exact. More precisely, these are the two anti-holomorphic directions in
\begin{align}
z^{\dot{+}}, \bar{z}^{\dot{+}} \equiv x^1 \pm i x^2, \quad z^{\dot{-}} , \bar{z}^{\dot{-}} \equiv x^3 \pm ix^4.
\end{align}
We drop the dots and write $z_\pm$, $\partial_\pm$ for $z^{\dot\pm}$, $\partial/\partial z^{\dot\pm}$. Given a 4d $\mathcal{N} = 1$ SCFT, we can define a simpler theory by treating $Q$ as a BRST charge. The resulting theory is holomorphic, and its local operators coincide with the BPS states of the original SCFT.\footnote{The twist does not require superconformal symmetry, but without a $U(1)_R$ symmetry the twisted theory depends on a choice of holomorphic volume form on space-time.} This is called the \textit{holomorphic twist} of the 4d theory \cite{Johansen:1994aw,Costello:2011np,Eager:2018oww,Saberi:2019ghy}. As ghost number we use $-2J_{\mathrm{L}}$, where $J_{\mathrm{L}}$ is the Cartan generator of rotations acting on undotted indices, so that $Q$ and $z_\pm$ have ghost number $1$ and $\partial_\pm$ have ghost number $-1$. This convention is surprisingly useful, but comparison with the literature may sometimes require alternative conventions based on the $U(1)_R$ charge. We use this ghost number throughout the paper.

A nice feature of the twisted theory is that
it can be presented in a chiral superspace formalism where the auxiliary Grassmann variables $\bar{\theta}^{\dot{\alpha}}$
are identified with the forms $d\bar{z}^{\dot{\alpha}}$. Accordingly,
the components of a superfield are forms in $\Omega^{0,\bullet}(\mathbb{C}^2)$ and anti-holomorphic derivatives are packaged into the Dolbeault operator
\begin{equation}
\bar{\partial} \equiv d\bar{z}^{\dot{\alpha}} \frac{\partial}{\partial \bar{z}^{\dot{\alpha}}}.
\end{equation}
In particular, the superspace derivative can be written geometrically as $D_- = Q + \bar{\partial}$ and the superspace action can be written as
\begin{equation}
    \frac{1}{\hbar}\int_{\mathbb{C}^2} d^2 z\, {\mathcal L}_{\mathrm{4d}}
\end{equation}
where the Lagrangian ${\mathcal L}_{\mathrm{4d}}$ is a $(0,2)$ form built from the superfields and $\hbar$ counts loops.

In conventional SUSY gauge theories, the Lagrangian has a very simple form which only depends on the choice of gauge group, matter content and superpotential of the original gauge theory:
\begin{equation}
    {\mathcal L}_{\mathrm{4d}} = \psi (\bar \partial + c) \phi + W(\phi) + \Tr \left(b \bar \partial c + \frac12 b[c,c]\right) \label{L4d}
\end{equation}
Here $\phi$ is a superfield of ghost number $0$ whose 0-form components have the same quantum numbers as the chiral fields of the physical gauge theory, while $\psi$ is a superfield of ghost number $-1$ with quantum numbers dual to $\phi$. The 0-form component of $\psi$ arises from the fermion whose $Q$ variation is $\partial_\phi W$, and \eqref{L4d} fixes the normalization of $W$ accordingly: at tree level $Q\psi = \partial_\phi W$, up to a gauge rotation by $c$. The superfield $c$ of ghost number $1$ is valued in the adjoint representation and its 1-form component is roughly the $A_{\bar z}$ part of the gauge connection, while $b$, of ghost number $-2$, contains $F_{z_+ z_-}$ as its 0-form component.

At the leading order in perturbation theory, which we denote as ``tree level'', the $Q$ cohomology involves the space of polynomials in
the superfields and their holomorphic derivatives and $Q$ acts by a sort of Poisson bracket $Q = \{{\mathcal I},\bullet \}$ which pairs $\psi$ and $\phi$ as well as $b$ and $c$ and satisfies a Leibniz rule for holomorphic derivatives. Here ${\mathcal I}$ is the total interaction:
\begin{equation}
    {\mathcal I} = \psi c \phi + W(\phi)+ \frac12 \Tr\, b[c,c]
\end{equation}

The only subtlety is that to handle a compact gauge group we should consider the {\it relative} BRST cohomology, keeping only derivatives of $c$ but not $c$ itself, and restricting to gauge-invariant operators. Failing to do so, though, only adds some spurious $\Tr \, c^{2k + 1}$ cohomology classes. In practice, the variation of any expression
takes the form
\begin{equation}
    Q O = [c,O] + \cdots
\end{equation}
of a gauge variation with parameter $c$ plus the interesting part which is used for the relative cohomology.

In particular, $Q \phi = [c,\phi]$ gives us $Q \phi=0$ in the relative cohomology, but Leibniz then gives
\begin{equation}
    Q \partial_\pm \phi = [c,\partial_\pm \phi] + [\partial_\pm c,\phi] \, .
\end{equation}
The last term reproduces the gaugino contribution to the SUSY variation of covariant derivatives in more conventional presentations of the problem.

An observant reader may notice that the superfields which appear in the twisted theory are identical to the ``letters'' which are counted in computations of the superconformal index. This is obviously not a coincidence, and it extends to the statement that perturbative calculations of the $Q$ cohomology of local operators in the physical theory can be conveniently expressed as much simpler calculations in the twisted theory.

For a quiver gauge theory with gauge group $\prod_a U(N_a)$, there is one pair $(c_{aa}, b_{aa})$ for each node $a$ and one pair $(\phi_e, \psi_e)$ for each arrow $e$, with $\phi_e$ in the bifundamental representation of the two nodes joined by $e$ (the adjoint if $e$ is a loop) and $\psi_e$ in the conjugate one. The terms of \eqref{L4d} are summed over nodes and arrows, the gauge rotation by $c$ acts on $\phi_e$ and $\psi_e$ through the two nodes joined by $e$, and $W$ is a sum of traces of products of the $\phi_e$ around closed paths of the quiver.

\subsection{The holomorphic-topological twist in 3d}\label{sec:twist3d}
In 3d, one needs to have at least $\mathcal{N} = 2$ supersymmetry to repeat these arguments. In this case, there is a basis of supercharges satisfying
\begin{equation}
\{ Q_\alpha, \bar{Q}_\beta \} = P_{\alpha \beta} \equiv (\epsilon \gamma^\mu)_{\alpha \beta} P_\mu.
\end{equation}
If $Q = Q_-$, the $Q$-exact directions are $t \equiv x^3$ and $\bar{z}$ where
\begin{align}
z, \bar{z} \equiv x^1 \pm i x^2.
\end{align}
One therefore finds a holomorphic-topological (HT) structure and the natural SQFT to work with is called the \textit{holomorphic-topological twist} \cite{Kapustin:2006hi,Aganagic:2017tvx,Oh:2019mcg,Costello:2020ndc,2204.02997,Wang:2024tjf}.\footnote{These terms reflect properties of the theory that can be seen at the classical level. Quantum corrections to the supercharge action may introduce additional simplifications. A remarkable one is that the stress tensor of a pure 4d $\mathcal{N} = 1$ gauge theory becomes $Q$-exact at one loop. This has been dubbed \textit{holomorphic confinement} \cite{2306.01039}.} Again, the twisted theory has superspace co-ordinates associated with the topological and anti-holomorpic directions. The Dolbeault-de Rham operator
\begin{equation}
\textbf{d} \equiv dt \frac{\partial}{\partial t} + d\bar{z} \frac{\partial}{\partial \bar{z}}
\end{equation}
is what combines with $Q$ to form $D_-$ --- the operator annihilating a superfield when $Q$ annihilates its leading component.

The action in 3d is written exactly as in 4d, except that the holomorphic measure becomes $dz$ and the kinetic term involves $\textbf{d}$. Furthermore, we now allow Chern-Simons couplings for the gauge fields:
\begin{equation}
    {\mathcal L}_{\mathrm{3d}} = \psi (\textbf{d} + c) \phi + W(\phi) + \Tr \left(b\, \textbf{d} c + \frac12 b[c,c]\right) + \frac{\kappa}{2} \Tr (c\, \partial_z c) \, , \qquad \kappa = \hbar k \, . \label{L3d}
\end{equation}
The cohomology is computed as in the 4d case, with the Chern-Simons term included in the total interaction ${\mathcal I}$. A key difference is the effect of the Chern-Simons term,
\begin{equation}
    [Q, b] = [c,b] - [\phi,\psi] + \kappa\, \partial_z c \, ,
\end{equation}
which allows one to trade $c$ derivatives for bilinears in $\phi$ and $\psi$. This leads to formulae which are closer to the conventional calculations in the physical theory. In 3d the ghost number is $-2J$, with $J$ the generator of rotations of the $z$-plane, so $\partial_z$ has ghost number $-2$ and all terms above are homogeneous.

Given any 4d ${\cal N}=1$ quiver gauge theory, we can define an analogous 3d ${\cal N}=2$ quiver Chern-Simons gauge theory with the same gauge and matter content and superpotential \cite{Martelli:2008si,Hanany:2008cd,Ueda:2008hx,Hanany:2008fj}. The main piece of extra data are the Chern-Simons couplings where $\kappa_{aa}$ denotes the one at node $a$. The last term in \eqref{L3d} becomes $\sum_a \frac{\kappa_{aa}}{2} \Tr \, c_{aa} \partial_z c_{aa}$, which deforms $Q$ by $\delta Q\, b_{aa} = \kappa_{aa} \partial_z c_{aa}$.

\subsection{The master field}\label{sec:master}
In the following, we will use extensively a simple concept in homological algebra: the field content and interactions of a quiver gauge theory with superpotential are encoded in a ``cyclic 3d Calabi-Yau $A_\infty$ algebra'' we denote as $A$ \cite{Herbst:2004jp,hep-th/0412209,math/0606241,Ginzburg:2006fu}. In practice, this means that we can define the notion of a non-commutative (e.g. matrix-valued) field $\Phi$ valued in $A[1]$, i.e. a field of ghost number $1$ valued in $A$, with a multi-linear differential
\begin{equation}
    Q \Phi= \sum_{n\geq 0} \bar m_n(\Phi, \cdots, \Phi)
\end{equation}
squaring to $0$ and a non-degenerate pairing on $A$ between elements whose ghost numbers add up to $3$ (the ``3d Calabi-Yau'' property), allowing one to define the total interaction
\begin{equation}
 \cI = \sum_{n\geq 0} \frac{1}{n+1} \left(\Phi, \bar m_n(\Phi, \cdots, \Phi)\right) ,
\end{equation}
which is cyclically invariant. For a quiver, $A$ has one element of ghost number $0$ and one of ghost number $3$ for each node, and one element of ghost number $1$ and one of ghost number $2$ for each arrow, matching the superfields $c$, $b$, $\phi$ and $\psi$; $\bar m_1$ encodes mass terms, $\bar m_2$ the gauge couplings and the cubic terms of $W$, and $\bar m_n$ with $n>2$ the terms of degree $n+1$ in $W$.\footnote{Mathematically, $A$ is the Koszul dual of the Ginzburg dg algebra of the quiver with superpotential, i.e. the Ext algebra of its simple modules, one for each node \cite{Ginzburg:2006fu,math/0702539,0908.3499}.}

This is concretely useful for us, because the holomorphic twist of the gauge theory has a Chern-Simons-like action
\begin{equation}
    \frac{1}{\hbar}\int d^2 z \, \Tr \,\left[ \frac12 (\Phi, \bar \partial \Phi) + \cI(\Phi) \right] = \frac{1}{\hbar}\int d^2 z \, {\mathcal L}_{\mathrm{4d}} \, .
\end{equation}

The simplest example is ${\cal N}=4$ SYM, for which $A=\bC[\theta_1,\theta_2,\theta_3]$ is the algebra of polynomials in three Grassmann variables of ghost number $1$. The resulting $A[1]$-valued superfield
\begin{equation}
    \Phi(z,\theta_1,\theta_2,\theta_3) = c(z) + \phi^i(z) \theta_i + \frac12 \epsilon^{ijk} \psi_i(z) \theta_j \theta_k + b(z) \theta_1 \theta_2 \theta_3 \, , \label{master-field}
\end{equation}
where we interpret $z$ as a collective argument for both holomorphic co-ordinates, collects all the superfields which appear in the holomorphic twist of ${\cal N}=4$ SYM gauge theory and can be used to describe $\frac{1}{16}$ BPS operators in the theory, as in \cite{1305.6314}. The pairing is just the superspace integral $\int d\theta_1 d \theta_2 d\theta_3$ and it is easy to recover the conventional action with superpotential $W(\phi) = \Tr(\phi^1 [\phi^2, \phi^3])$. The differential
\begin{equation}
    Q \Phi(z,\theta) = \Phi(z,\theta) \Phi(z,\theta) \, , \qquad \Phi(0) = 0 \, ,
\end{equation}
reproduces the well-known tree-level action of the SUSY charge, with the condition $\Phi(0) = 0$ removing the zero mode of $c$ as appropriate for the relative cohomology.\footnote{If one prefers to normalize fields such that they have a canonical kinetic term, the coupling enters as $\{ Q, \Phi \} = g_{\text{YM}} \Phi^2$.}

Expanding in $z$, we can formally write $\Phi(z,\theta)$ as a matrix-valued element of $A[z_+,z_-][1]$, where $A[z_+,z_-]$ denotes the polynomials in $z_\pm$ with coefficients in $A$, with the operations $\bar m_n$ extended $\bC[z_+,z_-]$-linearly. For ${\cal N}=4$ SYM, $A[z_+, z_-] = \mathbb{C}[z_+, z_- | \theta_1, \theta_2, \theta_3]$. The extended $\Phi$ is a generating function for all the letters which occur in a BPS cohomology calculation.

The 3d theories have a very similar action,
\begin{equation}
    \frac{1}{\hbar}\int dz \, \Tr \,\left[ \frac12 (\Phi, \textbf{d} \Phi) + \cI(\Phi) \right] \, ,
\end{equation}
where $\Phi$ now depends on a single holomorphic co-ordinate $z$, so that $A[z_+,z_-]$ is replaced by $A[z]$, and $\cI$ includes the Chern-Simons term of \eqref{L3d}, which deforms $A[z]$ by a differential $\bar m_1$ into an algebra we denote $A[z]_\kappa$. For $A = \bC[\theta_1,\theta_2,\theta_3]$, $\bar m_1 = \kappa\, \theta_1 \theta_2 \theta_3 \partial_z$, i.e. $z \mapsto \kappa\, \theta_1 \theta_2 \theta_3$, and the Chern-Simons term is $\frac12 (\Phi, \bar m_1(\Phi))$.

It is worth mentioning briefly the case of 4d ${\cal N}=2$ conformal quiver gauge theories, which have an (affine) ADE classification \cite{hep-th/9603167,Kachru:1998ys,Lawrence:1998ja}. They describe D3 branes at
\begin{equation}
    Y_{\mathrm{ADE}} = \frac{\bC^2}{\Gamma} \times \bC \, ,
\end{equation}
with $\Gamma$ the corresponding ADE subgroup of $SU(2)$. Accordingly, the relevant algebras become $A_{\mathrm{2d}}[\theta,z_+,z_-]$, with $A_{\mathrm{2d}}$ describing the ADE singularity. For $\Gamma = \mathbb{Z}_r$, $A_{\mathrm{2d}}$ is given explicitly in Section~\ref{sec:two-nodes}.

\subsection{Tree-level cohomology and large $N$}\label{sec:cohomology}
Both the tree-level cohomology problem and its large $N$ limit
reproduce well-known mathematical constructions. The 4d tree-level cohomology for $U(N)$ gauge group is denoted mathematically as
$H^\bullet(\mathfrak{gl}_N(A[z_+,z_-]))$ and the single-trace large $N$ cohomology as the cyclic cohomology $HC^\bullet(A[z_+,z_-])$ \cite{LodayQuillen84,Tsygan83,Zeng:2023lox}. Indeed, at large $N$ the multi-trace operators are freely generated from the single-traces, and the tree-level supercharge preserves the number of traces. As in Section~\ref{sec:twist4d}, the physically important observable is the relative cohomology, which omits the zero mode tower $\Tr(\Phi^{2n+1})|_0$. It is also useful to consider the $Q$-cohomology of multi-linear symmetry transformations analogous to $Q$ itself, which is known as the Hochschild cohomology $HH^\bullet(A[z_+,z_-],A[z_+,z_-])$.

In the absence of $\kappa_{aa}$, the 3d cohomology problem would be completely analogous, but with a single holomorphic coordinate: the cohomology $H^\bullet(\mathfrak{gl}_N(A[z]))$, its single-trace large $N$ limit $HC^\bullet(A[z])$ and the planar symmetries $HH^\bullet(A[z],A[z])$. For $\kappa_{aa} \neq 0$, $A[z]$ is replaced everywhere by its Chern-Simons deformation $A[z]_\kappa$, defined in Section~\ref{sec:master}.

The advantage of this presentation is that one can borrow some
powerful mathematical results, for example giving combinatorial constructions of maps relating different cohomology problems.
See Appendix~\ref{sec:hc-hh} for a particularly useful example, Connes's resolution of the single-trace cohomology complex, which leads to
\begin{align}
HC^\bullet(A[z]) = HC^\bullet(A) \oplus HH^\bullet(A, A^\vee) \otimes \mathbb{C}[\partial_z] \partial_z \label{mm-split}
\end{align}
for the undeformed algebras, before any mass or Chern-Simons deformations are applied. Here $HH^\bullet(A,A^\vee)$ is the cohomology of single traces with one marked letter (the dotted traces of Appendix~\ref{sec:hc-hh}), which the pairing on $A$ identifies with $HH^\bullet(A,A)$ up to a shift by $3$ in ghost number. Iterating \eqref{mm-split} for $A[z_+,z_-]$ provides a natural splitting of the classes into those with and without $z$ derivatives.

\subsection{The $\lambda$ bracket}\label{sec:bracket}
The twisted theory equips local operators with operations which are the $\bC^2$ version of
the singular part of OPEs in 2d chiral theories \cite{Beem:2018fng}. At tree level, the operations $\{\cdot, \cdot\}_{n_+,n_-}$ are binary and involve a single Wick contraction between the two entries \cite{2207.14321,2306.01039}: they remove a field from each operator and distribute around derivatives in a manner which depends on $n$. In particular, $\{\Phi, \Phi\}_{n_+,n_-}$ is a ghost number $3+ n_+ + n_-$ element of $A[w_+,w_-] \otimes A[z_+,z_-]$:
\begin{equation}
    \{\Phi(w), \Phi(z)\}_{n_+,n_-} \equiv (z_+-w_+)^{n_+} (z_--w_-)^{n_-}\, \eta \, ,
\end{equation}
with $\eta \in A \otimes A$ being the inverse of the cyclic pairing. Here we treat $\Phi(z)$ as a generating function by Taylor expansion. We will denote the $(0,0)$-bracket simply as $\{\cdot, \cdot \}$. In the $\bC^3$ example,
\begin{equation}
    \eta = (\theta^{(1)}_1 - \theta^{(2)}_1)(\theta^{(1)}_2 - \theta^{(2)}_2)(\theta^{(1)}_3 - \theta^{(2)}_3) \, .
\end{equation}

The brackets are sometimes organized into a ``$\lambda$-bracket'' \cite{kac98}:
\begin{equation}
    \{\Phi(w) {}_\lambda \Phi(z)\}\equiv e^{\lambda\cdot(z-w)}\eta \, .
\end{equation}
This is helpful in describing the action on a composite operator: the brackets act as derivations on the second argument, but the first satisfies
\begin{equation}
    \{a b {}_\lambda c\} = \pm \{a {}_{\partial + \lambda} c\} b \pm \{b {}_{\partial + \lambda} c\} a
\end{equation}
where in each term $\partial$ acts on the factor outside the bracket.

The brackets satisfy the Jacobi identity:
\begin{equation}
    \{a {}_\lambda \{b {}_\mu c\}\} = \{\{a {}_{\lambda} b\} {}_{\mu + \lambda} c\} \pm \{b {}_\mu \{a {}_{\lambda} c\} \} \, .
\end{equation} Crucially:
\begin{equation}
    \{a,\{b {}_\lambda c\}\} = \{\{a,b\} {}_\lambda c\} \pm \{b {}_\lambda \{a,c\}\}
\end{equation}
and $Q \cO = \{\cI,\cO\}$, so the brackets map $Q$-cohomology to $Q$-cohomology \cite{2306.01039} at tree level.

An immediate consequence is that we can generate new $Q$-cohomology classes from a small seed \cite{1305.6314}. This structure includes well-known symmetries. For example, the quadratic cohomology classes for the $\bC^3$ case generate the $Q$-cohomology $PSL(3|3)$ of the ${\cal N}=4$ superconformal group, generating all single-trace cohomologies from $\Tr[(v_i \phi^i)^n]$ \cite{1305.6314}. Similarly, the supercharges which survive the twist in theories with extended supersymmetry are brackets with quadratic classes, such as the supercurrent generating the ${\cal N}=3$ supercharge ${\cal Q}$ of Section~\ref{sec:deformations} and its analogues ${\cal Q}^{ij}$ in ABJM theory (Section~\ref{sec:enhanced}).

\subsection{Deformations}\label{sec:deformations}
The twisted gauge theory could be deformed by adding some cohomology class $\delta \cI$ to the action $\cI$. This would deform $Q$ by the bracket $\{\delta \cI, \bullet \}$ of Section~\ref{sec:bracket}. By construction, the resulting deformation of $Q$ is an element of $HH^\bullet(A[z]_\kappa,A[z]_\kappa)$ in 3d, or of $HH^\bullet(A[z_+,z_-],A[z_+,z_-])$ in 4d.

In this paper we consider mass terms for the adjoint chiral multiplets $[\phi]_{aa}$ and, in 3d, Chern-Simons couplings. Both deform the master field differential by an $\bar m_1$, as listed in Table~\ref{tab:deformations}. We write $A_M$ for the algebra $A$ deformed by the masses, so that the 4d theories are described by $A_M[z_+,z_-]$ and the 3d ones by $A_M[z]_\kappa$.
\begin{table}[h]
\centering
\begin{tabular}{|c|c|c|}
\hline
coupling & term in $\cI$ & $\bar m_1$ \\
\hline
mass $M_{aa}$ & $\frac{M_{aa}}{2} \Tr\, [\phi]_{aa}^2$ & $M_{aa}\, \xi_{aa}\, \partial_\theta$ \\
Chern-Simons level $\kappa_{aa}$ (3d) & $\frac{\kappa_{aa}}{2} \Tr\, c_{aa} \partial_z c_{aa}$ & $\kappa_{aa}\, \xi_{aa}\, \theta\, \partial_z$ \\
\hline
\end{tabular}
\caption{The deformations studied in this paper, in the notation $A_{\mathrm{2d}}[\theta,z]$ of Section~\ref{sec:master}, with $\xi_{aa}$ the element of $A_{\mathrm{2d}}$ of ghost number $2$ at node $a$ and a sum over nodes understood. For a single node, $\xi = \theta_1 \theta_2$ and $\theta = \theta_3$, so that the two differentials are $M\theta_1\theta_2\partial_3$ and $\kappa\, \theta_1\theta_2\theta_3 \partial_z$.}
\label{tab:deformations}
\end{table}

It is known that a Chern-Simons coupling can be combined with a superpotential mass term to deform a 3d ${\cal N}=4$ conventional gauge theory to a 3d ${\cal N}=3$ CS theory \cite{Kao:1992ig,Kao:1993gs,Kao:1995gf,Gaiotto:2007qi,Jafferis:2008qz}. As with the ghosts and CS levels, we can use $[\phi]_{aa}$ to denote the vector multiplet scalars which are necessarily diagonal. The mass term is then $\sum_a \frac{\kappa_{aa}}{2} \Tr [\phi]_{aa}^2$, i.e.\ $M_{aa} = \kappa_{aa}$ in Table~\ref{tab:deformations}.

Here we can work with $A_{\mathrm 2d}[\theta,z]$. Then the mass term deforms $Q$ by $[\psi]_{aa} \mapsto \kappa_{aa} [\phi]_{aa}$. The CS term gives a differential
$z \mapsto \theta \sum_a \kappa_{aa} \xi_{aa}$ and the mass term gives $\theta \mapsto \sum_a \kappa_{aa} \xi_{aa}$. We can write the extra differential as a super-derivative:
\begin{equation}
    \delta Q = \sum_a \kappa_{aa} \xi_{aa} (\partial_\theta + \theta \partial_z)
\end{equation}
commuting with the $\mathcal{N}=3$ supercharge $\mathcal{Q}=\partial_\theta - \theta \partial_z$ surviving the twist. More precisely, the residual ${\cal N}=4$ superconformal group is $OSp(2|2) = SL(2|1)$ acting conformally on $z$,$\theta$ and the desired $OSp(1|2)$ preserves $(\partial_\theta + \theta \partial_z)$ up to scale.

In the following, we will see what changes with a supercharge of the form $Q_0 + g Q_1$ where $Q_1 = \{\delta \cI, \bullet\}$. When $Q_1$ acts non-trivially on a zeroth-order class $\mathcal{O}_0$, said class will either disappear from the cohomology or receive a first-order correction. Which scenario we are in depends on whether $Q_1 \mathcal{O}_0$ is $Q_0$-exact. If it is, we can solve
\begin{equation}
(Q_0 + g Q_1)(\mathcal{O}_0 - g \mathcal{O}_1 + \dots) = 0 \label{descent}
\end{equation}
by letting $\mathcal{O}_1$ be a witness. Otherwise, this descent procedure tells us that $Q_1 \mathcal{O}_0$ is a $Q_0$-cohomology class at $g = 0$ just like $\mathcal{O}_0$. Their fates are now seen to be mirror images of each other with one failing to be closed and the other failing to not be exact. This is a cohomology remnant of the well known fact that one short multiplet needs to recombine with another one to become long.

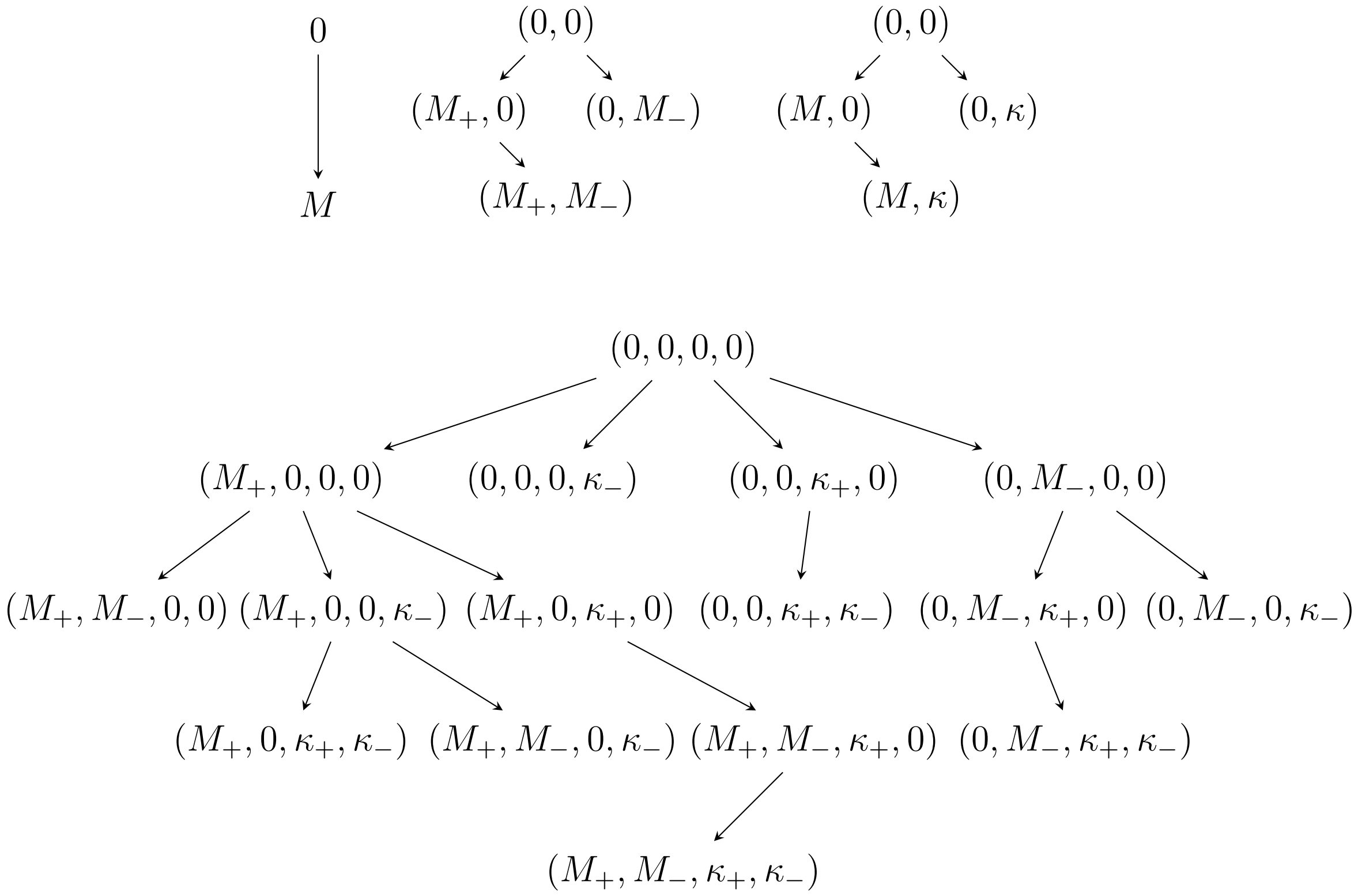
\begin{figure}[h]
\centering
\begin{tikzpicture}[>=stealth]
    \node (a) at (0,2) {$0$};
    \node (b) at (0,0) {$M$};

    \draw[->] (a) -- (b);
\end{tikzpicture}
\quad
\begin{tikzpicture}[>=stealth]
    \node (a) at (0,2) {$(0,0)$};
    \node (b) at (-1,1) {$(M_+,0)$};
    \node (c) at (1,1) {$(0,M_-)$};
    \node (d) at (0,0) {$(M_+,M_-)$};

    \draw[->] (a) -- (b);
    \draw[->] (b) -- (d);
    \draw[->] (a) -- (c);
\end{tikzpicture}
\quad
\begin{tikzpicture}[>=stealth]
    \node (a) at (0,2) {$(0,0)$};
    \node (b) at (-1,1) {$(M,0)$};
    \node (c) at (1,1) {$(0,\kappa)$};
    \node (d) at (0,0) {$(M,\kappa)$};

    \draw[->] (a) -- (b);
    \draw[->] (b) -- (d);
    \draw[->] (a) -- (c);
\end{tikzpicture}
\\
\vspace{1cm}
\begin{tikzpicture}[>=stealth]
    \node (a1) at (0,6) {$(0,0,0,0)$};
    \node (b1) at (-4.5,4.5) {$(M_+,0,0,0)$};
    \node (b2) at (-1.5,4.5) {$(0,0,0,\kappa_-)$};
    \node (b3) at (1.5,4.5) {$(0,0,\kappa_+,0)$};
    \node (b4) at (4.5,4.5) {$(0,M_-,0,0)$};
    \node (c1) at (-6.5,3) {$(M_+,M_-,0,0)$};
    \node (c2) at (-3.9,3) {$(M_+,0,0,\kappa_-)$};
    \node (c3) at (-1.3,3) {$(M_+,0,\kappa_+,0)$};
    \node (c4) at (1.3,3) {$(0,0,\kappa_+,\kappa_-)$};
    \node (c5) at (3.9,3) {$(0,M_-,\kappa_+,0)$};
    \node (c6) at (6.5,3) {$(0,M_-,0,\kappa_-)$};
    \node (d1) at (-4.5,1.5) {$(M_+,0,\kappa_+,\kappa_-)$};
    \node (d2) at (-1.5,1.5) {$(M_+,M_-,0,\kappa_-)$};
    \node (d3) at (1.5,1.5) {$(M_+,M_-,\kappa_+,0)$};
    \node (d4) at (4.5,1.5) {$(0,M_-,\kappa_+,\kappa_-)$};
    \node (e1) at (0,0) {$(M_+,M_-,\kappa_+,\kappa_-)$};

    \draw[->] (a1) -- (b1);
    \draw[->] (a1) -- (b2);
    \draw[->] (a1) -- (b3);
    \draw[->] (a1) -- (b4);
    \draw[->] (b1) -- (c1);
    \draw[->] (b1) -- (c2);
    \draw[->] (b1) -- (c3);
    \draw[->] (b3) -- (c4);
    \draw[->] (b4) -- (c5);
    \draw[->] (b4) -- (c6);
    \draw[->] (c2) -- (d1);
    \draw[->] (c2) -- (d2);
    \draw[->] (c3) -- (d3);
    \draw[->] (c5) -- (d4);
    \draw[->] (d3) -- (e1);
\end{tikzpicture}
\caption{To find a basis of representatives for each cyclic cohomology of interest, we apply successive deformations. The top left diagram is followed for 4d $U(N)$ gauge theories. The next two diagrams are followed for 4d $U(N) \times U(N)$ and 3d $U(N)_k$ gauge theories respectively, with $M_\pm = \frac{M_{11} \pm M_{22}}{2}$. In each case, it is preferable to reach a generic point by turning on the couplings in a specific order. The bottom diagram is the path chosen for 3d $U(N)_{k_1} \times U(N)_{k_2}$ theories, with $\kappa_\pm = \frac{\kappa_{11} \pm \kappa_{22}}{2}$. Some of the arrows are especially economical since they do not cause any classes to lift. The theory flowing to the Leigh-Strassler fixed point sits at $M$ in the first diagram, the conifold theory at $(0,M_-)$ in the second, the ${\cal N}=3$ theory at $(M,\kappa)$ with $M = \kappa$ in the third, and ABJM theory at $(0,M_-,0,\kappa_-)$ with $M_- = \kappa_-$ in the last.}
\label{fig:paths}
\end{figure}

To find a basis of representatives for each cyclic cohomology of interest, we turn on the couplings one at a time, following the paths in Figure~\ref{fig:paths}.

\section{Fractional D-branes and twisted holography} \label{sec:fourd}

There is a very large collection of 4d ${\cal N}=1$ quiver gauge theories which are conjecturally dual to IIB string theory on AdS${}_5 \times$SE${}_5$ for Sasaki-Einstein manifolds SE${}_5$ \cite{Kehagias:1998gn,Klebanov:1998hh,Acharya:1998db,Morrison:1998cs,Gauntlett:2004yd,Martelli:2004wu,Martelli:2005tp,Sparks:2010sn}.\footnote{The existence of the Sasaki-Einstein metric requires $Y$ to be K-stable \cite{Gauntlett:2006vf,Collins:2015qsb}. If this condition fails, the gauge theory is expected to flow to a different fixed point. This issue will not play a role in this paper.} The correspondence is almost constructive: a Sasaki-Einstein manifold is the base for a 3d CY cone $Y$, and the quiver and superpotential $W$ defining the gauge theory can be read from the properties of  supersymmetric D-branes exploring the tip of $Y$ \cite{hep-th/9603167,Kachru:1998ys,Lawrence:1998ja,Feng:2000mi,Benvenuti:2004dy,Hanany:2005ve,Franco:2005rj}.\footnote{This statement requires some qualifications. Some ``cones'' are too singular to work in string theory. For our purposes, it is sufficient that the B-model open strings of a point-like D-brane at the tip form a cyclic 3d Calabi-Yau $A_\infty$ algebra $A$ \cite{hep-th/0412209,Ginzburg:2006fu}. This data determines the quiver gauge theory up to Seiberg duality \cite{Beasley:2001zp,Feng:2001bn,Berenstein:2002fi,Herzog:2004qw}.} Many of the analogous 3d ${\cal N}=2$ quiver Chern-Simons theories are conjectured to have holographic duals in M-theory or in (massive) IIA string theory \cite{Martelli:2008si,Hanany:2008cd,Aganagic:2009zk,Gaiotto:2009mv,Gaiotto:2009yz,Petrini:2009ur,Aharony:2010af,1504.08009,Fluder:2015eoa,1910.06866}, with the Chern-Simons couplings arising from RR fluxes when the theories are realized on D2 branes \cite{Aganagic:2009zk,Gaiotto:2009mv}.

In this section we explain how the structures of Section~\ref{sec:gene} arise from the B-model topological string: the algebra $A$ from open strings (Section~\ref{sec:open}), the single-trace cohomology from closed strings (Section~\ref{sec:closed}), deformations from closed-string backgrounds (Section~\ref{sec:backgrounds}) and planar corrections from backreaction (Section~\ref{sec:planar}).

\subsection{Fractional D-branes and open strings}\label{sec:open}
Intuitively, a point-like D-brane brought to the tip of $Y$ decomposes into a collection of fractional D-branes associated to individual gauge groups in the 4d theory, and the open string sectors between pairs of fractional D-branes control the matter content. More precisely, the gauge theory is identified with the low energy limit of the worldvolume theory of fractional D3 branes.
The holographic correspondence is then derived in the same spirit as Maldacena duality. Note that multiple decompositions into fractional branes may be available, usually leading to 4d theories related by Seiberg dualities and quivers related by mutations \cite{Beasley:2001zp,Feng:2001bn,Berenstein:2002fi,Herzog:2004qw}.

These constructions implicitly require one to be able to define IIB string theory on $\bR^{3,1} \times Y$, or more precisely the corresponding world-sheet theory. Known examples can be readily associated to known strategies to define such a world-sheet theory:
\begin{itemize}
    \item The worldsheet theory for discrete quotients $Y=\bC^3/\Gamma$ with $\Gamma \subset SU(3)$ can be defined by an orbifold procedure \cite{hep-th/9603167}. Fractional D-branes can be characterized accordingly.
    \item The worldsheet theory for cones which admit a smooth resolution can be defined as a limit
    of the corresponding sigma models \cite{Douglas:1997de}. Fractional D-branes become smooth compact D-branes in the resolved geometry.
    \item The worldsheet theory for toric cones can be defined as an Abelian gauged linear sigma model \cite{Witten:1993yc}. Fractional D-branes may be given a gauge theory definition.
\end{itemize}
These strategies are not mutually exclusive: for example, the conifold can be resolved, is toric and can be obtained from an orbifold by a controlled complex structure deformation \cite{Klebanov:1998hh}.

The B-model open strings for a point-like D-brane brought to the tip of $Y$ form a cyclic 3d Calabi-Yau $A_\infty$ algebra, which is the algebra $A$ of Section~\ref{sec:master} \cite{Herbst:2004jp,hep-th/0412209,math/0606241,Ginzburg:2006fu}. The holomorphic twist of the worldvolume theory of D3 branes exploring the tip of $Y$ thus has the Chern-Simons-like action of Section~\ref{sec:master}, also understood as the Open String Field Theory action \cite{Witten:1992fb,Baulieu:2010ch,Costello:2016mgj,1812.09257} for the same D3 branes in a B-model with target $\bC^2 \times Y$. The simplest example is flat space, aka $Y= \bC^3$, where point-like D-branes have the open string algebra $A=\bC[\theta_1,\theta_2,\theta_3]$ of ${\cal N}=4$ SYM.

In 3d, the tree-level cohomology problem of Section~\ref{sec:cohomology}, based on $A[z]$, would formally match the fields of a B-model in $Y \times \bC$. This is an eight-dimensional manifold, but we could add two A-model directions to get a topological string theory with target
\begin{equation}
    (Y \times \bC)_B \times (\bR^2)_A \label{mixed-ab}
\end{equation}
which is a reasonable candidate for a twist of IIA string theory \cite{Costello:2016mgj}.
Indeed, the worldvolume theory of D-branes wrapping ${0}_Y \times \bC \times \bR$ reproduces the desired HT-twisted 3d gauge theory \cite{Costello:2016mgj,Aganagic:2009zk,Yoo:2025qlw}.

\subsection{Closed strings and single-trace operators}\label{sec:closed}
Results in homological algebra also
connect cohomology problems involving $A$ with the geometry of $Y$,
essentially trivializing the match of BPS cohomology between
the twisted gauge theory at tree level and twisted supergravity described as the B-model with $\bC^2 \times Y$ target space.

For example, in flat space we have a well-understood identification of
single-trace operators $HC^\bullet(\bC[z_+, z_- | \theta_1,\theta_2,\theta_3])$ with $\partial$-closed holomorphic forms in $\bC^2 \times \bC^3$ which have distributional support in the $\bC^2$ directions, the location of the operator in the gauge theory \cite{Eager:2012hx,Costello:2016mgj,1812.09257,Zeng:2023lox}.\footnote{Here $z_\pm$ have ghost number $1$, so that the dual variables $\zeta_\pm$ have ghost number $0$ and the Calabi-Yau trace $(\theta_1\theta_2\theta_3\zeta_+\zeta_-)=1$ has degree 3, as appropriate for a 3d Calabi-Yau dual.} These are the field configurations in the B-model which one would turn on to insert the corresponding operator (in the D-brane worldvolume theory) into the path integral. On the other hand the action of the symmetries $HH^\bullet(\bC[z_+, z_- | \theta_1,\theta_2,\theta_3],\bC[z_+, z_- | \theta_1,\theta_2,\theta_3])$ matches the action of holomorphic polyvectorfields on the forms \cite{HKR62}.

We would like to stress that none of this is miraculous, and it follows naturally from world-sheet considerations in the B-model string theory. Namely, the B-model lacks higher string modes and instanton effects, so the string theory coincides directly with its low energy quantum field theory approximation: closed strings are described by the BCOV theory of
$\partial$-closed forms \cite{Bershadsky:1993cx,Costello:2012cy}, open strings by the appropriate theories on the D-brane worldvolume, etc.

The most remarkable fact is perhaps that all deformations of the open string theory arise from vevs of closed strings which can couple to the D-branes, and vice versa: the disk diagram which computes the variation in the open string effective action due to a closed string vev gives an isomorphism between the space of single-trace operators and the space of closed string vevs instead of just giving a map \cite{Kapustin:2004df,Costello:2004ei}. This mysterious statement is really the core piece of infrastructure behind open-closed duality and holography in string theory.

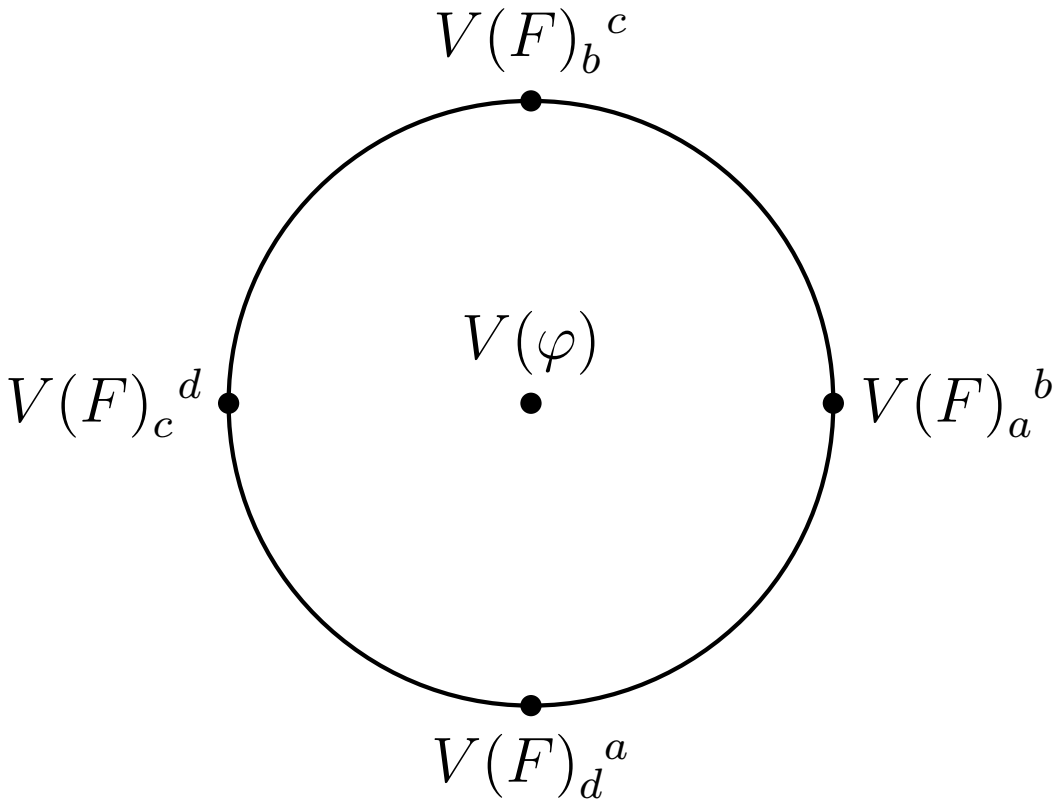
\begin{figure}[h]
\centering
\begin{tikzpicture}[scale=2]
    \draw[thick] (0,0) circle (1);
    \fill (0,0) circle (1pt);
    \node at (0,0.2) {$V(\varphi)$};
    \coordinate (P) at (0:1);
    \fill (P) circle (1pt);
    \node at (0:1.2) [xshift=12pt] {$V(F)_a^{\;\;b}$};
    \coordinate (P) at (90:1);
    \fill (P) circle (1pt);
    \node at (90:1.2) {$V(F)_b^{\;\;c}$};
    \coordinate (P) at (180:1);
    \fill (P) circle (1pt);
    \node at (180:1.2) [xshift=-12pt] {$V(F)_c^{\;\;d}$};
    \coordinate (P) at (270:1);
    \fill (P) circle (1pt);
    \node at (270:1.2) {$V(F)_d^{\;\;a}$};
\end{tikzpicture}
\caption{The deformation $\int d^dx \, \varphi \Tr \cO$, which allows correlation functions of $\Tr \cO$ to be computed via the holographic dictionary, arises from a disk amplitude like the one above. The source $\varphi$ is the wavefunction of a closed string vertex operator inserted in the interior. The open string vertex operators on the boundary determine the field content of $\cO$. The trace is due to the combinatorics of Chan-Paton labels of the adjoint field $F$.}
\end{figure}

For $Y = \bC^3$ this dictionary is very explicit: one can literally compute the relevant disk diagrams from Wick contractions in the free B-twisted world-sheet theory with $\bC^3$ target space. For example, single-trace operators $\Tr[(v_i \phi^i(z))^n]$ map to forms
\begin{equation}
    \partial \left( (v_i x^i)^n \, dz_+ \wedge dz_- \delta(z) \right) \label{first-class}
\end{equation}
in $\bC^2 \times \bC^3$, simply because $\phi^i$ represent fluctuations in the $x^i$ directions and
forms couple to D-branes via
\begin{equation}
    \int_{\bC^2} \partial^{-1} \Tr \alpha(\phi) \, .
\end{equation}
The rest of the single-trace cohomology is recovered by acting with supersymmetry generators.
For example, a variation
\begin{equation}
    \delta \Phi  = \partial_i \Phi
\end{equation}
is a symmetry of $Q$ and maps to the polyvector $x^i$, which acts on forms as $dx^i \wedge$. As a result, an operator $n \Tr [(v_l \phi^l(z))^{n-1} v_j \epsilon^{ijk} \psi_k(z)]$ maps to
\begin{equation}
    -\partial \left( (v_l x^l)^n dx^i \wedge dz_+ \wedge dz_- \delta(z) \right) \label{second-class}
\end{equation}
etc. We will discuss this further below.

In general theories, traces $\Tr f(\phi)$ of products of chiral fields are always $Q$-closed and identified with holomorphic polynomials on $Y$, mapped to forms $\partial [f(x)\, dz_+ \wedge dz_- \delta(z)]$. The rest of the cohomology is more complicated but can be pinned down with homological algebra methods and/or with the help of the brackets of Section~\ref{sec:bracket}, which rigidify the dictionary.

The cohomology classes \eqref{first-class} and \eqref{second-class} fall into a nice pattern when we act with $\lambda$-brackets to generate a complete set. They are all
distributional forms supported on $\mathbb{C}^3$. They are holomorphic because the BRST differential in the B-model part of \eqref{mixed-ab}, before deformation, is simply $\bar{\partial}$. Indeed, $HC^\bullet(A[z_1, \dots, z_m])$ for $A[z_1, \dots, z_m] = \mathbb{C}[z_1, \dots, z_m | \theta_1, \dots, \theta_n]$ is the cohomology of the complex \cite{Connes85,Loday98}
\begin{equation}
(\mathbb{C}[\partial_{z_1}, \dots, \partial_{z_m}, x_1, \dots, x_n, u | dz_1, \dots, dz_m, dx_1, \dots, dx_n] \delta_{\mathbb{C}^n}, u\partial)
\end{equation}
where
\begin{equation}
\partial = \sum_{i = 1}^m dz_i \partial_{z_i} + \sum_{j = 1}^n dx_j \partial_{x_j}.
\end{equation}
This consists of holomorphic $\mathbb{C}^{m + n}$ forms supported on $\mathbb{C}^n$. None of them are exact with respect to $u\partial$, but every $\partial$-closed one is $\partial$-exact since $\mathbb{C}^{m + n}$ is topologically trivial, which is why we write the classes as $\partial[\cdots]$.

Algebras with fewer generators also have a simple physical interpretation: various choices describe subsectors of the cyclic cohomology where there are additional BPS constraints. At tree level, $Q$ preserves the degree in each generator, so the operators built from the letters associated with a subset of the generators form a direct summand, whose cyclic cohomology is computed by the complex above with smaller $(m,n)$. For ${\cal N}=4$ SYM, $(m,n)=(0,3)$ gives the non-derivative or BMN sector \cite{hep-th/0202021,2304.10155}, while $(m,n)=(1,2)$, with variables $z_+$, $x_1$ and $x_2$, gives the Schur sector \cite{1312.5344}, i.e.\ the chiral algebra whose twisted holography involves the B-model on $\bC^3$ \cite{1812.09257}, and $(m,n)=(0,2)$ gives the Hall-Littlewood sector \cite{1110.3740}. Analogous subsectors exist for the ${\cal N}=2$ quivers, with $\bC[\theta_1,\theta_2]$ replaced by $A_{\mathrm{2d}}$; see \cite{2411.00760} for the Schur sector. Up to a regrading, $(m,n)=(1,3)$ describes both 3d ${\cal N}=8$ SYM and the 4d operators without $z_-$ derivatives.

Let us now discuss how these forms may be explicitly expressed and manipulated. The splitting \eqref{mm-split} of Section~\ref{sec:cohomology} sorts the forms into those with and without $z$ derivatives. Starting in 3d, the first type of class is given by
\begin{equation}
\partial [f(x) \wedge dz \delta(z)] \label{f-type1}
\end{equation}
where $f(x)$ is a form in $\Omega^{0,0}(\mathbb{C}^3) \oplus \Omega^{1,0}(\mathbb{C}^3) \oplus \Omega^{2,0}(\mathbb{C}^3)$ with no constant term. It is also ambiguous up to the addition of closed forms.
The second type, given by
\begin{equation}
\partial [g(x) \partial_z^{n - 1} \delta(z)], \quad n \geq 1, \label{g-type1}
\end{equation}
exhausts the cohomology.\footnote{Recall that the physically important observable is relative cyclic cohomology which omits the zero mode tower $\text{Tr}(\Phi^{2n + 1}) \bigl |_0$. Another way to say this is that we are omitting $u^n dz \delta(z)$ which is readily checked to be the only other cohomology class of $u\partial$.}
For the special case of a closed $g(x)$, this is what we would get by taking derivatives of \eqref{f-type1}. Note, however, that \eqref{g-type1} is in the cohomology for arbitrary choices of $g(x)$. These forms are related to single-trace operators through a simple dictionary. Considering one monomial
\begin{equation}
x_1^{m_1} x_2^{m_2} x_3^{m_3} dx_1^{q_1} \wedge dx_2^{q_2} \wedge dx_3^{q_3} \label{extract-monomial}
\end{equation}
at a time,
\begin{align}
f(x) &\leftrightarrow \partial_1^{q_1} \partial_2^{q_2} \partial_3^{q_3} \text{STr}[(\partial_1 \Phi)^{m_1} (\partial_2 \Phi)^{m_2} (\partial_3 \Phi)^{m_3}] \big |_{0} \label{basis-str-3d} \\
g(x) &\leftrightarrow \partial_1^{q_1} \partial_2^{q_2} \partial_3^{q_3} \partial_z^{n - 1} \text{STr}[(\partial_z \Phi) (\partial_1 \Phi)^{m_1} (\partial_2 \Phi)^{m_2} (\partial_3 \Phi)^{m_3}] \big |_{0}. \nonumber
\end{align}
By $\text{STr}$, we mean a graded symmetric trace where the matrices inside are not always multiplied in the shown order, but rather symmetrized according to their statistics.
The situation in 4d is quite similar. In the first type of class,
\begin{equation}
\partial [f(x) \wedge dz_+ \wedge dz_- \delta(z)], \label{one-4d-class}
\end{equation}
the restrictions on $f(x)$ are the same as before. Continuing with this pattern leads to
\begin{align}
& \partial [g_+(x) \wedge dz_+ \partial_+^m \partial_-^{n - 1} \delta(z)], \quad m \geq 0, \; n \geq 1 \nonumber \\
& \partial [g_-(x) \wedge dz_- \partial_+^{m - 1} \delta(z)], \quad m \geq 1 \label{tricky-4d-class} \\
& \partial [h(x) \partial_+^{m - 1} \partial_-^{n - 1} \delta(z)], \quad m, n \geq 1 \nonumber
\end{align}
but we should not allow the exponents of $\partial_+$ and $\partial_-$ to take arbitrary non-negative values. The additional redundancy comes from setting $g_+(x) = g_-(x) = g(x)$ and $h(x) = \partial g(x)$. This produces a linear relation between the three lines which we have removed by enforcing $n = 0$ on the second line. Focusing on the general monomial \eqref{extract-monomial} again,
\begin{align}
f(x) &\leftrightarrow \partial_1^{q_1} \partial_2^{q_2} \partial_3^{q_3} \text{STr}[(\partial_1 \Phi)^{m_1} (\partial_2 \Phi)^{m_2} (\partial_3 \Phi)^{m_3}] \big |_{0} \label{basis-str-4d} \\
g_+(x) &\leftrightarrow \partial_1^{q_1} \partial_2^{q_2} \partial_3^{q_3} \partial_+^m \partial_-^{n - 1} \text{STr}[(\partial_- \Phi) (\partial_1 \Phi)^{m_1} (\partial_2 \Phi)^{m_2} (\partial_3 \Phi)^{m_3}] \big |_{0} \nonumber \\
g_-(x) &\leftrightarrow \partial_1^{q_1} \partial_2^{q_2} \partial_3^{q_3} \partial_+^{m - 1} \text{STr}[(\partial_+ \Phi) (\partial_1 \Phi)^{m_1} (\partial_2 \Phi)^{m_2} (\partial_3 \Phi)^{m_3}] \big |_{0} \nonumber \\
h(x) &\leftrightarrow \partial_1^{q_1} \partial_2^{q_2} \partial_3^{q_3} \partial_+^{m - 1} \partial_-^{n - 1} \text{STr}[(\partial_+ \Phi) (\partial_- \Phi) (\partial_1 \Phi)^{m_1} (\partial_2 \Phi)^{m_2} (\partial_3 \Phi)^{m_3}] \big |_{0} \nonumber
\end{align}
are the corresponding single-trace operators.

The expressions we have written are reminiscent of those in \cite{1305.6314}, which showed by explicit calculation that all
\begin{equation}
\partial_1^{q_1} \partial_2^{q_2} \partial_3^{q_3} \partial_+^{p_+} \partial_-^{p_-} \text{STr}[(\partial_+ \Phi)^{k_+} (\partial_- \Phi)^{k_-} (\partial_1 \Phi)^{m_1} (\partial_2 \Phi)^{m_2} (\partial_3 \Phi)^{m_3}] \big |_{0} \label{closed-str-4d}
\end{equation}
are in the supercharge cohomology of 4d $\mathcal{N} = 4$ Super Yang-Mills. Finding one representative of each class amounts to taking \eqref{closed-str-4d} and quotienting by all relations generated by
\begin{align}
& - k_- \partial_- \text{STr} [(\partial_+ \Phi)^{k_+} (\partial_- \Phi)^{k_- - 1} (\partial_1 \Phi)^{m_1} (\partial_2 \Phi)^{m_2} (\partial_3 \Phi)^{m_3}] \nonumber \\
& + k_+ \partial_+ \text{STr} [(\partial_+ \Phi)^{k_+ - 1} (\partial_- \Phi)^{k_-} (\partial_1 \Phi)^{m_1} (\partial_2 \Phi)^{m_2} (\partial_3 \Phi)^{m_3}] \nonumber \\
& + m_1 \partial_1 \text{STr} [(\partial_+ \Phi)^{k_+} (\partial_- \Phi)^{k_-} (\partial_1 \Phi)^{m_1 - 1} (\partial_2 \Phi)^{m_2} (\partial_3 \Phi)^{m_3}] \nonumber \\
& + m_2 \partial_2 \text{STr} [(\partial_+ \Phi)^{k_+} (\partial_- \Phi)^{k_-} (\partial_1 \Phi)^{m_1} (\partial_2 \Phi)^{m_2 - 1} (\partial_3 \Phi)^{m_3}] \nonumber \\
& + m_3 \partial_3 \text{STr} [(\partial_+ \Phi)^{k_+} (\partial_- \Phi)^{k_-} (\partial_1 \Phi)^{m_1} (\partial_2 \Phi)^{m_2} (\partial_3 \Phi)^{m_3 - 1}] = 0 \label{quotient-str-4d}
\end{align}
and its derivatives.\footnote{This is equivalent to keeping all components of $\text{Tr}[(\partial \Phi)^n]$ modulo $\partial \text{Tr}[(\partial \Phi)^n] = 0$ where we interpret $\partial$ as a de Rham operator for the arguments of $\Phi$ \cite{2306.01039, 2510.24008}.}
The 3d versions follow trivially by setting $p_- = k_- = 0$. Although it is straightforward to show that this procedure recovers the bases \eqref{basis-str-3d} and \eqref{basis-str-4d}, we will mostly work with the form language to emphasize the fact that BPS operators are constructed in the same way as holomorphic functions. The deformations of the differential we will consider may be thought of as changing the definition of holomorphy.

\subsection{Deformations as closed-string backgrounds}\label{sec:backgrounds}
The automatic match extends to the deformations of these structures, discussed in Section~\ref{sec:deformations} \cite{Hofman:2000ce,Raghavendran:2019zdq}. We can match an operator integrated over the D-brane worldvolume with a B-model field constant along the $\bC^2$ directions. Such a constant vev will deform the equations of motion of the B-model in a compatible manner, so that the deformed cohomology on the gauge theory side matches the deformed space of field configurations.

In order to interpret the $\lambda$-bracket holographically, recall that
$\{\cO {}_\lambda \cdot \}$ is the variation of the BRST differential due to an extra interaction of the form
\begin{equation}
    \int \cO e^{\lambda \cdot w} d^2 w \, .
\end{equation}
If we know the B-model interpretation of an $\cO$ insertion, as a form $\alpha_\cO(z-w)$ with distributional support at $w$ in the $\bC^2$ directions, the integrated version of $\cO$ should correspond to
\begin{equation}
    \alpha^\lambda_\cO \equiv \int \alpha_\cO(z-w) e^{\lambda \cdot w} d^2 w \, .
\end{equation}
For example,
\begin{equation}
    \int \partial \left[ (v_i x^i)^n\, dz_+ \wedge dz_- \delta(z-w) \right] e^{\lambda \cdot w} d^2 w  = \partial \left[(v_i x^i)^n e^{\lambda \cdot z}\, dz_+ \wedge dz_- \right]\, .
\end{equation}
Next, the variation of BRST transformations in the B-model due to this background is
\begin{equation}
    \delta Q \beta = \{\alpha^\lambda_\cO, \beta\}
\end{equation}
using the interaction bracket for the B-model, defined by mapping $\alpha^\lambda_\cO$ to a polyvector by contracting with $\Omega$ and then acting on $\beta$ by standard Lie bracket.\footnote{Translating the operator to $w$ corresponds to $\alpha_\cO(z-w)$, so that $\alpha_{\partial_\pm \cO} = -\partial_\pm \alpha_\cO$. The bases of Section~\ref{sec:closed} identify $\partial^k \delta(z)$ with $\partial^k$ of the operator; the resulting signs $(-1)^k$ are irrelevant there but matter for the $\lambda$ bracket.}

We expect the holographic match between $\{a{}_\lambda b\}$ and $\{\alpha^\lambda_a, \alpha_b\}$ to be essentially automatic, see \cite{1812.09257,2306.01039,2411.00760} for closely related statements. Restricting to the $Y$ factor of the geometry, the relation between the natural brackets on $HC^\bullet(A)$
and the B-model bracket on fields in $Y$ is well-known \cite{Kontsevich:1997vb}. Here we have a minor, albeit interesting, generalization of that statement: $HC^\bullet(A[z_+,z_-])$ is equipped with a $\lambda$ bracket which is quasi-isomorphic to $\{\alpha^\lambda_a, \alpha_b\}$. It would be interesting to give a formal proof of this statement. 

The deformations of Section~\ref{sec:deformations} only require $\lambda = 0$. Then $\alpha^0_{\delta \cI}$ is constant along $\bC^2$, and contracting it with $\Omega$ gives a polyvector $\Pi$ which acts on the forms of Section~\ref{sec:closed} as
\begin{equation}
\mathcal{O} \mapsto \partial [\Pi \mathcal{O}] . \label{Pi-action}
\end{equation}
For a single node, the couplings of Table~\ref{tab:deformations} give
\begin{equation}
    \Pi = M x_3\, \partial_1 \wedge \partial_2 + \kappa\, \partial_1 \wedge \partial_2 \wedge \partial_3 \wedge \partial_z \, . \label{Pi-single}
\end{equation}
For instance, the mass term $\frac{M}{2}\Tr (\phi^3)^2$ corresponds to $\partial[\frac{M}{2} x_3^2\, dz_+ \wedge dz_- \delta(z)]$, whose integrated version $M x_3\, dx_3 \wedge dz_+ \wedge dz_-$ is the contraction of $\Omega$ with $M x_3\, \partial_1 \wedge \partial_2$. This bivector is a Poisson structure on $\bC^3$, whose quantization reproduces the F-term relations of the deformed superpotential, which set $[\phi^1,\phi^2]$ proportional to $M \phi^3$ and make $\phi^3$ central: a superpotential mass corresponds to a non-commutative deformation of the geometry.

Similarly, the Chern-Simons deformation $\delta Q b_{aa} = \kappa_{aa} \partial c_{aa}$ can be identified with some deformation of the $(Y \times \bC)_B$ B-model background. For example, consider $A = \bC[\theta_1, \theta_2, \theta_3]$ so we are working in flat space. It is well-known that a Chern-Simons term in a D2 brane action can be induced by a Romans mass deformation, i.e. the background generated by a D8 brane \cite{Green:1996bh,Bergshoeff:1996ui,Gaiotto:2009mv}. Upon twisting, a D8 brane wrapping $\bC^4 \times \bR$ gives a delta-function source in the transverse direction of $\bR^2_A$. This sources a constant value of the form ``1'' in the closed string field,
i.e. the polyvector $\Omega_{\bC^4}^{-1} = \partial_1 \wedge \partial_2 \wedge \partial_3 \wedge \partial_z$. This closed string field modifies $A[z]$ by the differential $z \mapsto \theta_1 \theta_2 \theta_3$ of Section~\ref{sec:master}, which is precisely dual to $\delta Q b = \partial_z c$.

For more general $A$ and $Y$ we expect a more general $\sum_a \kappa_{aa} \omega_{aa} \partial_z$ with $\omega_{aa}$ being a collection of B-model vevs in $Y$. Some linear combination of the $\kappa_{aa}$ will be the Romans mass, and other linear combinations will represent other fluxes. For example, in the case of ABJM, discussed in Section~\ref{sec:enhanced}, the sum of CS levels and thus the Romans mass is $0$, and the remaining combination is a twisted version of $F_2$ flux through a two-cycle in the geometry \cite{Aganagic:2009zk,Gaiotto:2009mv}.

For two nodes, the polyvectors become matrices acting on the untwisted and twisted sectors of Section~\ref{sec:two-nodes}: $M_+$ and $\kappa_+$ act within the untwisted sector, while $M_-$ and $\kappa_-$, which are odd under the exchange of the two nodes, map it to the twisted sector supported at $x_1 = x_2 = 0$. They are twisted-sector closed-string backgrounds, in agreement with the interpretation of $\kappa_-$ as a twisted $F_2$ flux.

A deformation preserves a subsector of Section~\ref{sec:closed} only if its polyvector does. The mass bivector involves $x_3$ and maps the Schur sector out of itself, as expected for the ${\cal N}=1$ Leigh-Strassler theory, while it preserves the non-derivative sector. The Chern-Simons polyvector removes the $dz$ of the non-derivative classes, so this sector is not preserved in 3d theories with Chern-Simons couplings.

\subsection{Planar corrections and backreaction}\label{sec:planar}

In the gauge theory, both $Q$ and the $\lambda$ bracket will receive quantum corrections. Novel brackets with more than two entries will also appear, e.g. a triple $\lambda$-bracket $\{A {}_{\lambda_1} B {}_{\lambda_2} C\}$ appears at 1-loop \cite{Gaiotto:2024gii,Budzik:2025zvu},
and the 1-loop corrections to $Q$ and to the $\lambda$ bracket take the form
$\{\cI {}_{0} \cI {}_{0} \cO\}$ and $\{\cI {}_{0} A {}_{\lambda} B\}$ respectively.
The loop corrections can be organized by the degree of planarity. At 1-loop, we have planar contributions which scale as $N \hbar$ compared to tree level.

In the dual B-model setup, we now have a back-reaction we denote as $N \hbar \omega^Y_\BM \Omega^Y$. The notation recalls the fact that for $Y = \bC^3$ the back-reaction is proportional to the Bochner-Martinelli kernel $\omega_\BM$ \cite{1812.09257,2306.01039}, such that $\bar \partial \omega_\BM = \delta^{(6)}(x)$.

On both sides, these modifications can be encoded in a formal deformation problem. In the gauge-theory side, we can study the planar part of a BRST anomaly due to a general deformation
\begin{equation}
    \sum_i g_i \int \cO_i(w) e^{\lambda_i \cdot w} d^2 w \, .
\end{equation}
In the B-model side we can look for classical solutions of the equations of motion
\begin{equation}
    \bar \partial \beta + \{\beta, \beta\}=0
\end{equation}
for
\begin{equation}
    \beta = N \hbar \omega^Y_\BM \Omega^Y + \sum_i g_i \alpha_{\cO_i}^{\lambda_i} + \cdots
\end{equation}
where the ellipsis denotes terms which decay fast enough at infinity, perturbatively in the $g_i$.
It would be quite interesting to match these two deformation problems, as anticipated in \cite{2306.01039} for holomorphic BF theory. The comparison with the supergravity spectra in Appendix~\ref{sec:checks} suggests that, for the Leigh-Strassler and conifold theories, the planar corrections do not lift any of the single-trace classes at large $N$.

\section{Enhanced supersymmetry}\label{sec:enhanced}
For specific choices of $Y_{\mathrm{ADE}}$ and $\kappa_{aa}$, the 3d ${\cal N}=3$ theories of Section~\ref{sec:deformations} have enhanced SUSY: ${\cal N}=4$ \cite{Gaiotto:2008sd,Hosomichi:2008jd,Imamura:2008dt}  or ABJM's ${\cal N}=6$ \cite{Aharony:2008ug}. To see this happen in the twisted theories it is useful to integrate away some fields, i.e. map $A$ to a quasi-isomorphic $A_\infty$ algebra which makes the symmetries manifest.

The case of ABJM is rather straightforward. The starting point is a two-node quiver gauge theory with adjoint fields $[\phi]_{11}$ and $[\phi]_{22}$, the vectormultiplet scalars, and bifundamental fields $[\phi^i]_{12}$ and $[\phi^i]_{21}$ forming hypermultiplets, with
\begin{equation}
    W = \epsilon_{ij} \Tr [\phi]_{11} [\phi^i]_{12} [\phi^j]_{21} + \epsilon_{ij} \Tr [\phi]_{22} [\phi^i]_{21} [\phi^j]_{12}.
\end{equation}
In 4d this is an ${\cal N}=2$ SCFT. Turning on Chern-Simons couplings $\kappa_{11} = -\kappa_{22} = \kappa$ together with the mass $\frac{\kappa}{2} \Tr([\phi]_{11}^2) - \frac{\kappa}{2} \Tr([\phi]_{22}^2)$, i.e.\ $M_{aa} = \kappa_{aa}$ in Table~\ref{tab:deformations}, and integrating $\phi$'s away gives
\begin{equation}
    W = -\frac{1}{2\kappa} \Tr [(\epsilon_{ij} [\phi^i]_{12} [\phi^j]_{21})^2 - (\epsilon_{ij} [\phi^i]_{21} [\phi^j]_{12})^2]
\end{equation}
which simplifies to
\begin{equation}
    W = -\frac{1}{2\kappa} \epsilon_{ij} \epsilon_{kl} \Tr ([\phi^i]_{12} [\phi^k]_{21} [\phi^j]_{12} [\phi^l]_{21})
\end{equation}
of the theory associated to D-branes at the tip of a conifold \cite{Klebanov:1998hh}, with enhanced $SU(2) \times SU(2)$ global symmetry acting separately on the two sets of bifundamental fields.

As the superpotential is now quartic, the new presentation uses an $A_\infty$ algebra which has ternary operations. The analogue of the ${\cal N}=3$ supercharge $\mathcal{Q}$ must still be present, if more complicated. It is not hard to see that the supercurrent operator generating $\mathcal{Q}$ is linear in both types of bifundamental fields, contracted by an $\epsilon$ tensor. Because of the enhanced $SU(2) \times SU(2)$ global symmetry, it must be promoted to a quadruplet of operators $\mathcal{Q}^{ij}$. This is of course completely analogous to the original proof of SUSY enhancement in ABJM \cite{Aharony:2008ug}.

Due to the alignment with B-model structures (Section~\ref{sec:backgrounds}), this discussion suggests that there is a deformation $X$ of the $Y \times \bC$ B-model background, with $Y$ being the conifold, which enjoys the $OSp(4|2)$ residual superconformal symmetry of ABJM and such that D-branes placed in $X_B \times \bR^2_A$ support the HT twist of the ABJM theory. It would be interesting to lift this to a full IIA supergravity background.

A similar analysis is possible for theories of type $A_{2n-1}$, circular quivers
with $2n$ nodes. Alternating CS levels give a 3d ${\cal N}=4$ enhancement \cite{Gaiotto:2008sd,Hosomichi:2008jd,Imamura:2008dt}, visible from a $U(1)$ enhancement of the superpotential.

\section{Quivers with a single node}
\label{sec:one-node}
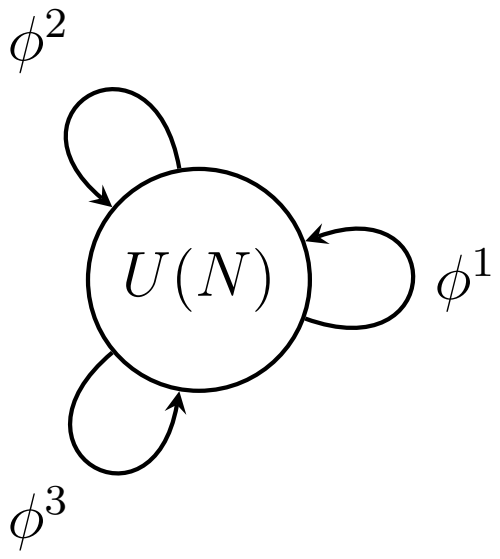
\begin{figure}[h]
\centering
\begin{tikzpicture}[>=stealth, thick]
    \node[draw, circle, minimum size=1.3cm] (A) at (0,0) {$U(N)$};

    \draw[->] (A.340) to[out=-20, in=20, looseness=5]
        node[right] {$\phi^1$} (A.20);

    \draw[->] (A.100) to[out=100, in=140, looseness=5]
        node[above left] {$\phi^2$} (A.140);

    \draw[->] (A.220) to[out=220, in=260, looseness=5]
        node[below left] {$\phi^3$} (A.260);
\end{tikzpicture}
\caption{A verbose quiver diagram with one node and three adjoint chiral multiplets --- they have been labelled by their scalar components. For the right superpotential, this describes $\mathcal{N} = 4$ Super Yang-Mills in 4d or $\mathcal{N} = 8$ Super Yang-Mills in 3d.}
\label{fig:quiver1}
\end{figure}

This section will solve for cyclic cohomologies in the simplest theories that fall under our formalism. The starting point is a stack of $N$ Dp-branes having transverse space $\mathbb{R}^{9 - p}$ which is a cone over $S^{8 - p}$. We will consider $p = 2$ in type IIA and $p = 3$ in type IIB. Both of these lead to the single-node quiver in Figure \ref{fig:quiver1} and the highly symmetric superpotential
\begin{equation}
W = \text{Tr}([\phi^1, \phi^2] \phi^3) \label{superpot1}
\end{equation}
whose deformations are our primary interest.
Its undeformed cyclic cohomology was described in Section~\ref{sec:closed}.

In the D3-brane case, the worldvolume theory described by Figure \ref{fig:quiver1} and equation \eqref{superpot1} is 4d $\mathcal{N} = 4$ Super Yang-Mills, which is conformal. The algebra appearing in the cyclic cohomology is $A[z_+, z_-] = \mathbb{C}[z_+, z_- | \theta_1, \theta_2, \theta_3]$, with the master field \eqref{master-field}. The worldvolume theory for D2-branes is instead 3d $\mathcal{N} = 8$ Super Yang-Mills. In the IR, this flows to ABJM theory at $k = 1$ which is dual to M-theory and outside the reach of the 't Hooft expansion \cite{Itzhaki:1998dd,Aharony:2008ug,1007.4861,1103.3548}. Most of our calculations will avoid this situation by adding a Chern-Simons term. Nevertheless, it is straightforward to compute the cyclic cohomology for this setup in the UV, with the algebra $A[z] = \mathbb{C}[z | \theta_1, \theta_2, \theta_3]$.

As in Section~\ref{sec:deformations}, we consider a supercharge of the form $Q_0 + g Q_1$, where $Q_1$ acts on the forms of Section~\ref{sec:closed} as in \eqref{Pi-action}, and classes are corrected or lifted according to the descent procedure \eqref{descent}. Each form translates into an explicit single-trace operator through \eqref{basis-str-3d} and \eqref{basis-str-4d}.

\subsection{Chern-Simons term in 3d}
A straightforward example is the Chern-Simons term, which adds $\frac{\kappa}{2} \text{Tr}(c\, \partial_z c)$ to the interaction $\cI$. Equivalently, the differential acts according to
\begin{align}
& \{ Q_0 + \kappa Q_1, \Phi \} = \Phi^2 + \kappa \theta_1 \theta_2 \theta_3 \partial_z \Phi \nonumber \\
& \Pi = \kappa \partial_1 \wedge \partial_2 \wedge \partial_3 \wedge \partial_z,
\end{align}
which can be used to deform the $\kappa = 0$ cohomology of Section~\ref{sec:closed}. Although it will not be necessary to do so here, one could alternatively imagine solving for $\partial c(z)$, which is proportional to $\kappa^{-1}$, and re-inserting it into the differential.

Taking a more pedestrian approach, we can immediately limit our attention to particular forms. For $Q_1$ to act non-trivially on \eqref{f-type1} and \eqref{g-type1}, a necessary condition is that $f(x)$ be a 2-form and $g(x)$ be a 3-form. For these top-degree choices,
\begin{align}
& \partial [f_{ij}(x) dx_i \wedge dx_j \wedge dz \delta(z)] \mapsto \pm \kappa \partial [\partial_k f_{ij}(x) \delta(z)] \nonumber \\
& \partial [g_{123}(x) dx_1 \wedge dx_2 \wedge dx_3 \partial_z^{n - 1} \delta(z)] \mapsto \kappa \partial [g_{123}(x) \partial_z^n \delta(z)] \label{q1-cs}
\end{align}
where $k$ is the index in $\{1, 2, 3\}$ that is not $i$ or $j$.
The descent truncates right away because the output of this map is never $Q_0$-exact --- it is contained in the set of classes given by \eqref{g-type1}. More precisely, such a class is in the image if and only if $g(x)$ is a 0-form. This gives a complete description of the new cohomology: the elements of $HC^\bullet(\mathbb{C}[z | \theta_1, \theta_2, \theta_3])$ specified by $f(x) \in \Omega^{0,0}(\mathbb{C}^3) \oplus \Omega^{1,0}(\mathbb{C}^3)$ and $g(x) \in \Omega^{1,0}(\mathbb{C}^3) \oplus \Omega^{2,0}(\mathbb{C}^3)$ survive with no corrections. Everything else lifts.

\subsection{Superpotential mass in 3d}
Giving a mass to one of the chiral multiplets leads to the superpotential
\begin{equation}
W = \text{Tr}([\phi^1, \phi^2] \phi^3) + \frac{M}{2} \text{Tr}[(\phi^3)^2]
\end{equation}
and the differential
\begin{align}
& \{ Q_0 + M Q_1, \Phi \} = \Phi^2 + M \theta_1 \theta_2 \partial_3 \Phi \nonumber \\
& \Pi = M x_3 \partial_1 \wedge \partial_2.
\end{align}
A complete solution for the cyclic cohomology is possible again but it is more involved due to the broken symmetry. We will compute it via the most direct method which keeps $\phi^3$ as its own variable rather than using it to generate three-fold products. The relation between these approaches is discussed in Appendix \ref{sec:checks}. For now, we will proceed through each possible form degree of $f(x)$ in \eqref{f-type1} and $g(x)$ in \eqref{g-type1}, using subscripts to label components as in
\begin{equation}
\sum_{i = 1}^3 h_i(x) dx_i, \quad \sum_{i < j} h_{ij}(x) dx_i \wedge dx_j
\end{equation}
where convenient.

First let $f(x)$ be a 0-form, thus making it a polynomial $F(x_1, x_2, x_3)$ with no constant term. This clearly results in a $Q_1$-closed 2-form but one more restriction is needed to make it not exact. For some 1-form $\hat{f}(x)$,
\begin{equation}
\partial [\hat{f}(x) \wedge dz \delta(z)] \mapsto \partial [x_3 (\partial_1 \hat{f}_2(x) - \partial_2 \hat{f}_1(x))] \wedge dz \delta(z) \label{exactness-check1}
\end{equation}
under $Q_1$. Any monomial in $F(x)$ with at least one power of $x_3$ can be written as the term being hit by $\partial$ in \eqref{exactness-check1}. We therefore parameterize these cohomology classes with $f(x) \in \mathbb{C}[x_1, x_2]/\mathbb{C}$.

Next, if $f(x)$ is a non-closed 1-form, we can write $F(x_1, x_2, x_3) dx_3$ as a candidate. Any term with $dx_1$ or $dx_2$ can be discounted for one of two reasons. Either it differs from the candidate already considered by an exact term or it becomes proportional to proportional to $dx_1 \wedge dx_2$ under $\partial$ and therefore fails to be $Q_1$-closed. In the latter case, the $Q_1$-action is a 1-form proportional to $dz \delta(z)$ which cannot be $Q_0$-exact. Using $F(x_1, x_2, x_3) dx_3$, there is a similar restriction as before. Given a 2-form $\hat{f}(x)$,
\begin{align}
& \partial [\hat{f}(x) \wedge dz \delta(z)] \mapsto \partial [x_3 (\partial_3 \hat{f}_{12}(x) + \partial_2 \hat{f}_{31}(x) + \partial_1 \hat{f}_{23}(x)) dx_3 \wedge dz \delta(z)] \label{exactness-check2}
\end{align}
is the effect of $Q_1$. The parts of $F(x) dx_3$ with at least one $x_3$ power therefore lead to a $Q_1$-exact form and we find that $f(x) \in dx_3 \mathbb{C}[x_1, x_2]/\mathbb{C}$ labels a class. One can equivalently trade $dx_3$ for $x_3 \partial$ in this expression, which is exactly what we would find by running this argument on a closed 1-form instead.

The last possibility is for $f(x)$ to be a 2-form, resulting in the full four-fold wedge product with a coefficient of $F(x_1, x_2, x_3)$. This time, the polynomial needs to be independent of $x_1$ and $x_2$ for the $Q_1$-action to vanish. Taking stock so far,
\begin{equation}
\partial [F(x_1, x_2) dz \delta(z)], \quad \partial [x_3 \partial F(x_1, x_2) \wedge dz \delta(z)], \quad x_3^k dx_1 \wedge dx_2 \wedge dx_3 \wedge dz \delta(z) \label{f-type2}
\end{equation}
for $F(x_1, x_2) \in \mathbb{C}[x_1, x_2]/\mathbb{C}$ and $k \geq 0$ are all of the survivors which can be written as \eqref{f-type1}.

Turning to $g(x)$, the three families above will turn out to be joined by six more. Taking the (possibly constant) 0-form $F(x_1, x_2, x_3)$, we clearly get something closed. For a 1-form $\hat{g}(x)$, the exactness check
\begin{equation}
\partial [\hat{g}(x) \partial_z^{n - 1} \delta(z)] \mapsto \partial [x_3 (\partial_1 \hat{g}_2(x) - \partial_2 \hat{g}_1(x)) \partial_z^{n - 1} \delta(z)] \label{exactness-check3}
\end{equation}
then tells us to keep $F(x_1, x_2, x_3)$ if and only if there is no $x_3$ dependence.

Letting $g(x)$ be a 1-form next, an obvious possibility is for it to be $\partial F(x_1, x_2)$. This results in a $z$ derivative of the $f(x) = F(x_1, x_2)$ class. To find the other solutions, we can refer to \eqref{exactness-check3} and see that $Q_1$-closure requires $\partial_1 g_2(x) - \partial_2 g_1(x)$ to vanish. The Poincar\'{e} lemma then guarantees that each Taylor coefficient of $g(x)$, when expanded in $x_3$, is the gradient of some $F^{(k)}(x_1, x_2)$. Given a 2-form $\hat{g}(x)$, the $Q_1$-action
\begin{align}
\partial [\hat{g}(x) \partial_z^{n - 1} \delta(z)] &\mapsto \partial [x_3 (\partial_3 \hat{g}_{12}(x) + \partial_2 \hat{g}_{31}(x) + \partial_1 \hat{g}_{23}(x)) dx_3 \partial_z^{n - 1} \delta(z)] \nonumber \\
&+ \partial [x_3 \hat{g}_{12}(x) dz \partial_z^n \delta(z)] \label{closure-check}
\end{align}
can be similarly expanded to arrive at
\begin{align}
& \sum_{k = 0}^\infty \partial [x_3^k \hat{g}^{(k)}(x) \partial_z^{n - 1} \delta(z)] \mapsto
\sum_{k = 0}^\infty x_3^{k + 1} \partial [\partial_1 \hat{g}^{(k)}_{23}(x) + \partial_2 \hat{g}^{(k)}_{31}(x)] \wedge dx_3 \partial_z^{n - 1} \delta(z) \nonumber \\
&+ \sum_{k = 0}^\infty x_3^{k + 1} (\partial_1 \hat{g}^{(k)}_{23}(x) + \partial_2 \hat{g}^{(k)}_{31}(x)) dx_3 \wedge dz \partial_z^n \delta(z) + \sum_{k = 0}^\infty (k + 1) x_3^k \hat{g}^{(k)}_{12}(x) dx_3 \wedge dz \partial_z^n \delta(z) \nonumber \\
&+ \sum_{k = 0}^\infty x_3^{k + 1} \partial \hat{g}^{(k)}_{12}(x) \wedge dz \partial_z^n \delta(z). \label{exactness-check4}
\end{align}
If $\hat{g}_{12}^{(0)}(x) = 0$, we can tune $\hat{g}_{23}^{(k)}(x)$ and $\hat{g}_{31}^{(k)}(x)$ to make the middle line of \eqref{exactness-check4} disappear. With this choice, the remaining lines both depend on $\hat{g}_{12}^{(k)}(x)$. Changing notation, we can write this function as $F^{(k + 1)}(x_1, x_2)$ to see that all but the first two gradients referenced above lead to exact forms.

When $g(x)$ is a 2-form, we can set it to $\partial F(x_1, x_2) \wedge dx_3$ to realize $z$ derivatives of the classes labelled by $f(x) = F(x_1, x_2) dx_3$ or equivalently $f(x) = x_3 \partial F(x_1, x_2)$. The other solutions, which look somewhat different, may be found by setting the right hand side of \eqref{closure-check} to zero. This shows that, when $g(x)$ is not closed, $g_{12}(x)$ and $\partial_3 g_{12}(x) + \partial_2 g_{31}(x) + \partial_1 g_{23}(x)$ are functions of $x_3$ only. With this enforced, the rest of the $Q_1$-closure condition reads $g_{12}(x) = x_3 [\partial_1 g_{23}(x) + \partial_2 g_{31}(x)]$. A basis of solutions can be written as $\{ G_k(x), G'_k(x) | k \geq 0 \}$ where
\begin{equation}
G_k(x) = x_3^k [x_3 dx_1 \wedge dx_2 - x_2 dx_1 \wedge dx_3], \quad G'_k(x) = x_3^k [x_3 dx_1 \wedge dx_2 + x_1 dx_2 \wedge dx_3]. \label{gk-sol}
\end{equation}
Despite the two families, it is sufficient to only keep the first one. This is because the difference between them is $x_3^k \partial (x_1 x_2) \wedge dx_3$. This leads to a $Q_1$-exact form for $k \geq 1$ since
\begin{align}
\partial [x_1 x_2 x_3^{k - 1} dx_1 \wedge dx_2 \wedge dx_3 \partial_z^{n - 1} \delta(z)] \mapsto \partial [x_3^k \partial(x_1 x_2) \wedge dx_3 \partial_z^{n - 1} \delta(z)].
\end{align}
For $k = 0$, the difference has already been accounted for by the function $F(x_1, x_2) = x_1 x_2$.

Finally, it is easy to show that a 3-form $g(x)$ must be independent of $x_1$ and $x_2$ for the resulting undeformed class to still be $Q_1$-closed. This means that it can be written as a linear combination of the $\partial G_k(x)$. We can now summarize the classes of type \eqref{g-type1} which stay in the cohomology. The ones which translate \eqref{f-type2} away from $z = 0$ are
\begin{equation}
\partial [\partial F(x_1, x_2) \partial_z^{n - 1} \delta(z)], \quad \partial [\partial F(x_1, x_2) \wedge dx_3 \partial_z^{n - 1} \delta(z)], \quad \partial [\partial G_k(x) \partial_z^{n - 1} \delta(z)]. \label{g-type2}
\end{equation}
The other ones are
\begin{equation}
\partial [F(x_1, x_2) \partial_z^{n - 1} \delta(z)], \quad \partial [x_3 \partial F(x_1, x_2) \partial_z^{n - 1} \delta(z)], \quad \partial [G_k(x) \partial_z^{n - 1} \delta(z)]. \label{g-type3}
\end{equation}
For the first entry in \eqref{g-type3}, $F(x_1, x_2) \in \mathbb{C}[x_1, x_2]$. All other entries have $F(x_1, x_2) \in \mathbb{C}[x_1, x_2]/\mathbb{C}$ and $k \geq 0$.

\subsection{Both at the same time}
All of the ingredients are now in place to consider the two deformations together
\begin{equation}
W = \text{Tr}([\phi^1, \phi^2]\phi^3) + \frac{M}{2} \text{Tr}[(\phi^3)^2]
\end{equation}
together with the Chern-Simons term $\frac{\kappa}{2} \text{Tr}(c\, \partial_z c)$ in $\cI$. We will set the mass and Chern-Simons levels to be equal (in this normalization), which is the ${\cal N}=3$ point of Section~\ref{sec:deformations}, to arrive at the supersymmetric looking
\begin{align}
& \{ Q_0 + \kappa Q_1, \Phi \} = \Phi^2 + \kappa \theta_1 \theta_2 (\partial_3 + \theta_3 \partial_z) \Phi \nonumber \\
&\Pi = \kappa x_3 \partial_1 \wedge \partial_2 + \kappa \partial_1 \wedge \partial_2 \wedge \partial_3 \wedge \partial_z
\end{align}
but $M = -\kappa$ is equivalent and very little would change away from $M = |\kappa|$.

Compared to the superpotential with $M$ alone, there is only one pair of lifted classes for each $z$ derivative order. Looking at the top-degree forms from the previous calculation, the quadrivector produces
\begin{align}
x_3^k dx_1 \wedge dx_2 \wedge dx_3 \wedge dz \partial_z^n \delta(z) \mapsto \partial [x_3^k \partial_z^n \delta(z)]. \label{correction1}
\end{align}
When $k = 0$, we have no choice but to remove both the source and the image. Conversely, $k > 0$ allows us to find a correction on the next page. Calling the right hand side of \eqref{correction1} $Q_1 \mathcal{O}_0$, we can find a witness which makes this exact with respect to the bivector. Specifically,
\begin{align}
\partial [x_3^{k - 1} x_1 dx_2 \partial_z^n \delta(z)] \mapsto \partial [x_3^k \partial_z^n \delta(z)].
\end{align}
The expression on the left hand side, which could also have been written with $x_1 \leftrightarrow x_2$, is our $\mathcal{O}_1$ and the descent procedure stops after this.

To conclude, the cohomology based on the bivector alone undergoes three changes when the quadrivector is turned on. The first is that $k$ becomes strictly positive for \eqref{f-type2} and \eqref{g-type2}. The second is that their top-degree elements are replaced by
\begin{equation}
x_3^k dx_1 \wedge dx_2 \wedge dx_3 \wedge dz \partial_z^n \delta(z) - \partial [x_3^{k - 1} x_1 dx_2 \partial_z^n \delta(z)]. \label{descent-correction}
\end{equation}
The third is that $F(x_1, x_2) \in \mathbb{C}[x_1, x_2]/\mathbb{C}$ without exceptions.

\subsection{Superpotential mass in 4d}
The superpotential
\begin{equation}
W = \text{Tr}([\phi^1, \phi^2] \phi^3) + \frac{M}{2} \text{Tr}[(\phi^3)^2],
\end{equation}
which we previously studied in 3d, also makes sense in 4d. In the IR it flows to the Leigh-Strassler SCFT \cite{hep-th/9503121,Freedman:1999gp,Pilch:2000fu}. The only difference is that the master field appearing in
\begin{align}
& \{ Q_0 + M Q_1, \Phi \} = \Phi^2 + M \theta_1 \theta_2 \partial_3 \Phi \nonumber \\
& \Pi = M x_3 \partial_1 \wedge \partial_2 \label{non-loop-q1}
\end{align}
now depends on two bosonic co-ordinates. Equivalently, the bivector acts on the forms \eqref{one-4d-class} and \eqref{tricky-4d-class}.

In the derivation of \eqref{f-type2}, which found the admissible $f(x)$, the $dz$ insertion was purely a spectator. Replacing it with $dz_+ \wedge dz_-$ here immediately yields non-derivative classes based on
\begin{align}
f(x) \in \{ F(x_1, x_2), x_3 \partial F(x_1, x_2), G_k(x) \}. \label{f-type3}
\end{align}
Next, the analogue of \eqref{g-type2} is
\begin{align}
g_\pm(x), h(x) \in \{ \partial F(x_1, x_2), \partial F(x_1, x_2) \wedge dx_3, \partial G_k(x) \}. \label{g-type4}
\end{align}
The $g_\pm(x)$ give rise to classes which act on those from \eqref{f-type3} with $z_\pm$ derivatives. It is then easily checked that the new forms generated by letting $h(x)$ run over the same values are independent cohomology classes. Finally, the arguments leading to \eqref{g-type3} only require slight modifications to deal with $dz_\pm$ and unsurprisingly lead to
\begin{align}
g_\pm(x), h(x) \in \{ F(x_1, x_2), x_3 \partial F(x_1, x_2), G_k(x) \}. \label{g-type5}
\end{align}
as the only other solutions. 

It is worth noting that $\partial$ puts the elements of \eqref{g-type4} in one-to-one correspondence with those of \eqref{f-type3} and \eqref{g-type5}. This fact allows the cyclic cohomology of this 4d theory to be rewritten compactly as the span of
\begin{align}
\partial_+^m \partial_-^n \partial [f(x) \wedge \zeta \delta(z)] \label{convenient-tower}
\end{align}
where $\zeta$ runs over $\{ 1, dz_+, dz_-, dz_+ \wedge dz_- \}$. To turn this spanning set into a basis, the only relation to account for is
\begin{equation}
\partial_+^{m + 1} \partial_-^n \partial [dz_+ \delta(z)] + \partial_+^m \partial_-^{n + 1} \partial [dz_- \delta(z)] = 0. \label{convenient-relation}
\end{equation}
For the pure mass deformation in 3d, \eqref{convenient-tower} provides a basis right away. For the pure Chern-Simons deformation, it is slightly less convenient. The towers can still be expressed as \eqref{convenient-tower} but whether $\zeta$ is allowed to be $1$, $dz$ or both depends on the form degree of $f(x)$. Finally, this structure breaks for the mixed deformation since the classes in \eqref{descent-correction} do not have a well defined form degree at all.

A useful exercise, which we do in Appendix \ref{sec:partition-functions}, is to write refined partition functions for all of the cohomologies enumerated in this section. In Appendix \ref{sec:checks}, we make a comparison between \eqref{convenient-tower} and the supergravity results of \cite{Pilch:2000fu, Bobev:2020lsk}. Even though \eqref{non-loop-q1} is a tree-level supercharge, the two agree once traces of a single field are removed. Appendix~\ref{sec:checks} also gives explicit trace representatives for several towers, including the non-derivative ones.

\section{Quivers with two nodes}
\label{sec:two-nodes}
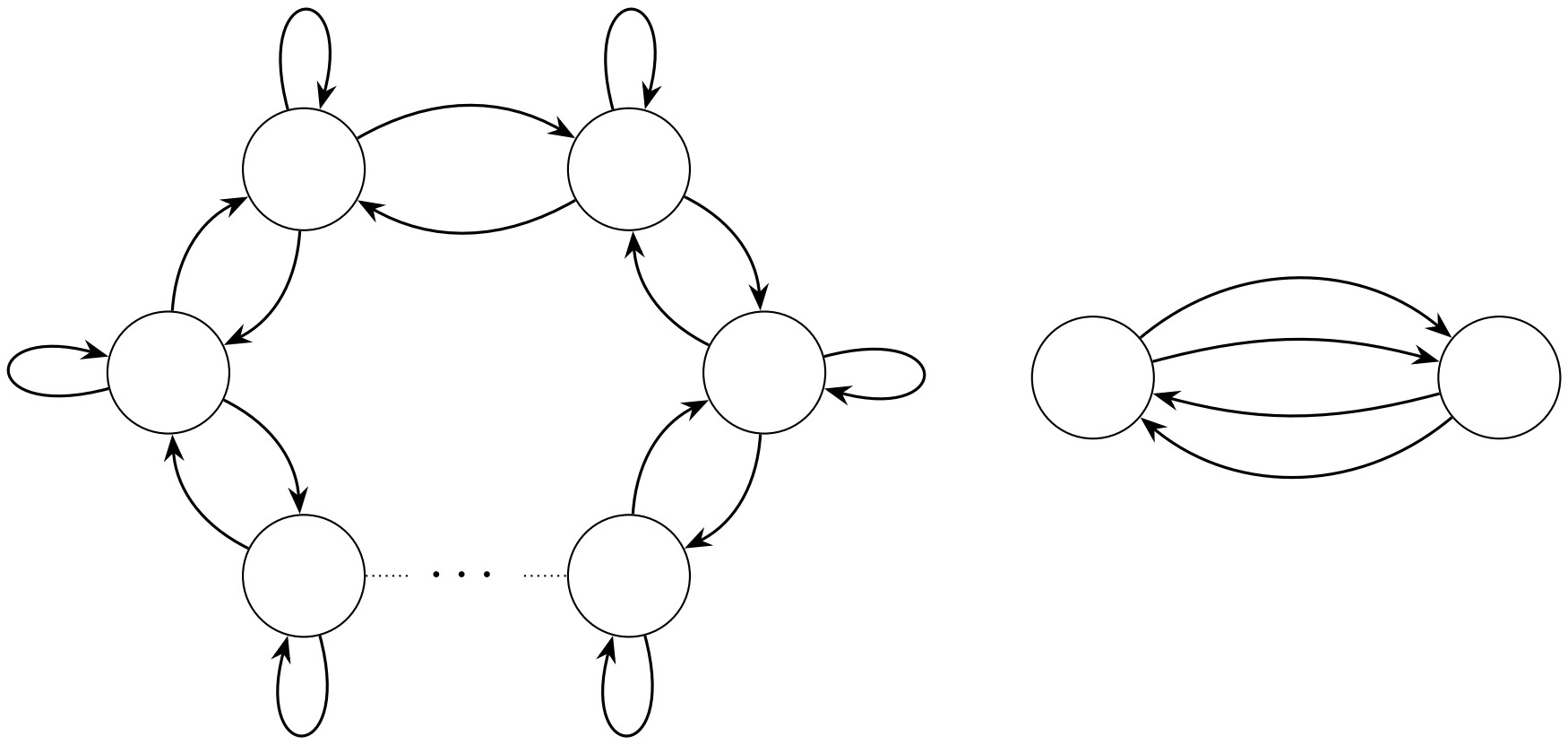
\begin{figure}[h]
\centering
\begin{tikzpicture}[
    vertex/.style={circle,draw,minimum size=9mm},
    arrow/.style={-{Stealth[length=2mm]},semithick},
    every loop/.style={arrow,min distance=10mm,looseness=7}
]
\node[vertex] (a) at (-1.2, 1.5) {};
\node[vertex] (b) at ( 1.2, 1.5) {};
\node[vertex] (c) at ( 2.2, 0)   {};
\node[vertex] (d) at ( 1.2,-1.5) {};
\node[vertex] (e) at (-1.2,-1.5) {};
\node[vertex] (f) at (-2.2, 0)   {};

\foreach \u/\v in {a/b,b/c,c/d,e/f,f/a}{
    \draw[arrow] (\u) to[bend left=30] (\v);
    \draw[arrow] (\v) to[bend left=30] (\u);
}

\path
    (a) edge[loop above] (a)
    (b) edge[loop above] (b)
    (c) edge[loop right] (c)
    (d) edge[loop below] (d)
    (e) edge[loop below] (e)
    (f) edge[loop left]  (f);

\node (dots) at (0,-1.5) {$\cdots$};
\draw[densely dotted] (e) -- (dots);
\draw[densely dotted] (dots) -- (d);
\end{tikzpicture}
\quad
\begin{tikzpicture}[
    vertex/.style={circle,draw,minimum size=9mm},
    arrow/.style={-{Stealth[length=2mm]},semithick}
]
\node[vertex] (a) at (0,0) {};
\node[vertex] (b) at (3,0) {};

\draw[arrow] (a) to[bend left=15] (b);
\draw[arrow] (a) to[bend left=40] (b);
\draw[arrow] (b) to[bend left=15] (a);
\draw[arrow] (b) to[bend left=40] (a);
\path (current bounding box.south) ++(0,-2cm);
\end{tikzpicture}
\caption{The cyclic quiver on the left with $r$ nodes arises from branes probing an $A_{r - 1}$ singularity. With the standard cubic superpotential, the SUSY this preserves is $\mathcal{N} = 2$ in 4d and $\mathcal{N} = 4$ in 3d. Deformations can then be used to reach theories such as ABJM and the conifold. Their quivers, shown on the right, are not quite the $r = 2$ case of the cyclic quiver. This is because the massive adjoint chiral multiplets have been integrated out.}
\label{fig:quiver2}
\end{figure}

We can now discuss the extent to which similar results carry over to a wider class of theories, specifically those that are engineered by placing Dp-branes on singularities. When the singular geometries arise from an orbifold action, the action of the orbifold group on the Chan-Paton factors leads to the presence of multiple gauge groups. Importantly, the gauge group of the worldvolume theory takes a product form even at the superconformal fixed point, thereby leading to a multi-node quiver. If one were to stay in flat space, the only way to get multiple factors would be to separate particular Dp-branes from the rest of the stack. It is well known that this produces a Coulomb branch point in a theory whose quiver still has one node.

In the theories of the previous section, we noted that three-fold letter products can appear in the differential --- morally, one integrates out fields that enter linearly. Quiver gauge theories make it especially straightforward to realize higher operations in a physical context because bifundamental matter fields must alternate. If one limits herself to only these representations, namely $F \otimes F$ and $\bar{F} \otimes \bar{F}$, there is no binary product like the Lie bracket anymore. Allowed multiplications should instead be viewed as compositions of the ternary product $(F \otimes F) \times (\bar{F} \otimes \bar{F}) \times (F \otimes F) \to F \otimes F$. Of course it is also possible to introduce adjoint matter in hopes of simplifying this structure. A theorem of \cite{math/0606241} shows that higher operations can indeed be hidden in this way so that they once again only appear after enough fields have been integrated out, as for the ABJM theory in Section~\ref{sec:enhanced}. The setup we consider below will take care of this automatically.

In the brane construction of interest (with $p  = 2$ in type IIA and $p = 3$ in type IIB again), the transverse space is $\mathbb{R}^{5 - p} \times \mathbb{C}^2 / \Gamma$ where $\Gamma$ is a discrete subgroup of $SU(2)$. We will discuss $\Gamma = \mathbb{Z}_r$ in more detail while referring to \cite{hep-th/9603167} for the full ADE classification. In this case, the geometric action is
\begin{equation}
(z_1, z_2) \mapsto ( \omega z_1, \omega^{-1} z_2), \quad \omega \equiv e^{2 \pi i / r}. \label{orbifold-action}
\end{equation}
For the chiral multiplets, in what would otherwise be a $U(N)$ Super Yang-Mills theory, the orbifold action is more interesting. To determine it, we will give each open string $|\Gamma|$ times as many Chan-Paton labels as before. Intuitively, once \eqref{orbifold-action} is non-trivial, a brane and a chamber of the covering space are both needed to specify where an endpoint lives. Keeping track of how the chambers are permuted leads to
\begin{equation}
(\phi^1, \phi^2, \phi^3) \mapsto ( \omega \gamma \phi^1 \gamma^{-1}, \omega^{-1} \gamma \phi^2 \gamma^{-1}, \gamma \phi^3 \gamma^{-1}), \quad \gamma \equiv \text{diag}(1, \omega, \dots, \omega^{r - 1}). \label{covering-space}
\end{equation}
The components left invariant by \eqref{covering-space} are in one-to-one correspondence with the arrows in Figure \ref{fig:quiver2}. More generally, the quiver has the same shape as an extended Dynkin diagram of ADE type. The superpotential can be projected accordingly to give
\begin{align}
W = \sum_{a, b, c} \text{Tr}([\phi^i]_{ab} [\phi^j]_{bc} [\phi]_{ca}) \epsilon_{ij} \label{superpot-2node}
\end{align}
where $[\phi]$ is diagonal and the bifundamental fields mimic the Dynkin diagram. In the cyclic case, the non-zero $[\phi^1]_{ab}$ have $a - b = 1$ and the non-zero $[\phi^2]_{ab}$ have $b - a = 1$. The resulting theory preserves 8 supercharges and once again has a BPS sector which can be described in terms of some master fields. It is convenient to arrange them into the matrix $\Phi = (\Phi_{ab})$.\footnote{The two-node notation of \cite{2512.23603} trades indices for bars by writing
$
\begin{pmatrix}
\Phi \bar{\Phi} & \Phi \Phi \\ \bar{\Phi} \bar{\Phi} & \bar{\Phi} \Phi
\end{pmatrix}
$.
We will continue to write indices in this work.} Since the ghosts are associated with adjoint gauge degrees of freedom, diagonal and off-diagonal entries for allowed edges necessarily have a different form.
\begin{align}
\Phi_{aa}(z, \theta) &= c_{aa}(z) + [\phi]_{aa}(z) \theta_3 + \frac12 \epsilon^{ij} [\psi]_{aa}(z) \theta_i \theta_j + b_{aa}(z) \theta_1 \theta_2 \theta_3 \nonumber \\
\Phi_{ab}(z, \theta) &= [\phi^i]_{ab}(z) \theta_i + \epsilon^{ij} [\psi_j]_{ab}(z) \theta_3 \theta_i
\end{align}
In this notation, the superpotential \eqref{superpot-2node} is equivalent to
\begin{equation}
\{ Q, \Phi(z, \theta) \} = \Phi(z, \theta)^2, \quad \Phi(0) = 0
\end{equation}
once again.\footnote{This time, the form which most naturally restores the coupling dependence is $\{ Q, \Phi \} = \Phi G \Phi$ where $G = \text{diag} \left ( g^{(1)}_{\text{YM}}, \dots, g^{(r)}_{\text{YM}} \right )$.}
We can formally write $\Phi(z, \theta)$ as an element of $\mathfrak{gl}_N(A[z])$ where $A = A_{\mathrm{2d}}[\theta_3]$ with $A_{\mathrm{2d}} = \mathbb{C}[\theta_1, \theta_2]_\Gamma$. The subscript indicates invariance under
\begin{equation}
\Phi(z, \theta_1, \theta_2, \theta_3) \mapsto \gamma \Phi(z, \omega^{-1} \theta_1, \omega \theta_2, \theta_3) \gamma^{-1} \label{master-orbifold}
\end{equation}
where we note that the conjugation from \eqref{covering-space} has been paired with the dual of \eqref{orbifold-action}. When $\Gamma = \mathbb{Z}_2$ for instance, this is the simple statement that diagonal (off-diagonal) entries are even (odd) in the $\theta_i$. This $A[z]$ is the algebra upon which our cyclic cohomology calculations will be based.

As for B-model states in 4d and A/B-model states in 3d, which express cohomology classes in the language of forms, one prescription is obvious. We can take single-node expressions like \eqref{f-type1} and \eqref{g-type1}, restrict them to be even under
\begin{equation}
x_i \leftrightarrow -x_i, \quad dx_i \leftrightarrow -dx_i, \quad i = 1, 2, \label{form-sign-flip}
\end{equation}
and convert them to traces using \eqref{basis-str-3d}. It is clear that \eqref{master-orbifold} will be respected since traces are invariant under a change of basis. The classes found in this way comprise the untwisted sector of $HC^\bullet(A[z])$ and we will write them as
\begin{align}
\left ( \partial [f(x) \wedge dz \delta(z)], 0 \right ), \quad \left ( \partial [g(x) \partial_z^{n - 1} \delta(z)], 0 \right )
\end{align}
to leave room for twisted sector elements in the second position.
The forms which belong here lead to a different type of trace not described by \eqref{basis-str-3d}. Specifically, they produce twisted traces which are defined to have an insertion of $\gamma$. The transformations \eqref{master-orbifold} and \eqref{form-sign-flip} are equivalent for both types of traces, twisted or not. On the other hand, invariance under this transformation is not enough to ensure that inserting $\gamma$ keeps a given trace in the cohomology of $Q$.

The necessary restrictions were derived in \cite{math/0206256} but we can give a less formal derivation along the following lines. First, a telescoping identity for traces depending on $(z, \theta)$ yields
\begin{equation}
Q \text{Tr}(\gamma w) = \text{Tr}(\gamma [\Phi(z, \theta_1, \theta_2, \theta_3) - \Phi(z, -\theta_1, -\theta_2, \theta_3)] w) \label{twisted-proof1}
\end{equation}
where $w$ is a word in the letters $\partial_1 \Phi$, $\partial_2 \Phi$, $\partial_3 \Phi$ and $\partial_z \Phi$. We will also use an identity for graded symmetric traces evaluated at $(z, \theta) = (0, 0)$. Specifically,
\begin{equation}
\text{STr}(\gamma w) \bigl |_0 = 0 \label{twisted-proof2}
\end{equation}
unless $w$ only involves $\partial_3 \Phi$ and $\partial_z \Phi$. This is a consequence of the fact that $\gamma$ anti-commutes with $\phi^1$ and $\phi^2$. If at least one of them is present, we can move $\gamma$ past the first such occurrence to pick up a sign and then use cyclicity to make the trace start with $\gamma$ again. Even though this generically changes the ordering of the letters placed after $\gamma$, the symmetrization ensures that another term will bring in this same ordering with the opposite sign. To enumerate the twisted sector, there are now three cases to treat. First, consider $\partial_3^q \partial_z^p \text{STr}(\gamma w) \bigl |_0$. This trace is closed whether or not $w$ contains $\partial_1 \Phi$ and $\partial_2 \Phi$ but these letters must be absent for it to be non-zero. Second, consider $\partial_1 \partial_3^q \partial_z^p \text{STr}(\gamma w) \bigl |_0$. Due to \eqref{twisted-proof2}, the terms obtained by distributing $\partial_1$ will make this vanish unless $w$ contains exactly one $\partial_2 \Phi$ and no $\partial_1 \Phi$. These conditions make it easy to see that the trace cannot be closed. Due to the outer $\partial_1$, \eqref{twisted-proof1} becomes
\begin{equation}
2 \sum_\sigma (-1)^{\#} \text{Tr}(\gamma \partial_1 \Phi \sigma(w)) \bigl |_0 \label{twisted-proof3}
\end{equation}
where $\sigma$ permutes the letters in $w$ and accounts for statistics. By inspection, moving $\gamma$ past either of the two letters that anti-commute with it does not produce a term which lies elsewhere in the sum. Finally, consider $\partial_1 \partial_2 \partial_3^q \partial_z^p \text{STr}(\gamma w) \bigl |_0$. The non-vanishing condition now requires $\partial_1 \Phi$ and $\partial_2 \Phi$ to appear in $w$ either once each or zero times each. Either way, the $Q$-action is a sum of
\begin{equation}
2 \sum_\sigma (-1)^{\#} \left [ \text{Tr}(\gamma \partial_1 \Phi \sigma(w_2)) + \text{Tr}(\gamma \partial_2 \Phi \sigma(w_1)) \right ] \bigl |_0 \label{twisted-proof4}
\end{equation}
terms where $w_i$ has $\partial_i$ in one extra place compared to $w$. This is non-zero for the same reason as \eqref{twisted-proof3} for the choices of $w$ which only have $\partial_3 \Phi$ and $\partial_z \Phi$. When $w$ has $\partial_1 \Phi$ and $\partial_2 \Phi$ as well, some of the $w_1$ and $w_2$ terms generated by the Leibniz rule will inevitably contain $\partial_1 \partial_2 \Phi$, thus making it apparent that \eqref{twisted-proof4} is still non-zero.

The conclusion above is that only the simplest of the three cases yields a valid class in the twisted sector. This can be summarized by writing $HC^\bullet(A[z])$ as the cohomology of the complex
\begin{equation}
\left ( \mathbb{C}[\partial_z, x_1, x_2, x_3, u | dz, dx_1, dx_2, dx_3]^{\mathbb{Z}_2} \delta_{\mathbb{C}^3} \oplus \mathbb{C}[\partial_z, x_3, u | dz, dx_3] \delta_{\mathbb{C}^3}, u\partial \right ).
\end{equation}
The monomials
\begin{equation}
x_3^m dx_3^q
\end{equation}
in the second summand map to
\begin{align}
f(x) &\leftrightarrow \partial_3^q \text{STr}[\gamma (\partial_3 \Phi)^m] \bigl |_0 \nonumber \\
g(x) &\leftrightarrow \partial_3^q \partial_z^{n - 1} \text{STr}[\gamma (\partial_z \Phi) (\partial_3 \Phi)^m] \bigl |_0.
\end{align}
Although we have only written one holomorphic co-ordinate in these results for ease of notation, the version with two is completely analogous. It has
\begin{align}
& \left ( \partial [(f(x_1, x_2, x_3) + f(-x_1, -x_2, x_3)) \wedge dz_+ \wedge dz_- \delta(z)], 0 \right ) \label{fgh-type-untwisted} \\
& \left ( \partial [(g_+(x_1, x_2, x_3) + g_+(-x_1, -x_2, x_3)) \wedge dz_+ \partial_+^m \partial_-^{n - 1} \delta(z)], 0 \right ), \quad m \geq 0, n \geq 1 \nonumber \\
& \left ( \partial [(g_-(x_1, x_2, x_3) + g_-(-x_1, -x_2, x_3)) \wedge dz_- \partial_+^{m - 1} \delta(z)], 0 \right ), \quad m \geq 1 \nonumber \\
& \left ( \partial [(h(x_1, x_2, x_3) + h(-x_1, -x_2, x_3)) \partial_+^{m - 1} \partial_-^{n - 1} \delta(z)], 0 \right ), \quad m, n \geq 1 \nonumber
\end{align}
in the untwisted sector,
\begin{align}
& \left ( 0, \partial [f(x_3) \wedge dz_+ \wedge dz_- \delta(z)] \right ) \label{fgh-type-twisted} \\
& \left ( 0, \partial [g_+(x_3) \wedge dz_+ \partial_+^m \partial_-^{n - 1} \delta(z)] \right ), \quad m \geq 0, n \geq 1 \nonumber \\
& \left ( 0, \partial [g_-(x_3) \wedge dz_- \partial_+^{m - 1} \delta(z)] \right ), \quad m \geq 1 \nonumber \\
& \left ( 0, \partial [h(x_3) \partial_+^{m - 1} \partial_-^{n - 1} \delta(z)] \right ), \quad m, n \geq 1 \nonumber
\end{align}
in the twisted sector, and
\begin{align}
f(x) &\leftrightarrow \partial_3^q \text{STr}[\gamma (\partial_3 \Phi)^m] \bigl |_0 \\
g_+(x) &\leftrightarrow \partial_3^q \partial_+^m \partial_-^{n - 1} \text{STr}[\gamma (\partial_- \Phi) (\partial_3 \Phi)^m] \bigl |_0 \nonumber \\
g_-(x) &\leftrightarrow \partial_3^q \partial_+^{m - 1} \text{STr}[\gamma (\partial_+ \Phi) (\partial_3 \Phi)^m] \bigl |_0 \nonumber \\
h(x) &\leftrightarrow \partial_3^q \partial_+^{m - 1} \partial_-^{n - 1} \text{STr}[\gamma (\partial_+ \Phi) (\partial_- \Phi) (\partial_3 \Phi)^m] \bigl |_0 \nonumber
\end{align}
as the new trace dictionary. It is also straightforward to state what happens when quotienting by a more general subgroup of $SU(2)$. In this case, there are as many sectors as conjugacy classes. Each one fixes a locus in $(x_1, x_2)$ space and this restriction must be applied to the forms.
Superpotential deformations of these theories, discussed for example in \cite{hep-th/0204045, 2611.25021}, can be analyzed using the steps that we will now demonstrate for $\mathbb{Z}_2$.

\subsection{Chern-Simons terms in 3d}
With independent Chern-Simons levels at the two nodes, the superpotential
\begin{align}
W = \text{Tr}([\phi]_{11} [\phi^i]_{12} [\phi^j]_{21} + [\phi]_{22} [\phi^i]_{21} [\phi^j]_{12}) \epsilon_{ij}
\end{align}
is supplemented by the Chern-Simons terms $\frac12 \text{Tr}(\kappa_{11} c_{11} \partial_z c_{11} + \kappa_{22} c_{22} \partial_z c_{22})$ in $\cI$. This can also be expressed as
\begin{align}
& \{ Q_0 + \kappa Q_1, \Phi \} = \Phi^2 + \kappa \theta_1 \theta_2 \theta_3 \partial_z \Phi \nonumber \\
& \Pi = \kappa_+ \begin{pmatrix} \partial_1 \wedge \partial_2 \wedge \partial_3 \wedge \partial_z & 0 \\ 0 & 0 \end{pmatrix} + \kappa_- \begin{pmatrix} 0 & 0 \\ \partial_1 \wedge \partial_2 \wedge \partial_3 \wedge \partial_z & 0 \end{pmatrix}
\end{align}
where $\kappa = \text{diag}(\kappa_{11}, \kappa_{22})$ and $\kappa_\pm = \frac{\kappa_{11} \pm \kappa_{22}}{2}$. The matrix structure in the second line reflects the fact that untwisted classes stay in the untwisted sector for equal levels and they are sent to the twisted sector for opposite levels. Twisted classes always stay closed. We should also keep in mind that the lower left quadrivector also applies the restriction $x_1 = x_2 = 0$.

The cohomology for $\kappa_- = 0$ is easiest to discuss first because it completely mirrors the one-node case --- if a class is specified by $f(x) \in \Omega^{2,0}(\mathbb{C}^3)$ or $g(x) \in \Omega^{3,0}(\mathbb{C}^3)$, $Q_1$ maps it to one which is specified by $g(x) \in \Omega^{0,0}(\mathbb{C}^3)$. The latter classes are not $Q_0$-exact so this indeed describes a lifting. As such, $f(x) \in \Omega^{0,0}(\mathbb{C}^3) \oplus \Omega^{1,0}(\mathbb{C}^3)$ and $g(x) \in \Omega^{1,0}(\mathbb{C}^3) \oplus \Omega^{2,0}(\mathbb{C}^3)$ are what remain. The $\kappa_+ = 0$ deformation has only slight differences. In this case, it is the twisted sector where the full tower of 0-forms lifts, not the untwisted sector. As for untwisted classes which lift, we can specify them with $f(x) \in \Omega^{2,0}(\mathbb{C}^3)$ and $g(x) \in \Omega^{3,0}(\mathbb{C}^3)$ again but we must also demand that they survive after $x_1 = x_2 = 0$ is imposed. Note that this can happen when $f(x)$ itself has a first-order zero on this locus.

The reader may have noticed that the cyclic cohomology for generic $\kappa_\pm$ is very similar to the $\kappa_- = 0$ one. In particular, the top-degree untwisted forms which lift are exactly the same. A slight difference is that the 0-forms which pair with them receive an $O(\kappa_-)$ correction to become linear combinations of twisted and untwisted classes. This phenomenon will also be a feature of the mass deformations.

\subsection{Adjoint superpotential masses in 3d}
If we now give masses to both adjoint chiral multiplets, the superpotential becomes
\begin{equation}
W = \text{Tr}([\phi]_{11} [\phi^i]_{12} [\phi^j]_{21} + [\phi]_{22} [\phi^i]_{21} [\phi^j]_{12}) \epsilon_{ij} + \frac12 \text{Tr}(M_{11} [\phi]^2_{11} + M_{22} [\phi]^2_{22}).
\end{equation}
The differential corresponding to this is
\begin{align}
& \{ Q_0 + M Q_1, \Phi \} = \Phi^2 + M \theta_1 \theta_2 \partial_3 \Phi \nonumber \\
& \Pi = M_+ \begin{pmatrix} x_3 \partial_1 \wedge \partial_2 & 0 \\ 0 & 0 \end{pmatrix} + M_- \begin{pmatrix} 0 & 0 \\ x_3 \partial_1 \wedge \partial_2 & 0 \end{pmatrix}
\end{align}
in terms of $M = \text{diag}(M_{11}, M_{22})$ and $M_\pm = \frac{M_{11} \pm M_{22}}{2}$. As with the Chern-Simons deformation, we can see that twisted sector classes can only lift by becoming exact.

Starting with $M_- = 0$, the full undeformed cohomology survives in the twisted sector. A basis for the surviving untwisted sector can be economically written as $\{(\partial_z^n \mathcal{O}, 0) | n \geq 0 \}$ where $\mathcal{O}$ is one of
\begin{align}
& \partial [F(x_1, x_2) \delta(z)], & \quad & \partial [x_3 \partial F(x_1, x_2) \delta(z)], & \quad & \partial [G_k(x) \delta(z)] \label{mass-equal} \\
& \partial [\partial F(x_1, x_2) \delta(z)], & \quad & \partial [\partial F(x_1, x_2) \wedge dx_3 \delta(z)], & \quad & \partial [\partial G_k(x) \delta(z)], \nonumber
\end{align}
$G_k(x)$ is the form from \eqref{gk-sol} and $k \geq 0$. In the first entry of \eqref{mass-equal}, $F(x_1, x_2) \in \mathbb{C}[x_1, x_2]^{\mathbb{Z}_2}$, otherwise $F(x_1, x_2) \in \mathbb{C}[x_1, x_2]^{\mathbb{Z}_2}/\mathbb{C}$. Letting $g(x)$ ($f(x)$) run over the forms obtained by removing $\partial$ and $\delta(z)$ from all six (the top three) elements provides an equivalent presentation of the cohomology. The derivation of this proceeds exactly as in the one-node case.

When $M_+ = 0$ instead, the cohomology starts to show new features. Going through the possibilities for $f(x)$ in the untwisted sector, a 0-form produces a class which does not involve $dx_1 \wedge dx_2$. It is therefore trivially $Q_1$-closed. One can reach the same conclusion by letting $f(x)$ be a 2-form. In this case, using the bivector to strip off $dx_1 \wedge dx_2$ yields a form which is killed by the twisted $\partial$ because it has top degree on the fixed locus. Therefore, consider a 1-form and write
\begin{equation}
\partial [f(x) \wedge dz \delta(z)] \mapsto \partial[x_3(\partial_1 f_2(0, 0, x_3) - \partial_2 f_1(0, 0, x_3)) \wedge dz \delta(z)]. \label{opposite-mass1}
\end{equation}
Since the $x_3$ dependence is polynomial, the difference inside has to vanish for this form to be $Q_1$-closed. This allows us to solve for the $f(x)$ which make the right hand side of \eqref{opposite-mass1} non-zero. They are generated by $x_2 F_1(x_3) dx_1$ and $x_1 F_2(x_3) dx_2$ modulo the cases where $F_1(x_3) = F_2(x_3)$. These right hand sides show that all twisted sector classes labelled by $f(x)$ will lift.

The analysis of $g(x)$ classes begins with the same observation --- when $g(x)$ has the minimal or maximal form degree, it yields a class which is automatically $Q_1$-closed. The closure condition on a 1-form $g(x)$ is also similar. For
\begin{equation}
\partial [g(x) \partial_z^{n - 1} \delta(z)] \mapsto \partial[x_3(\partial_1 g_2(0, 0, x_3) - \partial_2 g_1(0, 0, x_3)) \partial_z^{n - 1} \delta(z)] \label{opposite-mass2}
\end{equation}
to be non-zero, $g(x)$ must be a linear combination of $x_2 F_1(x_3) dx_1$ and $x_1 F_2(x_3) dx_2$ where $F_1(x_3) \neq F_2(x_3)$. The difference is that this leaves $(0, \partial [\partial_z^{n - 1} \delta(z)])$ in the twisted sector unlifted. Finally, taking $g(x)$ to be a 2-form,
\begin{align}
\partial [g(x) \partial_z^{n - 1} \delta(z)] \mapsto \partial[(g_{12}(0, 0, x_3) + x_3 \partial_2 g_{13}(0, 0, x_3) - x_3 \partial_1 g_{23}(0, 0, x_3)) dx_3 \partial_z^{n - 1} \delta(z)].
\end{align}
To make this non-zero, $g(x)$ can be any linear combination of the forms $F_{12}(x_3) dx_1 \wedge dx_2$, $x_2 F_{13}(x_3) dx_1 \wedge dx_3$ and $x_1 F_{23}(x_3) dx_2 \wedge dx_3$ unless $F_{12}(x_3) + x_3 F_{13}(x_3) - x_3 F_{23}(x_3) = 0$. By adjusting this linear combination, all top-degree forms in the twisted sector can be made to lift.

As anticipated, very little additional work is needed to handle generic $M_\pm$. The pattern for this case follows $M_- = 0$ because the same untwisted classes lift by failing to be $Q_1$-closed. The classes that become $Q_1$-exact should now be seen as neither twisted nor untwisted because they are non-trivial linear combinations. This can be obtained as an $O(M_-)$ correction from the descent procedure.

\subsection{Both at the same time}
The combined deformation
\begin{align}
W &= \text{Tr}([\phi]_{11} [\phi^i]_{12} [\phi^j]_{21} + [\phi]_{22} [\phi^i]_{21} [\phi^j]_{12}) \epsilon_{ij} \\
&+ \frac12 \text{Tr}(M_{11} [\phi]^2_{11} + M_{22} [\phi]^2_{22}) \nonumber
\end{align}
together with the Chern-Simons terms $\frac12 \text{Tr}(\kappa_{11} c_{11} \partial_z c_{11} + \kappa_{22} c_{22} \partial_z c_{22})$ in $\cI$, is also interesting considering the specializations of it which lead to enhanced SUSY. The differential is
\begin{align}
& \{ Q_0 + Q_1, \Phi \} = \Phi^2 + M \theta_1 \theta_2 \partial_3 \Phi + \kappa \theta_1 \theta_2 \theta_3 \partial_z \Phi \nonumber \\
& \Pi = \begin{pmatrix} M_+ x_3 \partial_1 \wedge \partial_2 + \kappa_+ \partial_1 \wedge \partial_2 \wedge \partial_3 \wedge \partial_z & 0 \\ 0 & 0 \end{pmatrix} + \begin{pmatrix} 0 & 0 \\ M_- x_3 \partial_1 \wedge \partial_2 + \kappa_- \partial_1 \wedge \partial_2 \wedge \partial_3 \wedge \partial_z & 0 \end{pmatrix} \nonumber
\end{align}
where we have kept all parameters general.

It should not be surprising that the calculation is easiest when the mass is turned on first. Starting with $(M_+, M_-, \kappa_+, \kappa_-) = (M_+, 0, 0, 0)$ and activating $\kappa_+$, the Chern-Simons deformation
\begin{align}
(x_3^k dx_1 \wedge dx_2 \wedge dx_3 \wedge dz \partial_z^n \delta(z), 0) \mapsto (\partial [x_3^k \partial_z^n \delta(z)], 0) \label{correction2}
\end{align}
tells us to add a correction so that
\begin{align}
(x_3^k dx_1 \wedge dx_2 \wedge dx_3 \wedge dz \partial_z^n \delta(z) - \partial [x_3^{k - 1} x_1 dx_2 \partial_z^n \delta(z)], 0) \mapsto (0, 0). \label{correction3}
\end{align}
This correction exists whenever $k > 0$ so this reproduces our previous result. Namely that a top-degree tower with $k = 0$ and a bottom-degree tower that is constant on $\mathbb{C}^3$ pair up to lift.

When taking $(M_+, M_-, \kappa_+, \kappa_-) = (0, M_-, 0, 0)$ and activating $\kappa_-$, the analogous action is
\begin{align}
(F(x) dx_1 \wedge dx_2 \wedge dx_3 \wedge dz \partial_z^n \delta(z), 0) \mapsto (0, \partial [F(0, 0, x_3) \partial_z^n \delta(z)]). \label{correction4}
\end{align}
Note, however, that all non-constant terms in the Taylor expansion of $F(0, 0, x_3)$ yield representatives that are already exact with respect to the pure mass. To make \eqref{correction4} only produce the constant term (the entire twisted sector of the cohomology we are deforming), we can apply a correction to the left-hand side.
\begin{align}
(F(x) dx_1 \wedge dx_2 \wedge dx_3 \wedge dz \partial_z^n \delta(z) - \partial [(F(0, 0, x_3) - F(0)) \partial_z^n \delta(z)], 0) \mapsto (0, \partial [F(0) \partial_z^n \delta(z)]) \label{correction5}
\end{align}
The structure of this page is now apparent. If $F(0) = 0$, the class on the left-hand side stays in the cohomology and we observe the necessary correction. If $F(0) \neq 0$, we instead observe a lifting which eliminates the full twisted tower. The untwisted tower that pairs with it is a gauge choice since many $F(x)$ coefficients on the left-hand side of \eqref{correction5} have the same $F(0)$. Differences between valid choices have no constant terms and are therefore closed. For $M_- = \kappa_-$, this is the ABJM theory of Section~\ref{sec:enhanced}.

We can also mix the signs of $M$ and $\kappa$. By starting with $(M_+, M_-, \kappa_+, \kappa_-) = (M_+, 0, 0, 0)$ and turning on $\kappa_-$, the action \eqref{correction2} looks almost the same except it yields $\partial [x_3^k \partial_z^n \delta(z)]$ in the twisted sector. There is consequently no untwisted 2-form which can cancel it after being hit with $M_+$. This same inability to correct appears when taking $(M_+, M_-, \kappa_+, \kappa_-) = (0, M_-, 0, 0)$ and adding $\kappa_+$. The target $\partial [F(0, 0, x_3) \partial_z^n \delta(z)]$ is now untwisted so everything that was corrected before has no choice but to lift.

This analysis covers all cases in which two parameters from $(M_+, M_-, \kappa_+, \kappa_-)$ vanish. A few simple observations allow us to get down to just one. First, we have seen that the $(0, M_-, \kappa_+, 0)$ cohomology has already lost all of the top-forms on which a second Chern-Simons deformation could possibly act. We are therefore justified in referring to this as the $(0, M_-, \kappa_+, \kappa_-)$ cohomology. Second, the exact same logic applies to $(M_+, 0, 0, \kappa_-)$. It can immediately be upgraded to $(M_+, 0, \kappa_+, \kappa_-)$ because everything is already in the kernel of the new quadrivector.
It can also be upgraded to $(M_+, M_-, 0, \kappa_-)$ because closure under $M_+$ implies closure under $M_-$. It is only the converse that can fail due to the restriction to the fixed locus. As a result, $(M_+, M_-, \kappa_+, 0)$ is the only new cyclic cohomology with three couplings.
We can reach it via $M_-$ by noticing that the corrected classes of \eqref{correction3} now lift. The presence of $M_-$ turns the correction into
\begin{align}
(x_3^k dx_1 \wedge dx_2 \wedge dx_3 \wedge dz \partial_z^n \delta(z) - \partial [x_3^{k - 1} x_1 dx_2 \partial_z^n \delta(z)], 0) \mapsto (0, -\partial [x_3^k \partial_z^n \delta(z)]). \label{correction6}
\end{align}
All top-degree forms therefore disappear and they do so by pairing with 1-forms which can be written in terms of representatives in the twisted sector.

We finally come to $(M_+, M_-, \kappa_+, \kappa_-)$ where one of two things can happen. If the couplings are generic, it can be reached trivially by turning on $\kappa_-$. This quadrivector has no effect because it acts on a cohomology which does not contain top-degree forms to begin with. Another possibility is a conspiracy of parameters which prevents us from applying the deformations successively. We saw in \eqref{correction6} that a correction term, whose coefficient can be reinstated as $\kappa_+ / M_+$, had a non-trivial action under the $M_-$ deformation. Can the twisted class, proportional to $\kappa_+ M_- / M_+$, be cancelled by something with non-trivial action under $\kappa_-$? It can, resulting in
\begin{align}
(x_3^k dx_1 \wedge dx_2 \wedge dx_3 \wedge dz \partial_z^n \delta(z) - \kappa_+ M_+^{-1} \partial [x_3^{k - 1} x_1 dx_2 \partial_z^n \delta(z)], 0) \mapsto (0, 0), \label{correction7}
\end{align}
but only if $\kappa_+ M_- = \kappa_- M_+$, i.e.\ $\kappa_{11}/M_{11} = \kappa_{22}/M_{22}$, which includes the ${\cal N}=3$ theories $M_{aa} = \kappa_{aa}$ of Section~\ref{sec:deformations}. This aligned case saves the above classes from lifting and yields a cohomology equivalent to that of $(M_+, 0, \kappa_+, 0)$.

\subsection{Adjoint superpotential masses in 4d}
For the last calculations, we will return to
\begin{equation}
W = \text{Tr}([\phi]_{11} [\phi^i]_{12} [\phi^j]_{21} + [\phi]_{22} [\phi^i]_{21} [\phi^j]_{12}) \epsilon_{ij} + \frac12 \text{Tr}(M_{11} [\phi]^2_{11} + M_{22} [\phi]^2_{22})
\end{equation}
and
\begin{align}
& \{ Q_0 + M Q_1, \Phi \} = \Phi^2 + M \theta_1 \theta_2 \partial_3 \Phi \nonumber \\
& \Pi = M_+ \begin{pmatrix} x_3 \partial_1 \wedge \partial_2 & 0 \\ 0 & 0 \end{pmatrix} + M_- \begin{pmatrix} 0 & 0 \\ x_3 \partial_1 \wedge \partial_2 & 0 \end{pmatrix}
\end{align}
except in 4d. The bivector now acts on classes of the form \eqref{fgh-type-untwisted}.

Following the arguments that we used for one node, the admissible choices for $f(x)$ are the same in 3d and 4d. Similarly, the 4d $g_\pm(x)$ and $h(x)$ run over the same forms as the 3d $g(x)$. When $M_- = 0$, this immediately implies
\begin{align}
f(x) \in & \{ F(x_1, x_2), x_3 \partial F(x_1, x_2), G_k(x) \} \\
g_\pm(x), h(x) \in & \{ F(x_1, x_2), x_3 \partial F(x_1, x_2), G_k(x), \partial F(x_1, x_2), \partial F(x_1, x_2) \wedge dx_3, \partial G_k(x) \} \nonumber
\end{align}
where the $F(x_1, x_2)$ on its own is allowed to have a constant term whereas the rest are in $\mathbb{C}[x_1, x_2]^{\mathbb{Z}_2}/\mathbb{C}$. Sorting them into the translation towers
\begin{equation}
(\partial_+^m \partial_-^n \partial [f(x) \wedge \zeta \delta(z)], 0) \label{untwisted-tower}
\end{equation}
for $\zeta \in \{ 1, dz_+, dz_-, dz_+ \wedge dz_- \}$ naturally requires the relation \eqref{convenient-relation}.

The $M_+ = 0$ deformation follows the same rule for how $f(x)$, $g_\pm(x)$ and $h(x)$ are assigned. The classes cannot be arranged into towers as nice as \eqref{untwisted-tower} so we give the following parameterization in terms of $F(x) \in \mathbb{C}[x_1, x_2, x_3]^{\mathbb{Z}_2}$, $F'(x) \in \mathbb{C}[x_1, x_2, x_3]^{\mathbb{Z}_2}/\mathbb{C}$, $F''(x) \in \mathbb{C}[x_1, x_2, x_3]^{\mathbb{Z}_2}/\mathbb{C}[x_3]$ and $F'''(x) \in \mathbb{C}[x_1, x_2, x_3]^{\mathbb{Z}_2} / \mathbb{C}[x_1, x_2]^{\mathbb{Z}_2}$. Without $z_\pm$ derivatives, we have
\begin{equation}
f(x) \in \{ F'(x), F''(x) dx_3, F''(x) (x_1 dx_2 - x_2 dx_1), F'''(x) dx_1 \wedge dx_2 \}.
\end{equation}
With $z_\pm$ derivatives,
\begin{align}
g_\pm(x), h(x) \in \{ F(x) dx_3, F''(x) (x_1 dx_2 - x_2 dx_1), \partial_1 F''(x) dx_1 + \partial_2 F''(x) dx_2 \}
\end{align}
are the 1-forms,
\begin{align}
g_\pm(x), h(x) \in & \{ \partial [F''(x) dx_3], F''(x) dx_1 \wedge dx_2, \\
& F(x) (x_1 dx_2 - x_2 dx_1) \wedge dx_3 - 2x_3 F(0,0,x_3) dx_1 \wedge dx_2 \} \nonumber
\end{align}
are the 2-forms, and we also consider $\Omega^{0,0}(\mathbb{C}^3)^{\mathbb{Z}_2} \oplus \Omega^{3,0}(\mathbb{C}^3)^{\mathbb{Z}_2}$.
By finding the classes missing from these lists and seeing how they are paired, it becomes clear that only $\{ (0, \partial_+^m \partial_-^n \partial [\delta(z)]) | m, n \geq 0 \}$ and $\{ (0, \partial_+^m \partial_-^n dz_+ \wedge dz_- \delta(z)) | m + n \geq 1 \}$ remain in the twisted sector.

It is the $M_+ = 0$ case above which corresponds to the conifold theory of \cite{Klebanov:1998hh}. As in the one-node case, it is possible to count the weakly-coupled classes with a refined partition function and find a match with the strongly-coupled partition function which is known holographically \cite{Ceresole:1999zs}. These are done in Appendices~\ref{sec:partition-functions} and~\ref{sec:checks} respectively.

\section{Conclusion}\label{sec:con}

This work has examined particular aspects of supersymmetric local operators in gauge theories. Their mathematical structure becomes more tractable at large $N$, being described by cyclic cohomology. In these types of problems, computing the cohomology at tree-level can be viewed as a first step toward a more general understanding. We used the tree-level match between single-trace BPS operators and B-model closed strings, and between superpotential and Chern-Simons couplings and deformations of the B-model background (Section~\ref{sec:fourd}), to organize the calculation. More strikingly, our results suggest that the single-trace cohomology of superconformal theories with string duals could be robust against planar corrections.
For the tree-level computations, we focused on the worldvolume theories of D2 and D3 branes exploring the tip of certain CY cones --- those which are perturbatively connected to $\mathbb{C} \times \mathbb{C}^2/\Gamma$ \cite{hep-th/9603167, Kachru:1998ys, Lawrence:1998ja}. This common geometric origin made it efficient to move from one case to the next by following the deformations charted in Figure \ref{fig:paths}. The lifted and unlifted classes could be expressed in a compact way, unifying and extending previous calculations that were inspired by early successes of AdS/CFT \cite{Romelsberger:2005eg, hep-th/0510251, Nakayama:2005mf, Gadde:2010en, 1305.6314}.

The techniques described here are applicable to several other problems which should be pursued.
\begin{itemize}
\item The all-orders supercharge of \cite{2611.24160} sets the stage for studies of planar corrections to cyclic cohomology classes. It would be interesting to match them with the B-model backreaction of Section~\ref{sec:planar}, to determine the conditions under which single-trace classes are protected, and to identify a precise mechanism for the absence of lifting observed for the Leigh-Strassler and conifold theories.
\item Comparing the 3d single-trace cohomologies with the spectra of the supergravity duals of \cite{Jafferis:2008qz,1504.08009,1910.06866} would test whether the absence of lifting extends to 3d.
\item It is likely that interesting patterns can be uncovered by going beyond $\Gamma = \mathbb{Z}_2$ and considering more of the ADE-type orbifolds defined in \cite{hep-th/9603167, Kachru:1998ys, Lawrence:1998ja}.
\item It would be straightforward to check which cohomology classes are lifted by additional marginal deformations to either $\mathcal{N} = 4$ Super Yang-Mills or the Leigh-Strassler CFT. In both cases, these yield a conformal manifold of complex dimension 3 \cite{hep-th/9503121,Aharony:2002hx,Lunin:2005jy}. In the language of Section~\ref{sec:backgrounds}, they correspond to quadratic Poisson bivectors on $\bC^3$. See \cite{2505.20400} for a recent review and \cite{hep-th/0410122, hep-th/0611128, 2411.19452} for a topological string perspective.
\item Some lessons from the CY cone geometry can be usefully incorporated into studies of fortuitous operators at finite $N$ \cite{2209.06728,2209.12696,Chang:2024zqi}. An important example is ABJ(M) theory \cite{Aharony:2008ug,Aharony:2008gk} where the fortuity problem in \cite{2511.03105,2512.04146,2512.23603,2609.08052,2610.07135} was formulated in terms of a quartic superpotential. In 4d, the cubic formulation used here makes it straightforward to define a non-derivative sector (also known as a BMN sector \cite{hep-th/0202021} given the close connection between the two in $\mathcal{N} = 4$ Super Yang-Mills \cite{hep-th/0306054}). This sector was shown to be especially well controlled in \cite{2304.10155} and it has come to play an important role in the fortuity program for 4d theories \cite{2312.16443, 2412.08695, 2506.13887, 2512.12674, 2606.27955, 2609.19297, 2610.20340, 2610.22332, 2610.21592, 2610.36094, 2611.04722}. In 3d, the Chern-Simons couplings relate the non-derivative letter $b$ to $\partial_z c$ (Section~\ref{sec:backgrounds}), so an analogue for ABJ(M) theory would have to take this mixing into account.\footnote{A distinct notion of a BMN-like sector of ABJM theory was proposed in \cite{2512.23603} by considering bilinears in the bifundamental fields.}
\item One might also like to study theories where $A_\infty$ algebras play a more central role. This could happen when more intricate field redefinitions are required to make the superpotential cubic. Some examples are the Landau-Ginzburg descriptions of $\mathcal{N} = 2$ minimal models which can be engineered by the methods in \cite{hep-th/0412209, 0709.4673}.
\item An important lesson of the last few years is that cyclic cohomology can be studied in much the same way even for theories that do not have a holographic dual in the usual sense. Finding an appropriate generalization of twisted holography which covers these cases is an ambitious open problem \cite{2411.00760}.
\end{itemize}

\acknowledgments
We are grateful to Federico Ambrosino, Matheus Balisa, Eduardo Casali, Kevin Costello, Seraphim Jarov, Leonardo Pipolo de Gioia and Mykola Semenyakin for discussions. CB received support from FAPESP grant 2023/03825-2. DG received support from grant 994308 for the Simons Collaboration on Confinement and QCD Strings. Research at Perimeter Institute is supported in part by the Government of Canada through the Department of Innovation, Science and Economic Development Canada and by the Province of Ontario through the Ministry of Colleges and Universities. We used large language models (Claude Opus $5.5$) to assist with editing and checking the manuscript.

\appendix
\section{Algorithmic BPS counting}
\label{sec:partition-functions}
In Section \ref{sec:one-node} and Section \ref{sec:two-nodes}, we computed the tree-level cohomology of minimally BPS operators in a handful of 3d and 4d gauge theories. All of these were considered at infinite $N$. Explicit BPS cohomologies have also been studied
at finite $N$ \cite{2209.06728, 2209.12696, 2304.10155, 2312.16443, 2412.08695, 2506.13887, 2511.03105, 2512.04146, 2512.12674, 2512.23603, 2606.27955, 2609.08052, 2609.19297, 2610.07135, 2610.20340, 2610.22332, 2610.21592, 2610.36094, 2611.04722}
especially within the last few years. This is usually done by implementing the action of a supercharge on finite-dimensional weight spaces $V_{\textbf{q}}$. One can then compute
\begin{align}
\text{ker} \; Q_{\textbf{q}} / \text{im} \; Q_{\textbf{q} - \textbf{q}_0}, \quad Q_{\textbf{q}} \equiv Q \bigl |_{V_{\textbf{q}}} \in \text{Hom}(V_{\textbf{q}}, V_{\textbf{q} + \textbf{q}_0}) \label{brute-force}
\end{align}
for one $\textbf{q}$ at a time using standard linear algebra packages.

To verify our results, we have carried out \eqref{brute-force} for low-lying single-trace operators since these are independent from multi-trace operators at large $N$. While this generically produces different representatives from the ones we have found in terms of forms, the check comes from comparing dimensions. This appendix gives refined partition functions which encode the dimension in each charge sector labelled by $\textbf{q}$.

\subsection{Simple gauge groups}
The single-node theories of Section \ref{sec:one-node} have classically BPS field content which transforms according to
\begin{align}
\{ Q, c(z) \} &= \frac{1}{2} \{ c(z), c(z) \} \label{Q-actions} \\
[Q, \phi^i(z)] &= [c(z), \phi^i(z)] \nonumber \\
\{ Q, \psi_i(z) \} &= \{ c(z), \psi_i(z) \} + \frac{\partial W}{\partial \phi^i} \nonumber \\
[Q, b(z)] &= [c(z), b(z)] - [\phi^i(z), \psi_i(z)] + \kappa\, \partial_z c(z). \nonumber
\end{align}
For the 3d theories on D2-brane worldvolumes, we allow the superpotential to be
\begin{equation}
W = \text{Tr}([\phi^1, \phi^2] \phi^3) + \frac{M}{2} \text{Tr}[(\phi^3)^2] \label{restate-superpot}
\end{equation}
together with the Chern-Simons term $\frac{\kappa}{2} \text{Tr}(c\, \partial_z c)$ in $\cI$. As such, we will write the BPS partition function as $Z^{\circ}_{M, \kappa}(a, u_1, u_2, u_3, x)$. The notation $Z^{\circ}_M(a_+, a_-, u_1, u_2, u_3, x)$ will be understood to refer to 4d theories on D3-branes where there is no possibility of a Chern-Simons term. The $x$ argument counts the number of appearances of the master field $\Phi$ while the $a$-type and $u$-type variables count the number of bosonic and fermionic derivatives respectively. Relating these to more standard fugacities needs to be done on a case-by-case basis since the choice of superpotential affects the symmetries of the problem.

Starting with $M = \kappa = 0$ in 3d, the independent $U(1)$ charges are those of Table \ref{tab:zo00-charges}.
None of them make any reference to conformal symmetry since the interactions of $\mathcal{N} = 8$ Super Yang-Mills are not classically marginal.
\begin{table}[h]
\centering
\begin{tabular}{|c|ccccc|}
\hline
& $\mathrm{gh}$ & $H_1$ & $H_2$ & $Y_1$ & $Y_2$ \\
\hline
$c_z$ & $-1$ & 0 & 0 & 3 & 1 \\
$\phi^i$ & 0 & $\delta_{i1} - \frac{1}{3}$ & $\frac{1}{3} - \delta_{i3}$ & 2 & 1 \\
$\psi_i$ & $-1$ & $\frac{1}{3} - \delta_{i1}$ & $\delta_{i3} - \frac{1}{3}$ & 1 & 1 \\
$b$ & $-2$ & 0 & 0 & 0 & 1 \\
\hline
\end{tabular}
\quad
\begin{tabular}{|c|ccccc|}
\hline
& $\mathrm{gh}$ & $H_1$ & $H_2$ & $Y_1$ & $Y_2$ \\
\hline
$\partial_z$ & $-2$ & 0 & 0 & 0 & 0 \\
$\partial_i$ & $-1$ & $\delta_{i1} - \frac{1}{3}$ & $\frac{1}{3} - \delta_{i3}$ & -1 & 0 \\
$\Phi$ & 1 & 0 & 0 & 3 & 1 \\
$Q$ & 1 & 0 & 0 & 3 & 1 \\
\hline
\end{tabular}
\caption{Quantum numbers which can be consistently assigned in the 3d theory with $M = \kappa = 0$. They are the ghost number $\mathrm{gh} = -2J$ of Section~\ref{sec:twist3d}, Cartans $(H_1, H_2)$ for the internal $SU(3)$ symmetry and bonus charges $(Y_1, Y_2)$.
It is easily seen that a Chern-Simons term breaks $Y_2$. A mass term breaks the flavor symmetry to $SU(2)$ but it preserves $Y_1 - 2 Y_2$ and $\frac{1}{3} Y_1 - \frac{1}{2} H_2$. The latter becomes the superconformal R-symmetry when flowing to an $\mathcal{N} = 3$ fixed point.
Note that $c_z$ here is the zero mode obtained from one derivative of the field $c(z)$.}
\label{tab:zo00-charges}
\end{table}
To get the partition function, we should use \eqref{basis-str-3d} which implies that each $x_i$ comes with $x u_i$ while each $dx_i$ comes with $u_i$ alone. With this identification, the counting of holomorphic forms $g(x)$ is given by
\begin{align}
& \Omega^{0,0}(\mathbb{C}^3): \quad \frac{1}{(1 - xu_1)(1 - xu_2)(1 - xu_3)} \nonumber \\
& \Omega^{1,0}(\mathbb{C}^3): \quad \frac{u_1 + u_2 + u_3}{(1 - xu_1)(1 - xu_2)(1 - xu_3)} \nonumber \\
& \Omega^{2,0}(\mathbb{C}^3): \quad \frac{u_1 u_2 + u_2 u_3 + u_3 u_1}{(1 - xu_1)(1 - xu_2)(1 - xu_3)} \nonumber \\
& \Omega^{3,0}(\mathbb{C}^3): \quad \frac{u_1 u_2 u_3}{(1 - xu_1)(1 - xu_2)(1 - xu_3)}. \label{form-gf}
\end{align}
The best way to deal with $f(x)$ is to instead give generating functions for $\partial f(x)$. These are
\begin{align}
& \partial \Omega^{0,0}(\mathbb{C}^3): \quad \sum_{i = 1}^3 \frac{u_i}{1 - xu_i} + \sum_{i < j} \frac{x u_i u_j}{(1 - xu_i)(1 - xu_j)} + \frac{x^2 u_1 u_2 u_3}{(1 - xu_1)(1 - xu_2)(1 - xu_3)} \nonumber \\
& \partial \Omega^{1,0}(\mathbb{C}^3): \quad \sum_{i < j} \frac{u_i u_j}{(1 - xu_i)(1 - xu_j)} + 2 \frac{x u_1 u_2 u_3}{(1 - xu_1)(1 - xu_2)(1 - xu_3)} \nonumber \\
& \partial \Omega^{2,0}(\mathbb{C}^3): \quad \frac{u_1 u_2 u_3}{(1 - xu_1)(1 - xu_2)(1 - xu_3)}. \label{closed-form-gf}
\end{align}
Most of these coefficients are $1$ because the closed $p$-forms they describe are proportional to a unique structure which is fixed by $p$ and the number of variables that appear. Closed 2-forms involving all variables are the exception since these can come with any two of the three linearly dependent structures $\partial(x_1^{m_1} x_2^{m_2} x_3^{m_3 - 1} dx_3)$, $\partial(x_1^{m_1} x_2^{m_2 - 1} x_3^{m_3} dx_2)$ and $\partial(x_1^{m_1 - 1} x_2^{m_2} x_3^{m_3} dx_1)$. Combining \eqref{form-gf} and \eqref{closed-form-gf} tells us that
\begin{align}
Z^{\circ}_{0,0}(a, u_1, u_2, u_3, x) &= x \frac{\sum_i u_i + (1 - x) \sum_{i < j} u_i u_j + (1 - x + x^2) u_1 u_2 u_3}{(1 - x u_1) (1 - x u_2) (1 - x u_3)} \nonumber \\
&+ \frac{ax}{1 - a} \frac{(1 + u_1) (1 + u_2) (1 + u_3)}{(1 - x u_1) (1 - x u_2) (1 - x u_3)}.
\end{align}
Our results about the pure Chern-Simons deformation with $\kappa \neq 0$ also make this calculation straightforward. Restricting $\partial f(x)$ to $\partial \Omega^{0,0}(\mathbb{C}^3) \oplus \partial \Omega^{1,0}(\mathbb{C}^3)$ and $g(x)$ to $\Omega^{1,0}(\mathbb{C}^3) \oplus \Omega^{2,0}(\mathbb{C}^3)$ immediately leads to
\begin{align}
Z^{\circ}_{0,\kappa}(a, u_1, u_2, u_3, x) &= x \frac{\sum_i u_i + (1 - x) \sum_{i < j} u_i u_j - x (1 - x) u_1 u_2 u_3}{(1 - x u_1) (1 - x u_2) (1 - x u_3)} \nonumber \\
&+ \frac{ax}{1 - a} \frac{u_1 + u_2 + u_3 + u_1 u_2 + u_1 u_3 + u_2 u_3}{(1 - x u_1) (1 - x u_2) (1 - x u_3)}. \label{zo0k}
\end{align}

Next, consider the superpotentials with a mass $M \neq 0$. As we have discussed, the flows leading to an IR fixed point can be arbitrarily short in this case. Superconformal R-symmetry must therefore be a good quantum number.
It can be read off by demanding that the interactions from \eqref{restate-superpot} and the Chern-Simons term become marginal, befitting fields $(\phi^3, \psi_3)$ which live in a Chern-Simons multiplet.
To actually count the forms we need, \eqref{form-gf} and \eqref{closed-form-gf} can easily be adapted to the case of 0-forms $F(x_1, x_2)$ and their gradients $\partial F(x_1, x_2)$. Going through the three $f(x)$ and six $g(x)$ options, the result simplifies to
\begin{align}
&Z^{\circ}_{M,0}(a,u_1,u_2,u_3,x) = \frac{1}{a - 1} - \frac{ax + 1}{a - 1} \label{zom0} \\
&\times \left [ \frac{1}{(1 - x u_1)(1 - x u_2)} + x u_3 \left ( \frac{u_1}{1 - x u_1} + \frac{u_2}{1 - x u_2} + \frac{x u_1 u_2}{(1 - x u_1)(1 - x u_2)} \right ) + \frac{x u_1 u_2 u_3}{1 - x u_3} \right ]. \nonumber
\end{align}
This compact form appears without any massaging if we use only the three $f(x)$ options and work with the translation towers expressed as \eqref{convenient-tower}. Turning to the Chern-Simons part, we have previously seen that it is a relatively mild deformation once the mass has already been applied. This leads to a partition function which looks almost the same. There are just two subtracted monomials --- one with a tower of $z$ derivatives and one without.
\begin{align}
&Z^{\circ}_{M,\kappa}(a,u_1,u_2,u_3,x) = \frac{ax + u_1 u_2 u_3 x + 1}{a - 1} - \frac{ax + 1}{a - 1} \label{zomk} \\
&\times \left [ \frac{1}{(1 - x u_1)(1 - x u_2)} + x u_3 \left ( \frac{u_1}{1 - x u_1} + \frac{u_2}{1 - x u_2} + \frac{x u_1 u_2}{(1 - x u_1)(1 - x u_2)} \right ) + \frac{x u_1 u_2 u_3}{1 - x u_3} \right ] \nonumber
\end{align}
This structure reflects the fact that the second term in \eqref{descent-correction} has more $z$ derivatives than the first term. Put another way, \eqref{zomk} is only correct once the five variables are written in terms of three fugacities for the charges in Table \ref{tab:zo00-charges} which survive the deformation. While this was already true for \eqref{zo0k} and \eqref{zom0}, the difference here is that the failure of the original variables to yield a good grading can already be seen in the representatives we found before one exploits the freedom to add $Q$-exact terms.

It remains to discuss the 4d theories we have looked at, with and without a chiral multiplet mass. For $\mathcal{N} = 4$ Super Yang-Mills, the charges of the fields we are interested in can be looked up in many places. In Table \ref{tab:zo0-charges}, we write them in $\mathcal{N} = 1$ language so that a $U(1)$ R-symmetry and an $SU(3)$ flavor symmetry within the overall $SU(4)$ are manifest.
\begin{table}[h]
\centering
\begin{tabular}{|c|cccccc|}
\hline
& $\mathrm{gh}$ & $J_{\text{R}}$ & $H_1$ & $H_2$ & $R$ & $Y$ \\
\hline
$c_\pm$ & 0 & $\pm \frac{1}{2}$ & 0 & 0 & -1 & 1 \\
$\phi^i$ & 0 & 0 & $\delta_{i1} - \frac{1}{3}$ & $\frac{1}{3} - \delta_{i3}$ & $-\frac{2}{3}$ & 1 \\
$\psi_i$ & $-1$ & 0 & $\frac{1}{3} - \delta_{i1}$ & $\delta_{i3} - \frac{1}{3}$ & $-\frac{1}{3}$ & 1 \\
$b$ & $-2$ & 0 & 0 & 0 & 0 & 1 \\
\hline
\end{tabular}
\begin{tabular}{|c|cccccc|}
\hline
& $\mathrm{gh}$ & $J_{\text{R}}$ & $H_1$ & $H_2$ & $R$ & $Y$ \\
\hline
$\partial_\pm$ & $-1$ & $\pm \frac{1}{2}$ & 0 & 0 & 0 & 0 \\
$\partial_i$ & $-1$ & 0 & $\delta_{i1} - \frac{1}{3}$ & $\frac{1}{3} - \delta_{i3}$ & $\frac{1}{3}$ & 0 \\
$\Phi$ & 1 & 0 & 0 & 0 & -1 & 1 \\
$Q$ & 1 & 0 & 0 & 0 & -1 & 1 \\
\hline
\end{tabular}
\caption{Quantum numbers for $\mathcal{N} = 4$ Super Yang-Mills as a 4d $\mathcal{N} = 1$ CFT. They are the ghost number $\mathrm{gh} = -2J_{\text{L}}$ of Section~\ref{sec:twist4d}, the Lorentz spin $J_{\text{R}}$, $SU(3)$ flavor Cartans $(H_1, H_2)$, $U(1)$ R-symmetry charge $R$ and $U(1)$ bonus symmetry charge $Y$. Adding a chiral multiplet mass breaks the flavor symmetry to $SU(2)$ but it preserves $Y - \frac{1}{2}R - H_2$ and $R + \frac{1}{2} H_2$. The latter becomes the superconformal R-symmetry in the IR.\protect\footnotemark}
\label{tab:zo0-charges}
\end{table}
\footnotetext{The symmetries are also well understood on the $\mathcal{N} = 1$ conformal manifold which has complex dimension 3 and exists in both the UV and the IR. In either case, a generic point breaks all flavour symmetry while a dimension 2 submanifold preserves the Cartan subalgebra.}
To write the partition function for cyclic cohomology classes, we use the fact that $f(x)$ in \eqref{one-4d-class} is chosen according to the closed forms \eqref{closed-form-gf} while $g_\pm(x)$ and $h(x)$ in \eqref{tricky-4d-class} run over the unrestricted forms \eqref{form-gf}. The answer,
\begin{align}
Z^{\circ}_{0}(a_+, a_-, u_1, u_2, u_3, x) &= x \frac{\sum_i u_i + (1 - x) \sum_{i < j} u_i u_j + (1 - x + x^2) u_1 u_2 u_3}{(1 - x u_1) (1 - x u_2) (1 - x u_3)} \\
&+ \frac{x (a_+ + a_-) - x (1 - x) a_+ a_-}{(1 - a_+)(1 - a_-)} \frac{(1 + u_1) (1 + u_2) (1 + u_3)}{(1 - x u_1) (1 - x u_2) (1 - x u_3)}, \nonumber
\end{align}
is a simple two-derivative generalization of what we had before. Reassuringly, it agrees with the partition function in \cite{hep-th/0510251,1305.6314} which was checked against a bulk calculation. As our last example, the Leigh-Strassler CFT can be reached in three equivalent ways by giving a mass to one of the chiral multiplets. Giving a mass to all three would clearly lead to a gapped theory.
The desired partition function of this 4d $\mathcal{N} = 1$ theory is best found by referring to its 3d counterpart. The three types of basis elements for $f(x)$ are unchanged. The fact that the other primitives use these same forms or their gradients is also unchanged. The only difference is that there are three of them --- $g_\pm(x)$ and $h(x)$ --- instead of just $g(x)$. All in all,
\begin{align}
&Z^{\circ}_M(a_+,a_-,u_1,u_2,u_3,x) = -\frac{1 + a_+ a_- x}{(1 - a_+)(1 - a_-)} + \frac{(1 + a_+ x)(1 + a_- x)}{(1 - a_+)(1 - a_-)} \label{zom} \\
&\times \left [ \frac{1}{(1 - x u_1)(1 - x u_2)} + x u_3 \left ( \frac{u_1}{1 - x u_1} + \frac{u_2}{1 - x u_2} + \frac{x u_1 u_2}{(1 - x u_1)(1 - x u_2)} \right ) + \frac{x u_1 u_2 u_3}{1 - x u_3} \right ]. \nonumber
\end{align}
It is easy to check that the leading term implements the relation \eqref{convenient-relation}. In Appendix \ref{sec:checks}, we will see how the graviton operators enumerated in \cite{2512.12674} fit into this partition function.

\subsection{Two-fold products}
The quivers discussed in Section \ref{sec:two-nodes} have the shape of an extended simply laced Dynkin diagram. From this, one can infer the $Q$-actions
\begin{align}
\{ Q, c_{ab}(z) \} &= \frac{1}{2} \{ c_{ac}(z), c_{cb}(z) \} \label{q-actions-2-nodes} \\
[Q, \phi_{ab}(z)] &= [c_{ac}(z), \phi_{cb}(z)] \nonumber \\
[Q, [\phi^i]_{ab}(z)] &= c_{ac}(z) [\phi^i]_{cb}(z) - [\phi^i]_{ac}(z) c_{cb}(z) \nonumber \\
\{ Q, \psi_{ab}(z) \} &= \{ c_{ac}(z), \psi_{cb}(z) \} + \frac{\partial W}{\partial \phi_{ba}} \nonumber \\
\{ Q, [\psi_i]_{ab}(z) \} &= c_{ac}(z) [\psi_i]_{cb}(z) + [\psi_i]_{ac}(z) c_{cb}(z) + \frac{\partial{W}}{\partial [\phi^i]_{ba}} \nonumber \\
[Q, b_{ab}(z)] &= [c_{ac}(z), b_{cb}(z)] - [\phi_{ac}(z), \psi_{cb}(z)] \nonumber \\
&- [\phi^i]_{ac}(z) [\psi_i]_{cb}(z) + [\psi_i]_{ac}(z) [\phi^i]_{cb}(z) + \delta_{ab}\, \kappa_{aa} \partial_z c_{aa} \nonumber
\end{align}
where $(a, b)$ must share an edge and $c$ is summed over. The most straightforward generalization of \eqref{restate-superpot} in 3d is
\begin{equation}
W = \sum_{a, b, c} \text{Tr}([\phi^i]_{ab} [\phi^j]_{bc} \phi_{ca}) \epsilon_{ij} + \frac12 \sum_{a,b,c} \text{Tr}(M_{ab} \phi_{bc} \phi_{ca})
\end{equation}
together with the Chern-Simons terms $\frac12 \sum_{a,b,c} \text{Tr}(\kappa_{ab} c_{bc} \partial_z c_{ca})$ in $\cI$, where $M$ and $\kappa$ are diagonal. With two nodes, $M_\pm = \frac{M_{11} \pm M_{22}}{2}$ and $\kappa_\pm = \frac{\kappa_{11} \pm \kappa_{22}}{2}$ are the important quantities. We will focus on these theories and write the 3d refined partition function as $Z^{\circ \circ \pm}_{M_+, M_-, \kappa_+, \kappa_-}(a, u_1, u_2, u, x)$ where a positive (negative) sign denotes the untwisted (twisted) sector. In a 4d theory, we remove the Chern-Simons levels and add one more holomorphic co-ordinate to get $Z^{\circ \circ \pm}_{M_+, M_-}(a_+, a_-, u_1, u_2, u, x)$.
\begin{table}[h]
\centering
\begin{tabular}{|c|ccccc|}
\hline
& $\mathrm{gh}$ & $H$ & $C$ & $Y_1$ & $Y_2$ \\
\hline
$c_z$ & $-1$ & 0 & 0 & 3 & 1 \\
$\phi^i$ & 0 & $\pm \frac{1}{2}$ & -1 & 2 & 1 \\
$\phi^3$ & 0 & 0 & 2 & 2 & 1 \\
$\psi_i$ & $-1$ & $\mp \frac{1}{2}$ & 1 & 1 & 1 \\
$\psi_3$ & $-1$ & 0 & -2 & 1 & 1 \\
$b$ & $-2$ & 0 & 0 & 0 & 1 \\
\hline
\end{tabular}
\quad
\begin{tabular}{|c|ccccc|}
\hline
& $\mathrm{gh}$ & $H$ & $C$ & $Y_1$ & $Y_2$ \\
\hline
$\partial_z$ & $-2$ & 0 & 0 & 0 & 0 \\
$\partial_i$ & $-1$ & $\pm \frac{1}{2}$ & -1 & -1 & 0 \\
$\partial_3$ & $-1$ & 0 & 2 & -1 & 0 \\
$\Phi$ & 1 & 0 & 0 & 3 & 1 \\
$Q$ & 1 & 0 & 0 & 3 & 1 \\
\hline
\end{tabular}
\caption{Independent quantum numbers for the 3d theory on the worldvolume of D2-branes probing an $A_1$ singularity. The ghost number and bonus charges $(Y_1, Y_2)$ are unaffected by the projection. On the other hand, the original $SU(3)$ flavor symmetry breaks, leaving one of its Cartans $C$ and a spin $H$ for the manifest $SU(2)$ symmetry. These would be separate $U(1)$ symmetries in a quiver with more than two nodes. As in the one-node case, there is one bonus symmetry ($Y_1$) for $\kappa \neq M = 0$, a different bonus symmetry ($Y_1 - 2 Y_2$) for $M \neq \kappa = 0$ and none generically.\protect\footnotemark}
\label{tab:zoo0000-charges}
\end{table}
\footnotetext{The question of superconformal R-symmetry is interesting because of the enhancements that can occur. In ABJM theory, we have found that only two of its three R-symmetry Cartans can be written as linear combinations of the columns shown here. To realize the third, it is not enough to allow for charges which are sensitive to arrow directions in the quiver. One must also consistently remove auxiliary fields from \eqref{q-actions-2-nodes} as discussed in Appendix \ref{sec:checks}.\label{anti-diag1}}

When none of the deformations are turned on, we preserve as many symmetries as possible and these are the ones listed in Table \ref{tab:zoo0000-charges}.\footnote{We have omitted charges that depend on the node indices. There are $r$ of these for $\Gamma = \mathbb{Z}_{r + 1}$ quivers and they sum to zero around any closed loop. This means that all trace operators are neutral. Such symmetries are gauged (baryonic) when the gauge groups are unitary (special unitary). In the latter case, determinant operators have non-trivial charge \cite{hep-th/9808075}.\label{anti-diag2}} The two sectors we need are easily obtained from the refined partition function of the single-node $M = \kappa = 0$ theory. Specifically,
\begin{align}
Z^{\circ \circ +}_{0,0,0,0}(a, u_1, u_2, u, x) &= \frac{1}{2} [Z^\circ_{0,0}(a, u_1, u_2, u, x) + Z^\circ_{0,0}(a, -u_1, -u_2, u, x)] \nonumber \\
Z^{\circ \circ -}_{0,0,0,0}(a, u_1, u_2, u, x) &= Z^\circ_{0,0}(a, 0, 0, u, x).
\end{align}
It is simplest to write the partition functions for non-zero $\kappa_-$ next. The bottom-degree lifting that occurs in the twisted sector is completely captured by restricting the single-node expression. We can recall, however, that there was a constraint on top-degree lifting in the untwisted sector. Taking this into account,
\begin{align}
Z^{\circ \circ +}_{0,0,0,\kappa_-}(a, u_1, u_2, u, x) &= Z^{\circ \circ +}_{0,0,0,0}(a, u_1, u_2, u, x) - \frac{x u_1 u_2 u}{(1 - a) (1 - x u)} \nonumber \\
Z^{\circ \circ -}_{0,0,0,\kappa_-}(a, u_1, u_2, u, x) &= Z^\circ_{0,\kappa_-}(a, 0, 0, u, x).
\end{align}
Expressions that cover all other pure Chern-Simons deformations are
\begin{align}
Z^{\circ \circ +}_{0,0,\kappa_+,\kappa_-}(a, u_1, u_2, u, x) &= \frac{1}{2} [Z^\circ_{0,\kappa_+}(a, u_1, u_2, u, x) + Z^\circ_{0,\kappa_+}(a, -u_1, -u_2, u, x)] \nonumber \\
Z^{\circ \circ -}_{0,0,\kappa_+,\kappa_-}(a, u_1, u_2, u, x) &= Z^\circ_{0,0}(a, 0, 0, u, x). \label{zoo00kk}
\end{align}
When $\kappa_- = 0$, we can genuinely interpret these as twisted and untwisted partition functions. For generic levels, the correct interpretation is not as strong. In this case, the distinction between the two sectors is broken and the two lines of \eqref{zoo00kk} need to be added.

We can observe similar patterns when turning on only masses. When $M_+ = 0$, the explicit subtraction to work out corresponds to the lifted forms where $f(x)$ and $g(x)$ have neither top nor bottom degree.
\begin{align}
Z^{\circ \circ +}_{0,M_-,0,0}(a, u_1, u_2, u, x) &= Z^{\circ \circ +}_{0,0,0,0}(a, u_1, u_2, u, x) - \frac{x u_1 u_2 (1 + a x)}{(1 - a) (1 - x u)} \nonumber \\
Z^{\circ \circ -}_{0,M_-,0,0}(a, u_1, u_2, u, x) &= Z^\circ_{M_-,0}(a, 0, 0, u, x). \label{zoo0m00}
\end{align}
Subtractions like this are not needed for $M_+ \neq 0$ and we again get expressions in terms of single-node data. They are
\begin{align}
Z^{\circ \circ +}_{M_+,M_-,0,0}(a, u_1, u_2, u, x) &= \frac{1}{2} [Z^\circ_{M_+,0}(a, u_1, u_2, u, x) + Z^\circ_{M_+,0}(a, -u_1, -u_2, u, x)] \nonumber \\
Z^{\circ \circ -}_{M_+,M_-,0,0}(a, u_1, u_2, u, x) &= Z^\circ_{0,0}(a, 0, 0, u, x),
\end{align}
modulo the same caveat that twisted and untwisted sectors only exist independently when $M_+ M_- = 0$. Going through the possibilities we found with both masses and Chern-Simons levels, the easiest one to write is
\begin{align}
Z^{\circ \circ +}_{M_+,0,\kappa_+,0}(a, u_1, u_2, u, x) &= \frac{1}{2} [Z^\circ_{M_+,\kappa_+}(a, u_1, u_2, u, x) + Z^\circ_{M_+,\kappa_+}(a, -u_1, -u_2, u, x)] \nonumber \\
Z^{\circ \circ -}_{M_+,0,\kappa_+,0}(a, u_1, u_2, u, x) &= Z^\circ_{0,0}(a, 0, 0, u, x), \label{zoom0k0}
\end{align}
With the opposite pair turned on,
\begin{align}
Z^{\circ \circ +}_{0,M_-,0,\kappa_-}(a, u_1, u_2, u, x) &= Z^{\circ \circ +}_{0,M_-,0,0}(a, u_1, u_2, u, x) - \frac{x u_1 u_2 u}{1 - a} \nonumber \\
Z^{\circ \circ -}_{0,M_-,0,\kappa_-}(a, u_1, u_2, u, x) &= Z^\circ_{M_-,0}(a, 0, 0, u, x) - \frac{a x}{1 - a} \label{zoo0m0k}
\end{align}
is our first example to require subtractions in both the twisted and untwisted sectors. We will come back to this example in Appendix \ref{sec:checks}. Two of the cohomologies found in the main text did not have any top-degree forms. They are described by the partition functions
\begin{align}
Z^{\circ \circ +}_{0,M_-,\kappa_+,\kappa_-}(a, u_1, u_2, u, x) &= Z^{\circ \circ +}_{0,0,\kappa_+,\kappa_-}(a, u_1, u_2, u, x) - \frac{x u_1 u_2 (1 + a x)}{(1 - a) (1 - x u)} \nonumber \\
Z^{\circ \circ -}_{0,M_-,\kappa_+,\kappa_-}(a, u_1, u_2, u, x) &= Z^\circ_{M_-,0}(a, 0, 0, u, x)
\end{align}
where we are free to set $\kappa_- = 0$ if desired. There is no need to specialize any further expressions to cases where certain parameters are zero because they are all captured by
\begin{align}
Z^{\circ \circ +}_{M_+,M_-,\kappa_+,\kappa_-}(a, u_1, u_2, u, x) &= Z^{\circ \circ +}_{M_+,M_-,0,0}(a, u_1, u_2, u, x) - \frac{x u_1 u_2 u}{(1 - a)(1 - x u)} \nonumber \\
Z^{\circ \circ -}_{M_+,M_-,\kappa_+,\kappa_-}(a, u_1, u_2, u, x) &= Z^\circ_{0,0}(a, 0, 0, u, x) - \frac{a x}{(1 - a) (1 - x u)}. \label{zoommkk}
\end{align}
When the parameters are all non-zero but constrained by $M_+ \kappa_- = M_- \kappa_+$, \eqref{zoom0k0} becomes correct since the two subsequent deformations cancel one another. In order to write \eqref{zoommkk}, we have used the fact that only the sum of the two lines is meaningful when enough couplings are switched on. Another important fact is that the special cases of this formula are only consistent when it is written in terms of fugacities for conserved charges.

The last theories we will discuss are the 4d ones with double-node quivers and possible masses in their superpotentials. The massless partition functions are of course
\begin{align}
Z^{\circ \circ +}_{0,0}(a_+, a_-, u_1, u_2, u, x) &= \frac{1}{2} [Z^\circ_{0}(a_+, a_-, u_1, u_2, u, x) + Z^\circ_{0}(a_+, a_-, -u_1, -u_2, u, x)] \nonumber \\
Z^{\circ \circ -}_{0,0}(a_+, a_-, u_1, u_2, u, x) &= Z^\circ_{0}(a_+, a_-, 0, 0, u, x)
\end{align}
and can be written in terms of standard fugacities using Table \ref{tab:zoo0-charges}.
\begin{table}[h]
\centering
\begin{tabular}{|c|cccccc|}
\hline
& $\mathrm{gh}$ & $J_{\text{R}}$ & $H$ & $C$ & $R$ & $Y$ \\
\hline
$c_\pm$ & 0 & $\pm \frac{1}{2}$ & 0 & 0 & -1 & 1 \\
$\phi^i$ & 0 & 0 & $\pm \frac{1}{2}$ & -1 & $-\frac{2}{3}$ & 1 \\
$\phi^3$ & 0 & 0 & 0 & 2 & $-\frac{2}{3}$ & 1 \\
$\psi_i$ & $-1$ & 0 & $\mp \frac{1}{2}$ & 1 & $-\frac{1}{3}$ & 1 \\
$\psi_3$ & $-1$ & 0 & 0 & -2 & $-\frac{1}{3}$ & 1 \\
$b$ & $-2$ & 0 & 0 & 0 & 0 & 1 \\
\hline
\end{tabular}
\begin{tabular}{|c|cccccc|}
\hline
& $\mathrm{gh}$ & $J_{\text{R}}$ & $H$ & $C$ & $R$ & $Y$ \\
\hline
$\partial_\pm$ & $-1$ & $\pm \frac{1}{2}$ & 0 & 0 & 0 & 0 \\
$\partial_i$ & $-1$ & 0 & $\pm \frac{1}{2}$ & -1 & $\frac{1}{3}$ & 0 \\
$\partial_3$ & $-1$ & 0 & 0 & 2 & $\frac{1}{3}$ & 0 \\
$\Phi$ & 1 & 0 & 0 & 0 & -1 & 1 \\
$Q$ & 1 & 0 & 0 & 0 & -1 & 1 \\
\hline
\end{tabular}
\caption{Independent quantum numbers for the $\mathcal{N} = 2$ theory of D3-branes on an $A_1$ singularity but as a 4d $\mathcal{N} = 1$ CFT. In addition to the ghost number $\mathrm{gh} = -2J_{\text{L}}$ and the Lorentz spin $J_{\text{R}}$, we have the superconformal $U(1)$ R-symmetry $R$ and the $U(1)$ bonus symmetry $Y$. The orbifold projection breaks the original $SU(3)$ charges to an $SU(2)$ spin $H$ and extra Cartan $C$. In terms of these UV quantities before a mass deformation, expressions for the IR bonus and R-symmetry charges are the same as before except with $-\frac{1}{3}C$ replacing $H_2$.\protect\footnotemark}
\label{tab:zoo0-charges}
\end{table}
\footnotetext{After integrating out the massive fields following Appendix \ref{sec:checks}, a second $SU(2)$ flavor symmetry emerges.\label{anti-diag3}}
To be brief, the massive ones are
\begin{align}
Z^{\circ \circ +}_{0,M_-}(a_+, a_-, u_1, u_2, u, x) &= Z^{\circ \circ +}_{0,0}(a_+, a_-, u_1, u_2, u, x) - \frac{x u_1 u_2 (1 + a_+ x) (1 + a_- x)}{(1 - a_+) (1 - a_-) (1 - x u)} \nonumber \\
Z^{\circ \circ -}_{0,M_-}(a_+, a_-, u_1, u_2, u, x) &= Z^\circ_{M_-}(a_+, a_-, 0, 0, u, x), \label{zoo0m}
\end{align}
for $M_+ = 0$ and
\begin{align}
Z^{\circ \circ +}_{M_+,M_-}(a_+, a_-, u_1, u_2, u, x) &= \frac{1}{2} [Z^\circ_{M_+}(a_+, a_-, u_1, u_2, u, x) + Z^\circ_{M_+}(a_+, a_-, -u_1, -u_2, u, x)] \nonumber \\
Z^{\circ \circ -}_{M_+,M_-}(a_+, a_-, u_1, u_2, u, x) &= Z^\circ_{0}(a_+, a_-, 0, 0, u, x),
\end{align}
for $M_+ \neq 0$. As we will discuss in Appendix \ref{sec:checks}, the sum of the two lines of \eqref{zoo0m} is related to the analysis in \cite{2609.19297}. The lifting term subtracted here includes the same non-derivative piece which was used to derive \eqref{zoo0m00}. The derivative piece has had its prefactor adjusted in the obvious way to account for the two directions.

\section{Integrating out massive fields and comparison with supergravity}
\label{sec:checks}
The superpotential being at most cubic was a significant simplification in all of the cohomology problems we studied. The price to pay is that the massive fields involved become infinitely massive in the IR. Expressions which only use dynamical degrees of freedom are more desirable in certain situations and they can be recovered with the proper field redefinitions. In this appendix, we will review the map between the two formulations and compare some of our representatives to the single-trace BPS operators tabulated in \cite{2512.12674, 2609.08052, 2609.19297}.

The starting point is the $M \to \infty$ limit which selects the fields we would like to integrate out. A useful property is that they come in pairs where one is the $Q_1$-image of the other. This implies that all $Q_1$-cohomology classes built from them are trivial. In more standard terminology, based on the supercharge
\begin{align}
Q = Q_0 + M Q_1 = \tilde{Q}_0 + M^{-1} \tilde{Q}_1,
\end{align}
it is the $\tilde{Q}_0$-cohomology which vanishes. We can formalize this vanishing by considering the space of words built from letters which are blind to $\tilde{Q}_0$. Let $\pi_0$ be the projector onto this space and let $\iota_0$ be its inclusion into the original vector space $V$. We can then define the ``light'' and ``heavy'' words
\begin{align}
w^{(\text{L})}_0 \in \text{im} \; \pi_0, \quad w^{(\text{H})}_0 \in V / \text{im} \; \pi_0.
\end{align}
The single-letter property above, which reads
\begin{align}
[ \tilde{Q}_0, \phi_0 ] = 0, \quad \{ \tilde{Q}_0, \psi_0 \} = \phi_0, \quad \phi_0, \psi_0 \in V / \text{im} \; \pi_0, \label{contractible-pair}
\end{align}
guarantees the existence of a heavy number operator $N^{(\text{H})}_0$ which commutes with $\tilde{Q}_0$ and counts the number of $\phi_0$ and $\psi_0$ letters in a given word. A third important map to define is $h_0$, which acts on letters via
\begin{align}
[ h_0, \phi_0 ] = \psi_0, \quad \{ h_0, \psi_0 \} = 0, \quad [ h_0, D ] = 0, \quad h_0(\text{im} \; \pi_0) = 0
\end{align}
and extends to words through the Leibniz rule. Since every light word is in $\text{ker} \; h_0$, the ratio $\tilde{h}_0 \equiv h_0/N^{(\text{H})}_0$ is meaningful. Moreover, it satisfies
\begin{align}
\{ \tilde{Q}_0, \tilde{h}_0 \} = 1 - \iota_0 \pi_0
\end{align}
which makes it a chain homotopy. Allowing both sides to act on some $w^{(\text{H})}_0$, we see that every $\tilde{Q}_0$-closed word containing heavy letters is $\tilde{Q}_0$-exact.

For the maps $(\pi_0, \iota_0, \tilde{h}_0)$ to be useful, it must be possible to define upgraded (or transferred) versions $(\pi, \iota, \tilde{h})$ so that the same properties hold when $\tilde{Q}_1$ is turned on.
The solution to this constraint is
\begin{align}
\pi = \pi_0 (1 + \tilde{Q}_1 \tilde{h}_0)^{-1}, \quad \iota = (1 + \tilde{h}_0 \tilde{Q}_1)^{-1} \iota_0, \quad \tilde{h} = \tilde{h}_0 (1 + \tilde{Q}_1 \tilde{h}_0)^{-1}, \label{homotopy-perturbation}
\end{align}
which exists whenever the Taylor series defining the formal inverse truncates. This is known as the homotopy perturbation lemma and it is reviewed in \cite{2306.01039}. Since $\pi$ and $\iota$ intertwine the supercharge, we see that
\begin{align}
w^{(\text{L})} \in \text{im} \; \pi, \quad w^{(\text{H})} \in V / \text{im} \; \pi
\end{align}
are the right definitions to ensure that light words map to themselves under $Q$. One can then verify
\begin{align}
\{ Q, \tilde{h} \} = 1 - \iota \pi
\end{align}
by applying it to light and heavy words, concluding once again that the latter are exact. Considering letters as special cases, \eqref{homotopy-perturbation} determines the corrections which must be applied to $\phi_0$ and $\psi_0$ to keep them in $V / \text{im} \; \pi$. Calling the corrected letters $\phi$ and $\psi$, the relations
\begin{align}
[Q, \phi] = 0, \quad \{ Q, \psi \} = \phi
\end{align}
are inherited from \eqref{contractible-pair}. This further implies that $\tilde{h}$ can be written as $h/N^{(\text{H})}$ where $h$ satisfies
\begin{align}
[h, \phi] = \psi, \quad \{ h, \psi \} = 0, \quad [h, D] = 0
\end{align}
and the Leibniz rule \cite{math/0606241}. The upshot is that explicit expressions for the light and heavy words are fully determined by the corrections to individual letters. This greatly reduces the number of terms in the aforementioned Taylor series which need to be kept.

\subsection{ABJM theory}
Single-node 3d theories arise in the holographic setups of \cite{1504.08009,1910.06866} but the fortuity literature has not yet studied them in detail.
We therefore start with ABJM theory which can be treated without constructing a homotopy thanks to enhanced SUSY.
In particular, one can start with the representatives
\begin{align}
\text{Tr}([\phi^{i_1}]_{12} [\phi^{i_2}]_{21} [\phi^{i_3}]_{12} \dots [\phi^{i_{2n}}]_{21}), \label{abjm-graviton}
\end{align}
built from letters which receive no correction, and then take BPS descendants using $\mathcal{N} = 6$ supercharges.
Recently, \cite{2609.08052} carried out this procedure to compute the partition function
\begin{align}
\tilde{Z}^{\circ \circ}_{0,\kappa,0,\kappa}(t, \textbf{y}) = \text{Tr}(t^{E + J} y^{H_1} y_+^{H_2 + H_3} y_-^{H_2 - H_3}),
\end{align}
where $J = -\frac{1}{2}\mathrm{gh}$ is the spin and $H_3$ is not detectable in our setup (see footnote \ref{anti-diag1}). To define the other Cartans of $SO(6)$, $H_1$ is $\frac{1}{2}$ for every BPS letter and $H_2$ is the $SU(2)$ spin in Table \ref{tab:zoo0000-charges}. With the $y_+ = y_- \equiv \tilde{y}$ specialization, which causes $H_3$ to drop out, it is straightforward to show that
\begin{align}
a = t^2, \quad u_1 = \sqrt{\frac{t}{y}} \tilde{y}, \quad u_2 = \sqrt{\frac{t}{y}} \tilde{y}^{-1}, \quad u = t, \quad x = y.
\end{align}
There is then an exact match between (the sum of the two lines in) \eqref{zoo0m0k} and the partition function of \cite{2609.08052}.

It is not difficult to go beyond counting and show that the expected BPS operators all appear in the cohomology defined by turning on $M_-$ and $\kappa_-$.
The idea is using
\begin{align}
\partial_i \Phi \bigl |_0 = \begin{pmatrix} 0 & [\phi^i]_{12} \\ [\phi^i]_{21} & 0 \end{pmatrix}, \quad
\partial_3 \Phi \bigl |_0 \mapsto \begin{pmatrix} [\phi^i]_{12} [\phi^j]_{21} \epsilon_{ij} & 0 \\ 0 & -[\phi^i]_{21} [\phi^j]_{12} \epsilon_{ij} \end{pmatrix} \label{replaced-phi3}
\end{align}
to realize the \eqref{abjm-graviton} classes, which we can easily symmetrize to relate them to forms.
The first identification in \eqref{replaced-phi3} is true by definition while the second comes from eliminating $[\phi]_{11}$ and $[\phi]_{22}$.
In terms of these matrices and the Chan-Paton action $\gamma$,
\begin{align}
\text{Tr}([\phi^{i_1}]_{12} \dots [\phi^{i_{2n}}]_{21}) = \frac{1}{2} \text{Tr}[(1 + \gamma) \partial_{i_1} \Phi \dots \partial_{i_{2n}} \Phi] \bigl |_0.
\end{align}
The untwisted trace manifestly belongs to the cyclic cohomology used to derive \eqref{zoo0m0k}. The twisted trace is more interesting because it involves fields away from the fixed locus of the orbifold. It must therefore be possible to rewrite it in such a way that $\gamma$ no longer appears. This can be accomplished by moving a given $\partial_i \Phi$ through a full cycle, picking up a $\epsilon_{ij} \gamma \partial_3 \Phi$ commutator each time. This leads to the expression
\begin{align}
\text{Tr}(\gamma \partial_{i_1} \Phi \dots \partial_{i_{2n}} \Phi) \bigl |_0 = \frac{1}{2} \sum_{r = 2}^{2n} (-1)^r \epsilon_{i_1 i_r} \text{Tr}(\partial_{i_2} \Phi \dots \partial_{i_{r - 1}} \Phi \partial_3 \Phi \partial_{i_{r + 1}} \Phi \dots \partial_{i_{2n}} \Phi) \bigl |_0 \label{untwisting}
\end{align}
where every term is now associated with a form in the $f(x)$ family.

\subsection{The Leigh-Strassler CFT}
To review a more complicated example, the Leigh-Strassler CFT is the fixed point of a deformation which makes $\phi^3$ and $\psi_3$ heavy at $O(1)$. These are of course $\phi_0$ and $\psi_0$ respectively in \eqref{contractible-pair}. The light and heavy fields which ensure that the supercharge stays block diagonal at $O(M^{-1})$ were worked out in \cite{2512.12674} along with several examples of cyclic cohomology classes. The homotopy language can be used to summarize these results. Letting $\tilde{\phi}^3$ be a stand-in for $\phi$, the transfer procedure determines
\begin{align}
\tilde{\phi}^3 &= (1 - \iota \pi) \phi^3 = (1 + M^{-1} \iota_0 Q_0 \tilde{h}_0) \phi^3 = \phi^3 + M^{-1} [\phi^1, \phi^2] \label{zom-heavy}
\end{align}
since the higher order terms are easily seen to vanish. Corrections like these also appear for the light fields
\begin{align}
\tilde{\psi}_i &= \iota \psi_i = (1 - M^{-1} \tilde{h}_0 Q_0) \iota_0 \psi_i = \psi_i - M^{-1} \epsilon_{ij} [\phi^j, \psi_3] \label{zom-light} \\
\tilde{b} &= \iota b = (1 - M^{-1} \tilde{h}_0 Q_0) \iota_0 b = b - M^{-1} [\psi_3, \psi_3]. \nonumber
\end{align}
All other letters are uncorrected, including $\tilde{\psi}_3$ which plays the role of $\psi$.

Let us recall that the cyclic cohomology we have found consists of B-model forms supported on $\mathbb{C}^3$. This is appropriate in the tree-level regime which does not see backreaction (Section~\ref{sec:planar}). On the other hand, the supergravity regime of the Leigh-Strassler CFT is based on an AdS${}_5 \times \tilde{S}^5$ background where $\tilde{S}^5$ is a squashed sphere \cite{Pilch:2000fu}. By referring to the Kaluza-Klein spectrum of \cite{Bobev:2020lsk} which is a list of multiplets, the authors of \cite{2512.12674} identified the ones that contain a BPS state and proceeded to write down representatives. Using their table, it is straightforward to assemble the partition function
\begin{equation}
\tilde{Z}^{\circ}_M(t, y, z) = \text{Tr}(t^{2(E + J_{\text{L}})} y^{2J_{\text{R}}} z^{2H}) \label{undercount1}
\end{equation}
where $J_{\text{L}} = -\frac{1}{2}\mathrm{gh}$, $H$ is the spin of the $SU(2)$ flavor symmetry and $E$ is the scaling dimension which makes the quartic superpotential marginal. Relating the arguments of \eqref{zom} to those of \eqref{undercount1}, we obtain
\begin{align}
& Z^{\circ}_M(t^3 y, t^3 y^{-1}, t^{3/2} z, t^{3/2} z^{-1}, t^3, 1) - \tilde{Z}^{\circ}_M(t, y, z) = \frac{t^3 y z^2 + y z^2 + t^{3/2} y^2 z + t^{3/2} z + t^3 y + y}{z t^{-3/2} (t^3 - y) (t^3 y - 1)}.
\end{align}
Remarkably, the difference is precisely the term of $Z^{\circ}_M(a_+, a_-, u_1, u_2, u, x)$ which is linear in $x$, describing traces with just one field. This is the singleton which does not contribute to the analysis of \cite{Bobev:2020lsk}. The fact that there is no additional mismatch means that none of the single-trace BPS states lift beyond tree level at large $N$. We do not know a way to see this from representation theory --- most such states sit in $\mathcal{N} = 1$ superconformal multiplets which are not absolutely protected and the superconformal index shows genuine cancellation compared to \eqref{undercount1}.

Further calculations in \cite{2512.12674} explore the process of restoring auxiliary fields to the cohomology classes read off from supergravity, thus showing how BPS operators of the Leigh-Strassler CFT originate from those of $\mathcal{N} = 4$ Super Yang-Mills. The map is trivial for $\mathcal{N} = 1$ primaries since
\begin{align}
& \partial [F(x_1, x_2) dz_+ \wedge dz_- \delta(z)] \mapsto \text{STr}[(\phi^1)^{m_1} (\phi^2)^{m_2}] \label{first-bmn} \\
& \partial [F(x_1, x_2) dz_\mp \delta(z)] \mapsto \text{STr}[\partial_\pm c (\phi^1)^{m_1} (\phi^2)^{m_2}] \nonumber \\
& \partial [F(x_1, x_2) \delta(z)] \mapsto \text{STr}[\partial_+ c \partial_- c (\phi^1)^{m_1} (\phi^2)^{m_2}] \nonumber
\end{align}
is a special case of \eqref{basis-str-4d}. We can get slightly more involved expressions by considering the two non-primary BMN towers as done in \cite{2512.12674}. In the first calculation,
\begin{align}
& \partial [x_3 \partial F(x_1, x_2) \wedge dz_+ \wedge dz_- \delta(z)] \\
& \mapsto m_2 \text{STr}[\psi_1 (\phi^1)^{m_1} (\phi^2)^{m_2 - 1}] + m_1 m_2 \text{STr}[\psi_3 \phi^3 (\phi^1)^{m_1 - 1} (\phi^2)^{m_2 - 1}] - (1 \leftrightarrow 2) \nonumber \\
& \mapsto m_2 \text{STr}[\tilde{\psi_1} (\phi^1)^{m_1} (\phi^2)^{m_2 - 1}] - m_1 \text{STr}[\tilde{\psi}_2 (\phi^1)^{m_1 - 1} (\phi^2)^{m_2}], \nonumber
\end{align}
we have only needed to correct $\psi_i$ since the terms with $\phi^3$ already cancel.
To make the second calculation simpler, we can use the sum of $G_k(x)$ and $G'_k(x)$ from \eqref{gk-sol} instead of just one or the other. Arriving at
\begin{align}
\partial[G_k(x) \wedge dz_+ \wedge dz_- \delta(z)] - (-1)^k (1 \leftrightarrow 2) \mapsto \text{STr}[(2 \tilde{b} [\phi^1, \phi^2] + k \tilde{\psi}_1 \tilde{\psi}_2) [\phi^1, \phi^2]^{k - 1}]
\end{align}
is straightforward but it requires one to drop heavy exact terms after performing the indicated corrections.
For the remaining towers, one can apply exactly the same approach which starts in the UV and acts with a homotopy --- we leave this as an exercise.

\subsection{The Klebanov-Witten conifold}
Our discussion of the conifold theory will follow much the same route. It is based on an $M_- \neq M_+ = 0$ deformation which resolves the $\mathbb{Z}_2$ orbifold theory. Corrected light and heavy fields may be found in \cite{2609.19297} or rederived in our notation. Treating the two nodes separately,
\begin{align}
\tilde{\phi}_{11} &= (1 - \iota \pi) \phi_{11} = \phi_{11} + M^{-1} \epsilon_{ij} [\phi^i]_{12} [\phi^j]_{21} \label{zoo0m-heavy} \\
\tilde{\phi}_{22} &= (1 - \iota \pi) \phi_{22} = \phi_{22} - M^{-1} \epsilon_{ij} [\phi^i]_{21} [\phi^j]_{12} \nonumber
\end{align}
is the analogue of \eqref{zom-heavy} in the heavy sector and
\begin{align}
[\tilde{\psi}_i]_{12} &= \iota [\psi_i]_{12} = [\psi_i]_{12} + M^{-1} \epsilon_{ij} (\psi_{11} [\phi^j]_{12} + [\phi^j]_{12} \psi_{22}) \label{zoo0m-light} \\
[\tilde{\psi}_i]_{21} &= \iota [\psi_i]_{21} = [\psi_i]_{21} - M^{-1} \epsilon_{ij} (\psi_{22} [\phi^j]_{21} + [\phi^j]_{21} \psi_{11}) \nonumber \\
\tilde{b}_{11} &= \iota b_{11} = b_{11} + M^{-1} [\psi_{11}, \psi_{11}] \nonumber \\
\tilde{b}_{22} &= \iota b_{22} = b_{22} - M^{-1} [\psi_{22}, \psi_{22}] \nonumber
\end{align}
is the analogue of \eqref{zom-light} in the light sector.

It is again fruitful to compare the tree-level cohomology we have found to supergravity calculations which are valid at strong coupling. This requires the Kaluza-Klein spectrum for the backreacted geometry AdS${}_5 \times T^{1,1}$ in \cite{Ceresole:1999zs}. Using this spectrum, the authors of \cite{2609.19297} tabulated the multiplets which contain a BPS state and then added two more BPS states, together with their holomorphic derivatives. One is the primary associated with an exactly marginal operator and belongs in the conifold theory whether the gauge group is $U(N) \times U(N)$ or $SU(N) \times SU(N)$. The other is the baryonic current which is only gauge invariant for $SU(N) \times SU(N)$. We will therefore discard it when writing down the partition function
\begin{equation}
\tilde{Z}^{\circ \circ}_{0,M_-}(t, y, z) = \text{Tr}(t^{2(E + J_{\text{L}})} y^{2J_{\text{R}}} z^{2H}) \label{undercount2}
\end{equation}
from supergravity. The other point worth mentioning is that, of the two $SU(2)$ flavor symmetries which are present in the conifold theory, $H$ is the spin for their diagonal combination. The anti-diagonal one is hidden in calculations which keep the auxiliary fields (see footnote \ref{anti-diag3}). Let us denote the sum of the two lines in \eqref{zoo0m} as $Z^{\circ \circ}_{0,M_-}(a_+, a_-, u_1, u_2, u, x)$. The question now is whether the difference between this and \eqref{undercount2} includes more than just traces of a single letter. Subtracting the two to find
\begin{align}
Z^{\circ \circ}_{0,M_-}(t^3 y, t^3 y^{-1}, t^{3/2} z, t^{3/2} z^{-1}, t^3, 1) - \tilde{Z}^{\circ \circ}_{0,M_-}(t, y, z) = \frac{t^3 (1 + y^2)}{(t^3 - y) (t^3 y - 1)},
\end{align}
we can argue that it does not. The point is that the $O(x)$ term in the untwisted part $Z^{\circ \circ +}_{0,M_-}(a_+, a_-, u_1, u_2, u, x)$ only differs from this by $x u (1 - a_+)^{-1} (1 - a_-)^{-1}$. We should not consider this a singleton because derivatives of $\text{Tr}(\phi_{11} + \phi_{22})$ involve products after using the heavy variables. This is another instance of a 4d $\mathcal{N} = 1$ cohomology being exact at tree level, beyond what kinematics and the index would suggest.

The BPS operators coinciding with $\mathcal{N} = 1$ primaries are associated with the forms
\begin{align}
\left ( \partial [F'(x) dz_+ \wedge dz_- \delta(z)], 0 \right ), \quad \left ( \partial [F(x) dz_\pm \delta(z)], 0 \right ), \quad \left ( \partial [F(x) \delta(z)], 0 \right ).
\end{align}
It is straightforward to write the corresponding traces in the monomial basis but another intuitive basis is
\begin{align}
& \text{STr}([\phi^{i_1}]_{12} \dots [\phi^{i_{2n}}]_{21}) \label{conifold-primaries} \\
& \text{STr}(\partial_\pm c_{11} [\phi^{i_1}]_{12} \dots [\phi^{i_{2n}}]_{21}) \nonumber \\
& \text{STr}(\partial_+ c_{11} \partial_- c_{11} [\phi^{i_1}]_{12} \dots [\phi^{i_{2n}}]_{21}). \nonumber
\end{align}
The proof of \eqref{conifold-primaries} only involves one new commutator compared to \eqref{untwisting}. It is $[\partial_{i_1} \Phi, \partial_\pm \Phi] \bigl |_0$, which is easily seen to be $Q$-exact.
This also explains why we may trade $c_{11}$ for $c_{22}$ while staying in the same cohomology class. The same argument is helpful when considering $f(x) = F''(x) dx_3$. One can realize the corrected traces
\begin{align}
& \epsilon^{i_1 j} \text{STr}([\tilde{\psi}_j]_{12} [\phi^{i_2}]_{21} \dots [\phi^{i_{2n}}]_{21}), \quad \epsilon^{i_1 j} \text{STr}([\tilde{\psi}_j]_{21} [\phi^{i_2}]_{12} \dots [\phi^{i_{2n}}]_{12}) \label{conifold-bmn}
\end{align}
using these types of forms up to the commutator $[\partial_3 \partial_{i_1} \Phi, \partial_{i_2} \Phi] \bigl |_0$. Showing that this is $Q$-exact now requires the fact that some of its terms contain heavy letters. There is one more BMN tower written in \cite{2609.19297} and it follows from the top-degree choice for $f(x)$. In contrast to \eqref{conifold-primaries} and \eqref{conifold-bmn}, it does not allow for representatives where all of the scalars appear consecutively. What we get instead,
\begin{align}
\text{STr}[([\phi^{i_1}]_{21} \tilde{b}_{11} [\phi^{i_2}]_{12} + \tilde{b}_{22} [\phi^{i_1}]_{21} [\phi^{i_2}]_{12} - n \epsilon^{i_1 j} \epsilon^{i_2 k} [\tilde{\psi}_j]_{21} [\tilde{\psi}_k]_{12}) [\phi^{i_3}]_{21} \dots [\phi^{i_{2n}}]_{12}],
\end{align}
accounts for the fact that the commutator $[\partial_{i_1} \Phi, \partial_1 \partial_2 \partial_3 \Phi] \bigl |_0$ is not exact.
\section{Review of cyclic cohomology}
\label{sec:hc-hh}
Gauge theories at large $N$ come with an algebra of multi-trace operators which can be freely generated from the single-traces. In other words, the $\mathfrak{gl}_N$-invariant subspace of $\mathfrak{gl}_N(A[z])$ is fully determined by $A[z]$ at large $N$. Additionally, the tree-level supercharge defines a differential on this algebra which preserves the number of traces. While this provides an intuitive explanation for why we have considered the cyclic cohomology of $A[z]$, cyclic cohomology can be given a more abstract definition due to Connes. This appendix will review various aspects which underlie one of the structural results used in our calculations.

\subsection{Connes' construction}
We will begin by addressing an abuse of notation. As is most standard, this section will use $HC^\bullet(A[z])$ and the term cyclic cohomology to refer to the single-trace part of the absolute cohomology $H^\bullet(\mathfrak{gl}_N(A[z]))$. The main text, despite using the same notation, deals with a different object associated to the relative cohomology $H^\bullet(\mathfrak{gl}_N(A[z]), \mathfrak{gl}_N)$. This is obtained by omitting the ghost zero mode $c$ which is what made it possible to write expressions like
\begin{equation}
[Q, \phi^i] = 0, \quad \Phi(0) = 0. \label{no-c}
\end{equation}
In this section, \eqref{no-c} will not automatically hold and $c$ will have to be stripped off with additional maps when this is desired.

It is instructive to consider a map which removes a leading $c$ from a word which is not inside a trace. If $w$ is a product of letters $\Phi_i$, which are themselves derivatives of $\Phi$, we define
\begin{equation}
s(cw) = w, \quad s(w) = 0.
\end{equation}
Then
\begin{equation}
Qs(cw) = Qw, \quad s(Qcw) = cw - Qw, \quad s(Qw) = w
\end{equation}
implying that $\{ s, Q \} = 1$, We therefore have a contraction showing that the $Q$-cohomology of the absolute complex without cyclicity is trivial. Namely, for any word $w$ (possibly including $c$ this time),
\begin{equation}
Qw = 0 \quad \Longrightarrow \quad w = Qs(w) \label{s-contraction}
\end{equation}
and everything closed is exact.

Cyclic words will lead to a richer problem. These are given by the kernel of $1 - T$ where $T$ is a ``cyclic translation to the left'' operator. It moves the leftmost letter to the rightmost place with a sign such that $\text{Tr}(Tw) = \text{Tr}(w)$. Also define an averaging operator
\begin{equation}
\bar{T} = 1 + T + \dots + T^{m - 1},
\end{equation}
acting on words with $m$ letters. It is obvious that $(1 - T) \bar{T} = \bar{T} (1 - T) = 0$ but a quick calculation shows something stronger.
\begin{align}
(1 - T) w = 0 & \quad \Longrightarrow \quad w = \bar{T} (m^{-1} w) \label{ker-im} \\
\bar{T} w = 0 & \quad \Longrightarrow \quad w = -m^{-1} (1 - T) \sum_{j = 1}^{m - 1} j T^j w \nonumber
\end{align}
As a result, we can write $\text{im}(\bar{T}) = \text{ker}(1 - T)$ and $\text{im}(1 - T) = \text{ker}(\bar{T})$ instead of just inclusions. Connes' construction is based on an infinitely long complex alternating $\bar{T}$ and $1 - T$. One of the differentials appearing in it may be written in terms of some ``dotted'' quantities which we now define.

First introduce a new collection of variables $\dot{\Phi}$, with the same quantum numbers as the original ones, and let
\begin{equation}
Q \dot{\Phi} = \sum_{n \geq 1} \bar{m}_n(\dot{\Phi}, \Phi, \dots, \Phi) + \sum_{n \geq 2} \bar{m}_n(\Phi, \dot{\Phi}, \Phi, \dots, \Phi) + \dots \label{dotted-letter}
\end{equation}
define the action of $Q$ on them. This enters in the definition of a new trace which dots the first letter.
\begin{align}
\dot{\text{Tr}}(\Phi_1 \dots \Phi_m) &= \text{Tr}(\dot{\Phi}_1 \Phi_2 \dots \Phi_m) \label{dotted-tr}
\end{align}
It is easy to see that this is not cyclic because $\dot{\text{Tr}}(\Phi_2 \dots \Phi_m \Phi_1)$, for instance, contains a $\dot{\Phi}_2$ instead of $\dot{\Phi}_1$. As such, dotted traces simply give another presentation of the words themselves. To define a corresponding differential, we can use \eqref{dotted-letter} and \eqref{dotted-tr} to evaluate
\begin{equation}
\dot{Q} \dot{\text{Tr}}(w) = Q \dot{\text{Tr}}(w)
\end{equation}
and then re-express the right hand side using cyclicity so that $\dot{Q}$ acts within the space of dotted traces. This differential is usually denoted as $b$ in the math literature. Finally, we would like to have ``dotting and undotting maps'' which take a word to a dotted trace or vice versa. These act as
\begin{align}
\delta(w) = \dot{\text{Tr}}(\bar{T}w), \quad \bar{\delta}[\dot{\text{Tr}}(\Phi_i w)] = [\Phi_i, w],
\end{align}
which are the same as $\bar{T}$ and $1 - T$ respectively at the level of the underlying words.
Both of these maps intertwine the supercharge (meaning they commute with it if we ignore the distinction between $Q$ and $\dot{Q}$) but this statement is only trivial for $\delta$. For $\bar{\delta}$, we must take
\begin{equation}
Q[\Phi_i, w] = [Q\Phi_i, w] + (-1)^{|\Phi_i|}[\Phi_i, Qw]
\end{equation}
and compare it to
\begin{equation}
\bar{\delta}[Q \text{Tr}(\dot{\Phi}_i w)] = \bar{\delta}[\text{Tr}(Q \dot{\Phi}_i w)] + (-1)^{|\Phi_i|} \bar{\delta}[\text{Tr}(\dot{\Phi_i} Q w)]. \label{telescope}
\end{equation}
Fortunately, the first term in \eqref{telescope} telescopes to $[Q \Phi_i, w]$ so the two expressions are identical.

We now see that the cohomology of dotted traces (non-cyclic words) can be made non-trivial by using $\dot{Q}$ instead of $Q$. It is precisely the Hochschild cohomology, which is written as $HH^\bullet(A[z]; A[z]^\vee)$ since $\text{Tr}(\dot{\Phi}_0 \Phi_1 \dots \Phi_m)$ can be interpreted as the image of a linear map acting on $\Phi_0$. This makes an appearance in an important long exact sequence. Using $n$ to denote the ghost number (or more generally any quantum number that $Q$ and $c$ increase by the same amount), we have
\begin{align}
\dots \rightarrow HC^n(A[z]) \xrightarrow{I} HH^n(A[z]; A[z]^\vee) \xrightarrow{B} HC^{n - 1}(A[z]) \xrightarrow{S} HC^{n + 1}(A[z]) \rightarrow \dots \label{periodicity}
\end{align}
which is known as Connes periodicity.
Going through the maps, $I$ applies $\delta$ to a cyclic word with the trace stripped off, while $B = \delta s \bar{\delta}$. The notation reflects the fact that $B$ is a boundary since it lowers ghost number as opposed to a differential which raises it. To see what $S$ does, note that $\text{Tr}(w)$ being $Q$-closed implies that $I[\text{Tr}(w)] = \delta w$ is $\dot{Q}$-closed. Hence, we can use the intertwining property and \eqref{ker-im} to say that
\begin{equation}
\text{Tr}(w) \in HC^{n - 1}(A[z]) \quad \Longrightarrow \quad \delta(Q w) = 0 \quad \Longrightarrow \quad Qw = \bar{\delta}\dot{\text{Tr}}(w').
\end{equation}
The next step is to use intertwining and \eqref{ker-im} again to arrive at
\begin{equation}
\bar{\delta}[\dot{Q} \dot{\text{Tr}}(w')] = Q^2 w = 0 \quad \Longrightarrow \quad \dot{Q} \dot{\text{Tr}}(w') = \delta w'' = I[\text{Tr}(w'')].
\end{equation}
We finally identify $\text{Tr}(w'') \in HC^{n + 1}(A[z])$ as the definition of $S[\text{Tr}(w)]$. Something we will use in a moment is the identity
\begin{align}
(\dot{Q} + uB) [ \dot{\text{Tr}}(w') + u \delta s w ] = u I[\text{Tr}(w)] + I[S[\text{Tr}(w)]], \label{hindsight}
\end{align}
which can now be seen to hold for any $u$.

The ingredients are now in place for proving a crucial isomorphism. It is based on the fact that some of the classes in $HH^n(A[z]; A[z]^\vee)$ come from a cyclic trace via the first map in \eqref{periodicity}. Remarkably, the remaining classes can be seen as the ones that lift after applying a certain dg-deformation to $A[z]$. Consider a dotted trace $\dot{\text{Tr}}(w)$ which is killed by $Q$ but not $\bar{\delta}$. A $Q$-closed trace which changes the last property is necessarily $Q$-exact leading to
\begin{equation}
\bar{\delta}[\dot{\text{Tr}}(w) + Q \dot{\text{Tr}}(w')] = \bar{\delta} \dot{\text{Tr}}(w) + Q \bar{\delta} \dot{\text{Tr}}(w') = 0.
\end{equation}
The next step also uses triviality of $Q$ on the Hochschild complex, specifically \eqref{s-contraction}, to say that
\begin{align}
Q[s \bar{\delta} \dot{\text{Tr}}(w) + \bar{\delta} \dot{\text{Tr}}(w')] = 0 \quad \Longrightarrow \quad s \bar{\delta} \dot{\text{Tr}}(w) + \bar{\delta} \dot{\text{Tr}}(w') = Q w''.
\end{align}
Applying $\delta$ and using intertwining once more, this becomes
\begin{equation}
B \dot{\text{Tr}}(w) = Q \delta w''
\end{equation}
where the witness $w''$ can be taken as cyclically symmetrized without loss of generality. Comparing to the descent procedure in \eqref{descent}, we can now identify $\dot{\text{Tr}}(w)$ with $\mathcal{O}_0$ and $\delta w'' = \dot{\text{Tr}}(w'')$ with $\mathcal{O}_1$. This process can be continued iteratively to confirm that $B$ is the deformation to the differential which turns $HH^n(A[z]; A[z]^\vee)$ into $HC^n(A[z])$. We can keep track of it with a formal variable $u$ having ghost number 2. Moreover, now that cyclic cohomology has been constructed in terms of a different complex, we can reinterpret the last map of \eqref{periodicity} in this new light. Since we are using the differential $\dot{Q} + uB$, \eqref{hindsight} tells us that $S$ in cohomology is the same as multiplication by $-u$.

\subsection{Specializing the algebra}
The constraint of cyclicity has now been reformulated in a way which makes $HC^\bullet(A[z])$ easier to express. This is especially true for algebras which have a notion of scaling dimension --- a non-negative grading $\Delta$ such that $\Delta(Q) = \Delta(1) = 0$. As can be seen in the tables of Appendix \ref{sec:partition-functions}, $A = \mathbb{C}[\theta_1, \theta_2, \theta_3]$ and $A = A_{\mathrm{2d}}[\theta_3]$ both admit such a grading before any mass or Chern-Simons deformations are applied. There is then an important fact, proven in \cite{Loday98} and reviewed in \cite{2411.00760}, that $\text{ker} \; S$ includes all of the classes with $\Delta > 0$. For the algebras considered here, these are precisely the classes in the relative cyclic cohomology.

We can adapt the proof by defining the map
\begin{equation}
h(\dot{\Phi}) = \Delta(\Phi) \dot{\Phi}, \quad h(\Phi) = 0
\end{equation}
which extends to dotted traces via Leibniz. Acting with $h$ and $\dot{Q}$ on one such trace leads to
\begin{align}
& Q h \text{Tr} \left [ \prod_i \partial_i^{q_i} \dot{\Phi} w \right ] = Q \text{Tr} \left [ \prod_i \partial_i^{q_i} (\Delta \Phi \dot{\Phi}) w \right ] \label{long-to-short1} \\
&= \text{Tr} \left [ \prod_i \partial_i^{q_i} (\Phi \Delta \Phi \dot{\Phi} - \Delta \Phi \dot{\Phi} \Phi) w \right ] + \text{Tr} \left [ \prod_i \partial_i^{q_i} (\Delta \Phi \dot{\Phi}) Q w \right ] \nonumber \\
&= -h \text{Tr} \left [ \prod_i \partial_i^{q_i} (\Phi \dot{\Phi} + \dot{\Phi} \Phi) w \right ] + h \text{Tr} \left [ \prod_i \partial_i^{q_i} \dot{\Phi} Q w \right ] \nonumber
\end{align}
where the derivatives are evaluated at 0. Since the argument of $h$ in the last line is itself a $Q$-action, $\{ \dot{Q}, h \} = 0$ holds for arbitrary words.
For the next step, it turns out that we can correct $\dot{Q}$ without correcting $h$ if we restrict our attention to cyclic words. This is because
\begin{align}
B h \dot{\text{Tr}}(w) = \Delta_1 \dot{\text{Tr}}(\bar{T} w) \label{long-to-short2}
\end{align}
which pulls out the total scaling dimension when every letter gets a turn at being the first one. Putting \eqref{long-to-short1} and \eqref{long-to-short2} together,
\begin{align}
\{ \dot{Q} + uB, h \} = u \Delta \label{different-homotopy}
\end{align}
and $h$ is a homotopy which establishes that multiplication by $u$ is exact when $\Delta \neq 0$. If desired, \eqref{different-homotopy} can be written in the form used in Appendix \ref{sec:checks} by enlarging the complex to one which includes $u^{-1}$.

This property of $S$ has a clear physical interpretation --- it sends the pure ghost class $\text{Tr}(c^{2n + 1})$ to $\text{Tr}(c^{2n + 3})$ and vanishes otherwise. Going back to the main text's convention where $HC^\bullet(A[z])$ omits these classes, the long exact sequence \eqref{periodicity} splits into the short exact sequences
\begin{equation}
0 \rightarrow HC^n(A[z]) \xrightarrow{I} HH^n(A[z]; A[z]^\vee) \xrightarrow{B} HC^{n - 1}(A[z]) \rightarrow 0
\end{equation}
which are equivalent to
\begin{equation}
HC^{n - 1}(A[z]) = HH^n(A[z]; A[z]^\vee) / HC^n(A[z]).
\end{equation}
Another thing we can do is apply $B$ followed by $I$ in \eqref{periodicity} to connect $HH^n(A[z]; A[z]^\vee)$ to $HH^{n - 1}(A[z]; A[z]^\vee)$. Although this map lowers the ghost number, triviality of $S$ ensures that it satisfies
\begin{equation}
HC^n(A[z]) = \text{ker} \; BI,
\end{equation}
which we can use to solve for the second summand in
\begin{equation}
HC^\bullet(A[z]) = HC^\bullet(A) \oplus V. \label{deriv-part}
\end{equation}
The idea is to use the fact that Hochschild cohomology respects products. Writing
\begin{equation}
HH^\bullet(A[z]; A[z]^\vee) = HH^\bullet(A; A^\vee) \otimes HH^\bullet(\mathbb{C}[z]; \mathbb{C}[z]^\vee), \label{hh-split}
\end{equation}
this space is equipped with the boundary
\begin{equation}
BI = 1 \otimes BI_z + BI_A \otimes 1, \label{bi-split}
\end{equation}
at least for the free algebras considered in this subsection. Establishing that \eqref{bi-split} respects cohomology in general may require information beyond $\text{ker} \; S$. Explicitly enumerating $HH^\bullet(\mathbb{C}[z]; \mathbb{C}[z]^\vee)$ yields two types of dotted traces which satisfy a clear relation
\begin{align}
\mathcal{O}_k = \text{Tr}(\partial_z^k \dot{c}), \quad \mathcal{O}'_k = \partial_z^k \text{Tr}(\dot{c} \partial_z c), \quad BI_z \mathcal{O}'_k = \mathcal{O}_{k + 1}, \quad BI_z \mathcal{O}_k = 0. \label{z-towers}
\end{align}
Since $\mathcal{O}_k$ span the part which is closed under $BI_z$, its product with any $\mathcal{O} \in HH^n(A; A^\vee)$ will be killed by the first term of \eqref{bi-split}. As long as $k \geq 1$, the second term is uniquely fixed to be the one in
\begin{align}
\mathcal{O} \otimes \mathcal{O}_k + (-1)^n (BI_A \mathcal{O}) \otimes \mathcal{O}'_{k - 1}. \label{bi-kernel}
\end{align}
Now that \eqref{bi-kernel} classes are seen to span the part of $\text{ker} \; BI$ with $k \geq 1$ derivatives, we identify
\begin{equation}
V = HH^\bullet(A; A^\vee) \otimes \mathbb{C}[\partial_z] \partial_z
\end{equation}
as the desired term in \eqref{deriv-part}.

The last thing we would like to do is connect this structure to the distributional forms used in the main text. While these have a natural interpretation in terms of the B-model, the form model has been known to exist since \cite{HKR62}. The rest of this appendix will sketch the proof for $A[z_1, \dots, z_m] = \mathbb{C}[z_1, \dots, z_m | \theta_1, \dots, \theta_n]$. In some sense, our task is to specialize the standard duality between traces and cochains. Let $a_i$ be the monomial in the $z$ and $\theta$ variables which corresponds to the letter $\Phi_i$. Writing
\begin{align}
\mathcal{O}(z, \theta) = \sum_{L = 1}^\infty \sum_{a_1, \dots, a_L} c(a_1, \dots, a_L) \text{Tr}(\dot{\Phi}_1 \Phi_2 \dots \Phi_L), \label{cochain-trace}
\end{align}
the actions of $\dot{Q}$ and $B$ induced on the coefficients are
\begin{align}
\dot{Q} c(a_1, \dots, a_L) &= c(a_1 a_2, a_3, \dots, a_L) - c(a_1, a_2 a_3, a_4, \dots, a_L) \nonumber \\
&+ \dots + (-1)^{L - 1} c(a_L a_1, a_2, \dots, a_{L - 1}) \label{cochain-qdot}
\end{align}
and
\begin{align}
B c(a_1, \dots, a_L) = \delta(a_1, 1) \sum_{i = 2}^L c(a_i, \dots, a_L, a_2, \dots, a_{i - 1}) \label{cochain-b}
\end{align}
respectively. We may now associate
\begin{equation}
c(a_1, a_2, \dots, a_L) \mapsto \frac{1}{(L - 1)!} \lambda(a_1 da_2 \dots da_L) \label{info-loss}
\end{equation}
by defining the commuting (anti-commuting) differentials $d\theta_i$ ($dz_j$). It may be surprising that \eqref{info-loss} is still an acceptable way to label words. After all, when a functional $\lambda$ is supported on a single input $a$, all cochains with $a_1 da_2 \dots da_L = a$ contribute to \eqref{cochain-trace}. On the other hand, this naturally leads to symmetrized traces of the type that appeared in \eqref{closed-str-4d}. Without any foreknowledge of the closed traces, we can still reach all cohomology classes by iterating \eqref{hh-split} for all of the $z_i$ and $\theta_j$ variables in the algebra. The towers comprising $HH^\bullet(\mathbb{C}[z]; \mathbb{C}[z]^\vee)$ have already been given in \eqref{z-towers} and the analogous ones for $HH^\bullet(\mathbb{C}[\theta]; \mathbb{C}[\theta]^\vee)$ are
\begin{align}
\mathcal{O}_k = \text{Tr}(\dot{c} \phi^k), \quad \mathcal{O}'_k = \text{Tr}(\dot{\phi} \phi^k). \label{theta-towers}
\end{align}
Both lead to no ambiguity on their own and the inductive step, which builds a new functional out of a pair $(\lambda, \lambda')$, uses the explicit quasi-isomorphism which underlies \eqref{hh-split}.

An advantage of this parameterization can now be seen by considering $\dot{Q} + uB$. For $\dot{Q}$, we need to consider not just its action on $c(a_1, \dots, a_L)$, but on all other cochains with the same $a$. As such, each term in \eqref{cochain-qdot} will be cancelled by one that has the opposite sign. For $B$, traces that survive need to have a leading $\dot{c}$. This selects inputs to $\lambda$ with no leading $a_1$. Putting these facts together,
\begin{align}
\mathcal{O} \leftrightarrow \lambda \quad \Longrightarrow \quad B \mathcal{O} \leftrightarrow \lambda \partial, \quad \dot{Q} \mathcal{O} = 0,
\end{align}
explaining why the differential becomes $u\partial$ on the part of the complex described in this way. As the final step, we should give expressions for the functionals which actually pick out the desired monomials. For powers of $z$ with anti-commuting $dz$, the pairings
\begin{align}
\left < \partial_z^p \delta(z), z^q dz \right > = p! \delta_{pq} = \left < \partial_z^p \delta(z) dz, z^q \right >
\end{align}
are completely canonical. This is less so for powers of $d\theta$ with anti-commuting $\theta$ but we may simply define a dual variable $x$ such that
\begin{align}
\left < x^p, (d\theta)^q \right > = p! \delta_{pq} = \left < x^p dx, \theta (d\theta)^q \right >.
\end{align}
This is the origin of the forms which encode cyclic cohomology in the simplest gauge theories we have looked at. By definition, they also provide a valid description when the cohomology is deformed infinitesimally. It is conceivable that finite deformations could require traces that are not captured by the form model.

\bibliographystyle{JHEP}

\bibliography{mono}

\end{document}